\documentclass[11pt]{article}
\usepackage{mypaper}
\newcommand{\ave}{\mathsf{AveMCSP}}
\newcommand{\kt}{\mathrm{KT}}
\newcommand{\mk}{\mathsf{MKTP}}
\newcommand{\bits}{\{0,1\}}
\newcommand{\CC}{\mathsf{CC}}
\newcommand{\MCSP}{\mathsf{MCSP}}
\newcommand{\wt}{\operatorname{wt}}
\newcommand{\xor}{\oplus}
\newcommand{\bound}{N\,\poly(n)}
\newcommand{\nextpow}[1]{\left\lceil #1\right\rceil_{\!2}}
\newcommand{\cost}[2]{\mathcal{B}(#1\mid #2)}

\title{Search-to-Decision Reductions for MCSP and Beyond}
\author{Karthik Gajulapalli\\
  \normalsize University of Central Florida\\
  \small\email{karthik.complexity@gmail.com}}
\hypersetup{pdfauthor={Karthik Gajulapalli}}
\date{}

\begin{document}
\maketitle
\begin{abstract}
\hypersetup{hidelinks}
Given the truth table of a Boolean function $f$ and a threshold $t$,
the Minimum Circuit Size Problem (MCSP) asks whether $f$ has a circuit
of size at most $t$. Search-MCSP asks to find one. Is finding a small
circuit harder than deciding whether one exists? Even with access to
an MCSP oracle, can we avoid \emph{perebor}, the brute-force
enumeration of circuits?

We give a search-to-decision reduction for MCSP that approximates only
the size of the circuit. Let $N=2^n$ be the truth table length and $s$
the minimum circuit size over the full binary basis. For every fixed
$\varepsilon>0$, a zero-error randomized algorithm with an MCSP oracle
runs in expected polynomial time and returns a circuit of size
$O_\varepsilon(s^{1+\varepsilon})$ correct on every input. For
$s=\mathrm{poly}(n)$, we obtain $O(s\log^3 s)$ gates in expected time
$N^{1+o(1)}$. Over the De Morgan basis, we obtain
$O_\varepsilon(s^{2+\varepsilon})$ gates.

Perhaps most interestingly, our reduction uses MCSP as a black box,
yet provably does not relativize. We extend the relativization barrier of
\href{https://drops.dagstuhl.de/entities/document/10.4230/LIPIcs.STACS.2022.54}{Ren and Santhanam (STACS~2022)}
to randomized search. We also give an oracle relative to which deciding
MCSP takes linear time, yet randomized search requires time
$2^{\Omega(N/\log N)}$, even allowing twice the minimum circuit size.

Our reduction exploits the structure of the gates themselves. We show
how to ask MCSP whether several proposed wires can coexist in a minimum
circuit. This yields a deterministic algorithm that recovers a minimum
circuit in polynomial time whenever $s=O(n)$. When the input is itself
a circuit, the same technique shows that deciding whether one can save
a single gate is $\Sigma_2^P$-complete and recognizing a minimum circuit
is $\Pi_2^P$-complete over both bases. This answers questions of
\href{https://doi.org/10.1109/CCC.2006.32}{Aaronson (CCC~2006)} and
\href{https://authors.library.caltech.edu/records/w5tws-j0w81}{Buchfuhrer and Umans (ICALP~2008)}.

Our techniques also extend beyond circuits. For a universal machine $U$
that we construct, an oracle for either MCSP or $\mathrm{MKTP}_U$
suffices to find both small circuits and short time-bounded programs.
For either oracle, a single query to range avoidance per input length
suffices to derandomize circuit recovery.
\end{abstract}

\mytableofcontents
\section{Introduction}
\label{sec:intro}

Suppose we are given the truth table of a Boolean function $f$ and asked to
output a smallest circuit computing it. The problem looks hard. No known
algorithm does much better than trying every circuit. Now suppose Merlin
offers to help. For any function we choose, he will tell us the size of
its smallest circuit. Can we use his answers to find a smallest circuit
for $f$ efficiently? Or at least a circuit that is not much larger?

The circuit complexity $\CC(f)$ of $f$ is the minimum number of gates
needed to compute $f$.

\begin{center}
\fbox{\begin{minipage}{0.9\textwidth}
\textbf{Minimum Circuit Size Problem ($\boldsymbol{\MCSP}$)}\\[4pt]
\begin{tabular}{@{}l@{\quad}p{0.8\textwidth}@{}}
  \textbf{Input:} & The truth table of $f\colon\{0,1\}^n\to\{0,1\}$, a string
                    of length $N=2^n$, and a threshold $t$. \\[2pt]
  \textbf{Goal:}  & Decide whether $\CC(f)\le t$.
\end{tabular}
\end{minipage}}
\end{center}

Search-$\MCSP$ asks us to output a circuit of at most $t$ gates when one
exists. Merlin's help is exactly an oracle for $\MCSP$.

\paragraph{Historical context.}
$\MCSP$ is one of the oldest problems in complexity theory. Soviet
researchers studying \emph{perebor}, or brute-force search, sought to
prove that finding a minimum circuit requires exhaustive
enumeration~\cite{T84}. Levin~\cite{LevinSearch} recalls that he delayed
publishing his work on $\mathsf{NP}$-completeness~\cite{L73} in the hope
of adding $\MCSP$ to his list of complete problems. Half a century
later, we still do not know whether $\MCSP$ is $\mathsf{NP}$-complete.

The modern study of $\MCSP$ began with the seminal work of Kabanets
and Cai~\cite{KC00}, who discovered an unexpected connection between
the $\mathsf{NP}$-hardness of $\MCSP$ and circuit lower bounds. Proving
that $\MCSP$ is $\mathsf{NP}$-hard under certain natural reductions
would itself yield circuit lower bounds that had eluded researchers
for decades.
Over the past decade, $\MCSP$ has become one of the central problems
of \emph{meta-complexity}. Its study has brought
together seemingly different areas of complexity theory, including
learning theory, cryptography, derandomization, average-case complexity and
proof complexity.

Several striking results have emerged from studying the complexity
of $\MCSP$. Allender and Das~\cite{AD17} showed that every problem
admitting a statistical zero-knowledge proof reduces to $\MCSP$
under randomized reductions. The theory of hardness
magnification~\cite{OS18,OPS19,MMW19} revealed that even modest
circuit lower bounds for certain approximation variants of $\MCSP$
would imply major complexity class separations. More recently,
Hirahara~\cite{H22} resolved a long-standing open problem in learning theory by
establishing the $\mathsf{NP}$-hardness of $\MCSP$ for partial
truth tables under randomized reductions.

Where does this leave our question about Merlin's help with $\MCSP$?
If $\MCSP$ were $\mathsf{NP}$-complete, we could find a minimum
circuit efficiently using his answers, since every
$\mathsf{NP}$-complete problem admits an efficient
\emph{search-to-decision reduction}.

For $\MCSP$, such a reduction has remained elusive despite growing
evidence for its $\mathsf{NP}$-hardness.
Given the truth table of a Boolean function $f$ that admits a circuit
of size at most $s$, can we use
an $\MCSP$ oracle to find such a circuit faster than simply
enumerating all circuits of size at most $s$?

\subsection*{Search versus decision}

For many familiar problems in $\mathsf{NP}$, a decision oracle
lets us build a witness one piece at a time.
Consider satisfiability. Suppose we are given a
satisfiable formula and access to an oracle that decides $\mathsf{SAT}$.
Fix the first variable to zero and ask whether the resulting formula
remains satisfiable. If it does, keep the assignment. Otherwise, set
the variable to one. Repeating this process recovers a satisfying
assignment.

Notice that each step produces a smaller instance of the same problem.
This property, known as \emph{downward self-reducibility},
underlies many familiar search-to-decision reductions~\cite{S76,MP79}.
Similar ideas arise in problems ranging from graph
isomorphism~\cite{M79} to the $\mathsf{PSPACE}$-complete problem
of evaluating quantified Boolean formulas. Even counting problems such
as $\#\mathsf{SAT}$ admit natural downward self-reductions~\cite[Section~1]{FO10}.

How would we carry out this strategy for $\MCSP$?
A witness is now a circuit, so the natural analogue of fixing a variable
is to fix one gate at a time. Suppose we guess that some minimum
circuit for $f$ contains the gate $x_1\wedge x_2$. How do we check our
guess? The truth table specifies only the output of the circuit, and
Merlin tells us only its minimum size. What truth table could we
possibly give Merlin to learn about an internal wire?

Even if we could answer this question, a second difficulty arises.
Consider the parity function
\[
                  f(x_1,x_2,x_3)=x_1\xor x_2\xor x_3.
\]
Both $x_1\xor x_2$ and $x_1\xor x_3$ occur in minimum circuits for
$f$ over the full binary basis. Yet no minimum circuit contains both.
Two individually correct guesses may therefore be incompatible. How
do we ensure that all our choices belong to a single minimum circuit?

Finally, having fixed a gate, what smaller instance of $\MCSP$ do we
recurse on? Restricting an input produces a smaller truth table, but a
minimum circuit for the restriction need not extend to a minimum
circuit for $f$.

\subsection*{Previous approaches}

Kabanets and Cai~\cite[Section~4]{KC00} explicitly asked whether
search-$\MCSP$ reduces to $\MCSP$. Several works have made progress
towards this question. Write $s=\CC(f)$ for the size of a smallest
circuit computing $f$. Carmosino, Impagliazzo, Kabanets and
Kolokolova~\cite{CIKK16} showed that if $\MCSP\in\mathsf{BPP}$, one
can efficiently construct a circuit of size $\poly(s)$ agreeing with
$f$ on almost all inputs. For $s=\poly(n)$, their compression result
also gives perfect agreement at the cost of a larger circuit.
Hirahara~\cite{H18} obtained perfect agreement for arbitrary $s$,
with a multiplicative size loss of $N^{1-\delta}$ for some $\delta>0$,
assuming an efficient algorithm for an approximation version of $\MCSP$.

These results rely on the efficiency of the decision algorithm.
The constructions incorporate a small circuit for the decision
procedure into the circuit they return~\cite[p.~3]{I20}.
Merlin's answers alone give us no such circuit.

What if we only require $90\%$ agreement? Carmosino et al.~\cite{CIKK17}
use an efficient decision algorithm that takes the allowed error as
input. Their search guarantee allows a constant factor loss in error.
Santhanam~\cite[Theorem~28]{S20} studied the decision problem at
$90\%$ agreement, called $\ave$.

Progress has also been made for related compression problems.
Ilango~\cite{I20} gave a search-to-decision reduction for formula
minimization whose running time depends on the number of near-optimal
formulas. He subsequently showed that, given the truth table of $f$
and an oracle for the Minimum Formula Size Problem, one can find a
minimum De Morgan formula for $f$ in deterministic polynomial
time~\cite[Theorem~5]{I21}. Mazor and Pass~\cite{MP24b} established
search-to-decision reductions for time-bounded Kolmogorov complexity. Their black-box
reductions~\cite[Corollary~2]{MP24a} also yield consequences for
search-$\MCSP$ under a hypothesis about solvers for a family of
machines.

For $\MCSP$ itself, even a weaker question has remained open. Suppose
we allow a circuit polynomially larger than optimal but still require
it to be correct on every input.

\begin{question}\label{q:search}
\raggedright
Can we find a nearly minimum circuit in polynomial time given only oracle access to $\MCSP$?
\end{question}

\subsection*{Randomness and relativization}

Randomness already plays a role in the study of $\MCSP$.
Consider the question of $\mathsf{NP}$-completeness. Murray and
Williams~\cite{MW15} showed that proving $\MCSP$ is $\mathsf{NP}$-hard
under deterministic polynomial-time many-one reductions would separate
$\mathsf{EXP}$ from $\mathsf{ZPP}$, a major open problem in complexity
theory. Randomized reductions offer a way around this obstacle.
Hirahara used them to prove hardness for partial $\MCSP$~\cite{H22}.

Could randomness play a similar role in establishing a search-to-decision
reduction for $\MCSP$?

A reduction is said to \emph{relativize} if it continues to work when
the circuits being minimized are themselves allowed to make queries
to an arbitrary oracle~$A$.%
\footnote{The reduction may query both $A$ and $\MCSP^A$, but the
circuit it returns may query only~$A$. The learning algorithm of
Carmosino et al.~\cite{CIKK16} relativizes in a weaker sense, allowing
the output circuit itself to contain $\MCSP^A$ gates~\cite[Theorem~44]{IKV18}.}

For each fixed polynomial time bound, Ren and
Santhanam~\cite[full version, Theorem~3.4]{RS22} constructed an oracle
relative to which $\MCSP$ is decidable in linear time, yet deterministic
search fails within that bound even allowing a polynomial loss in
circuit size.

Ren and Santhanam can anticipate precisely which queries a deterministic
algorithm will make. They hide a hard truth table in a part of the
oracle that the algorithm never queries. A randomized algorithm may
explore entirely different parts of the oracle on different executions.

\begin{question}\label{q:relativize}
Can a randomized polynomial-time search-to-decision reduction for
$\MCSP$ with polynomial loss in circuit size relativize?
\end{question}

\subsection*{When the input is a circuit}

So far, we have been given the entire truth table of a function but
have had no access to the internal structure of a circuit computing it.
Suppose we reverse the situation. We are now given a circuit computing
$f$. We can inspect every gate, follow every wire and identify every
intermediate computation. On the other hand, the truth table of $f$
may be exponentially larger than our input.

Does having access to the circuit make minimization any easier?
Can we save even one gate? This problem belongs to
$\Sigma_2^P$. We existentially guess a smaller circuit and universally
quantify over all inputs to verify that the two circuits agree.

Whether this upper bound is tight has been a long-standing open
question. Aaronson~\cite{A06} explicitly asked whether circuit
minimization is $\Sigma_2^P$-complete. Buchfuhrer and
Umans~\cite[Section~4]{BU11} raised the corresponding question for
circuits following their work on Boolean formula minimization. They
also highlighted the dual problem of recognizing whether a given
representation is already minimum.

\begin{question}\label{q:sigma2}
Is deciding whether a given circuit has a smaller equivalent circuit
$\Sigma_2^P$-complete?\\
Is recognizing whether a given circuit is minimum $\Pi_2^P$-complete?
\end{question}

We resolve all three questions. Over the full binary basis, we give a
randomized search-to-decision reduction that recovers a nearly minimum
circuit in expected polynomial time, and a deterministic reduction that
recovers a minimum circuit whenever $s=O(n)$. For arbitrary $s$, it
remains open whether an $\MCSP$ oracle lets us recover a minimum
circuit in polynomial time.

Although our reduction uses $\MCSP$ as a black box, we show that
even randomized search-to-decision reductions with polynomial loss
in circuit size cannot relativize.
Finally, we establish both completeness results for circuit minimization.

At the heart of the two minimization results lies a common idea.
Although Merlin tells us only the size of a smallest circuit, we can
use his answers to ask a seemingly much more powerful question.

\medskip
\noindent Does some minimum circuit for $f$ contain a prescribed
collection of wires?

\subsection{Our Results}
\label{sec:results}

\subsubsection*{Search from decision}

Our main result answers \cref{q:search} affirmatively.

\begin{maintheorem}[Search from decision]
\label{thm:search}
For every fixed $\varepsilon>0$, there is a zero-error randomized algorithm
that, given the truth table of $f$ and oracle access to $\MCSP$, runs in
expected time $N\cdot\poly_\varepsilon(n,s)$ and outputs a circuit
computing $f$ exactly. The oracle and the output circuit use the same basis.
\begin{itemize}[leftmargin=*,itemsep=2pt,topsep=4pt]
  \item \textbf{Full binary basis} $(s=\mathcal{B}(f))$. The output circuit
        has size $O_\varepsilon(s^{1+\varepsilon})$.
  \item \textbf{De Morgan basis} $(s=\mathcal{U}(f))$. The output circuit
        has size $O_\varepsilon(s^{2+\varepsilon})$.
\end{itemize}
In particular, the expected running time is $N^{1+o(1)}$ whenever
$s=2^{o(n)}$.
\end{maintheorem}

For $s=\poly(n)$, \cref{cor:polylog} improves the size bounds to
$O(s\log^3 s)$ and $O(s^2\log^2 s)$, respectively, while retaining
$N^{1+o(1)}$ expected time.%
\footnote{In bounds involving the logarithm of the minimum circuit size,
we assume this size is at least two, since we can check all zero- and
one-gate circuits directly.}
Whether we can match the full binary
size bound over the De Morgan basis remains open.

For functions with linear-size circuits, we can recover a minimum
circuit deterministically in polynomial time.

\begin{maintheorem}[Minimum recovery]
\label{thm:min}
Over either basis, a deterministic algorithm with access to $\MCSP$ returns a
minimum circuit for $f$ in time $2^{O(n+s)}$. This is polynomial in $N$
whenever $s=O(n)$.
\end{maintheorem}

The standard enumeration bound of $2^{O(s\log s)}\poly(N)$ guarantees
polynomial time for $s=O(n/\log n)$. With an $\MCSP$ oracle,
\cref{thm:min} removes the $\log s$ factor in the exponent, extending
polynomial-time minimum recovery to all functions of linear circuit size.

\paragraph{Comparison with prior work.}
The first two rows of \cref{tab:search-comparison} illustrate the tradeoff.
Enumeration can take exponential time in $s$, and a decision tree can use
$2^{\Theta(s)}$ gates. Over the full binary basis, \cref{thm:search} achieves
nearly linear size in $s$ and expected polynomial time in $N$.

\begin{table}[!htb]
\centering
\small
\setlength{\tabcolsep}{3pt}
\renewcommand{\arraystretch}{1.16}
\begin{tabular*}{\linewidth}{@{\extracolsep{\fill}}lllll@{}}
\toprule
Method & Assumption or access & Running time & Output size & Agreement \\
\midrule
Enumeration & None & $2^{O(s\log s)}\poly(N)$ & $s$ & $100\%$ \\
Decision tree & None & $\poly(N)$ & $O(\min\{N,2^s\})$ & $100\%$ \\
\midrule
\cite{CIKK16} & $\MCSP\in\mathsf{BPP}$ & $\poly(N)$ & $\poly(s)$
  & $1-1/\poly(n)$ \\
From~\cite{CIKK16} & $\MCSP\in\mathsf{BPP}$, $s=\poly(n)$
  & $\poly(N)$ & $O(N^{1-\gamma})$ & $100\%$ \\
Hirahara~\cite{H18} & $\mathrm{Gap}_{\eta}\MCSP\in\mathsf{Promise\text{-}BPP}$
  & $\poly(N)$ & $sN^{1-\delta}$ & $100\%$ \\
\midrule
\Cref{thm:search} & $\MCSP$ oracle & Expected $\poly(N)$
  & $O_\varepsilon(s^{1+\varepsilon})$ & $100\%$ \\
\Cref{thm:min} & $\MCSP$ oracle & $2^{O(n+s)}$ & $s$ & $100\%$ \\
\bottomrule
\end{tabular*}
\caption{Circuit recovery over the full binary basis. Agreement is the fraction
of inputs answered correctly. The middle three algorithms are randomized,
as is the zero-error algorithm of \cref{thm:search}. Hirahara's promise
separates sizes at most $t$ from sizes greater than $tN^{1-\eta}$.
The constant $\delta>0$ may depend on $\eta$.}
\label{tab:search-comparison}
\end{table}

Assuming $\MCSP\in\mathsf{BPP}$, Carmosino et al.~\cite{CIKK16}
obtain size $\poly(s)$ with a small fraction of errors. For $s=\poly(n)$,
we derive an exact circuit of size $O(N^{1-\gamma})$ for some $\gamma>0$
from their compression result.%
\footnote{\interlinepenalty=10000
A circuit may ignore some of the $n$ inputs. For the first bound,
try all circuits with at most $\sqrt n$ gates in order of size. There
are only $2^{O(\sqrt n\log n)}$ such circuits, so this takes $\poly(N)$
time. If none computes $f$, then $n<s^2$, so the $\poly(n,s)$ size bound
from \cite[Theorem~5.1]{CIKK16} is $\poly(s)$. For the second bound,
apply \cite[Corollary~5.2]{CIKK16} with size threshold
$2^{m/2}$ on $m$ variables and error $N^{-c}$ for sufficiently small
$c>0$. This gives size $O(nN^{1-c})$. To use a $\mathsf{BPP}$ algorithm in
place of the deterministic test, amplify its error on length-$L$
inputs to $2^{-2L}$ and fix a random tape. With probability at least
$1-2^{-L}$, the resulting test is correct on all $2^L$ inputs.}
Hirahara~\cite{H18} obtains size $sN^{1-\delta}$ for arbitrary $s$.
For example, when $s=n^2$, both bounds for perfect agreement are
exponential in $n$. With only oracle access to $\MCSP$,
\cref{cor:polylog} gives $O(n^2\log^3 n)$ gates and perfect agreement
in $N^{1+o(1)}$ expected time. The output circuit itself uses no
oracle gates.

For De Morgan formulas, Ilango~\cite[Theorem~5]{I21} obtained
deterministic polynomial-time minimum recovery with a formula size
oracle. For circuits, \cref{thm:min} achieves this guarantee when
$s=O(n)$.

\paragraph{Allowing errors.}
We can relax the requirement that the circuit be correct on every
input. For instance, we might ask whether $t$ gates suffice for
$90\%$ agreement with $f$.
Over the full binary basis, let $s_\alpha=\mathcal{B}_\alpha(f)$ be
the minimum size of a circuit agreeing with $f$ on at least an
$\alpha$ fraction of inputs. For fixed $\alpha$, $\MCSP_\alpha(f,t)$
asks whether $s_\alpha\le t$.

This is the no-gap version of the $\ave$
problem studied by Santhanam~\cite{S20}. For $90\%$ agreement,
he relates the average-case complexity of this decision problem to
the worst-case complexity of a variant with a gap in circuit
size~\cite[Theorem~28]{S20}.
We ask whether an oracle for $\MCSP_\alpha$ can also help us recover
a nearly minimum circuit that meets the same agreement threshold.

\begin{maincorollary}[Search from decision at fixed agreement]
\label{cor:agreement}
Fix $\alpha\in[0,1]$ and $\varepsilon>0$. Given the truth table of $f$
and oracle access only to $\MCSP_\alpha$, a zero-error randomized
algorithm runs in expected time polynomial in $N$ and returns a circuit
over the full binary basis agreeing with $f$ on at least an $\alpha$
fraction of inputs. Its size is $O_\varepsilon(s_\alpha^{1+\varepsilon})$,
improving to $O(s_\alpha\log^3 s_\alpha)$ when $s_\alpha=\poly(n)$.
\end{maincorollary}

Here we relax both the search and decision problems. The algorithm
has access only to $\MCSP_\alpha$, and its size guarantee is measured
against $s_\alpha$, which can be much smaller than the size $s$ needed
for perfect agreement. For $s_\alpha=\poly(n)$, we retain the full
binary size bound of \cref{cor:polylog}, although the expected running
time bound increases from $N^{1+o(1)}$ to $\poly(N)$.

Carmosino et al.~\cite[Theorem~2 and Section~2.1]{CIKK17} study a
closely related search problem. They fix a circuit size budget $t$
and ask how closely one can approximate $f$ within this budget.
Their decision problem, $\mathsf{MACSP}$, takes both the size budget
and the allowed error as input. Let $\delta$ be the minimum error
achievable with $t$ gates. Assuming that $\mathsf{MACSP}\in\mathsf{P}$
and that $\delta$ is nonnegligible, they give a randomized
polynomial-time algorithm that constructs a circuit of size $\poly(t)$
with~error~$O(\delta)$.

Our formulation reverses this perspective. We fix the desired agreement
and seek to minimize the circuit size. To see why a constant factor
in the error matters, suppose the best $t$-gate circuit achieves
$90\%$ agreement. Even a factor of two in the error guarantee would
allow the error to rise from $10\%$ to $20\%$, reducing agreement
to $80\%$.
\Cref{cor:agreement} guarantees at least $90\%$ agreement using only
a decision oracle at that same threshold.

\subsubsection*{From circuits to programs}

So far, we have measured the complexity of a truth table by the size of
the smallest circuit computing it. A natural alternative is to ask for a
short program that, given an index, recovers the corresponding bit of
the truth table. Do our techniques extend to this notion of compression?
\emph{KT complexity}, introduced by Allender et al.~\cite{ABK+06},
accounts for both the length of a program and the time it takes to
recover an individual bit.

Formally, fix an efficient universal machine $V$ and a string
$x\in\bits^N$, and let $x_{N+1}=\star$. We~define
\[
  \mathrm{KT}_V(x)=\min_{\pi,t}\{\,|\pi|+t\,\},
\]
where the minimum ranges over programs $\pi$ and time bounds $t$
satisfying, for every $i\in[N+1]$ and~$b\in\{0,1,\star\}$,
\[
  V^\pi(i,b)\text{ accepts within }t\text{ steps}
  \quad\Longleftrightarrow\quad x_i=b.
\]
The corresponding decision problem, $\mathrm{MKTP}_V(x,B)$, asks
whether $\mathrm{KT}_V(x)\le B$.

Mazor and Pass~\cite[Theorem~1]{MP24b} give a search-to-decision
reduction for a gap version of time-bounded Kolmogorov complexity.
In their setting, program length and running time are bounded
separately by $\ell$ and $t$, respectively. Their reduction runs in
$2^{\varepsilon\ell}\poly(|x|,t,\ell)$ time for every fixed
$\varepsilon>0$.
For KT complexity, where we charge for the sum of these two quantities,
we obtain a search-to-decision reduction in expected polynomial time
with a polynomial loss in cost.

We construct a universal machine $U$ for which either an $\MCSP$ oracle
or an $\mathrm{MKTP}_U$ oracle suffices to recover both small circuits
and short programs. We may choose any fixed efficient universal machine
$V$ in the model of Appendix~\ref{sec:ktmodel} for the recovered programs.
Both $U$ and $V$ have two persistent address tapes, one for the program
and one for the index.

\begin{maintheorem}[Circuit and program synthesis]
\label{thm:mktp}
There exists a fixed efficient universal machine $U$ such that, for
any fixed efficient universal machine $V$ in our model, an oracle for
either $\MCSP$ or $\mathrm{MKTP}_U$ suffices to solve both of the
following problems in zero-error expected polynomial time.
\begin{enumerate}[leftmargin=*,beginpenalty=10000,midpenalty=10000,topsep=4pt,itemsep=2pt]
  \item \textbf{Circuit compression.} Given the truth table of $f$,
        find a circuit computing $f$ of size $\mathcal{B}(f)^{O(1)}$.
  \item \raggedright \textbf{Program compression.} Given a string $x$,
        find a program $\pi$ for $x$ on $V$
        \mbox{and a time bound $t$ satisfying}
        \[
          |\pi|+t\le \mathrm{KT}_V(x)^{O(1)}.
        \]
\end{enumerate}
\end{maintheorem}

Mazor and Pass~\cite[Corollary~2]{MP24a} previously established a
connection between program and circuit minimization. They obtain
nonuniform circuits for exact search-$\MCSP$ under a hypothesis on the
complexity of deciding time-bounded Kolmogorov complexity for every
universal machine. By allowing a polynomial loss in circuit size,
\cref{thm:mktp} gives a uniform, expected polynomial-time reduction to
$\mathrm{MKTP}_U$ for a single fixed universal machine $U$.

How much freedom do we have in choosing $U$? Our machine uses more
work tapes than the model of
Allender et al.~\cite{ABK+06} and supports a second mode that exposes
intermediate bits of a computation. It remains open whether, for every
efficient universal machine $V$ in our model, an oracle for
$\mathrm{MKTP}_V$ suffices to recover short programs~on~$V$.

\subsubsection*{One query to range avoidance}

We now have two ways to recover a circuit from its truth table, one
using an $\MCSP$ oracle and the other using an $\mathrm{MKTP}_U$ oracle.
How much additional information would suffice to make both algorithms
deterministic?
We could try all seeds of a pseudorandom generator. The difficulty
is that both searches make adaptive oracle queries.
Even for a fixed truth table, the circuit testing whether a random
tape leads to success may contain $\MCSP$ or $\mathrm{MKTP}_U$ gates.

In \emph{range avoidance}, we are given a Boolean circuit with more
output bits than input bits and asked to find a string outside its
range~\cite{KKMP21,Kor21}.
Korten~\cite{Kor21} showed that a polynomial-time algorithm for range
avoidance would yield explicit constructions of Ramsey graphs, truth
tables of high circuit complexity and pseudorandom generators sufficient
to derandomize $\mathsf{BPP}$. The guarantee that these generators
fool ordinary Boolean circuits need not extend to circuits with oracle gates.
Our next result uses range avoidance directly. A single query suffices
to derandomize both searches, and the circuit in that query contains
no oracle gates.

\begin{maintheorem}[Derandomization via Range Avoidance]
\label{thm:avoid}
Fix $\varepsilon>0$. Given $1^N$, one can construct in deterministic
polynomial time a Boolean circuit
\[
  C_N\colon\bits^{B-1}\to\bits^B
\]
containing no oracle gates.
Given any string $y\in\bits^B\setminus\operatorname{Range}(C_N)$,
the following tasks can be solved deterministically in polynomial time
for every truth table $f$ of length $N$, where $s=\mathcal{B}(f)$.
\begin{enumerate}[leftmargin=*,beginpenalty=10000,midpenalty=10000,topsep=4pt,itemsep=2pt]
  \item \textbf{With an $\MCSP$ oracle}, recover a circuit computing
        $f$ of size $O_\varepsilon(s^{1+\varepsilon})$, improving to
        $O(s\log^3 s)$ when $s=\poly(n)$.
  \item \textbf{With an $\mathrm{MKTP}_U$ oracle}, recover a circuit
        computing $f$ of size $s^{O(1)}$.
\end{enumerate}
\end{maintheorem}

A single random tape for both searches exists by amplification.
For either search, stop a trial after twice the polynomial upper bound
on its expected running time. By Markov's inequality, the probability
that all $N+2$ independent trials time out is at most $2^{-(N+2)}$.
A union bound over both searches and all $2^N$ truth tables shows
that at least half the tapes work for every input.

The challenge is to find such a tape. \Cref{thm:avoid} lets us make
the range avoidance query before seeing the input.
Building on Chen, Hirahara and Ren~\cite{CHR24}, Li~\cite{Li24} gave a
single-valued $\mathsf{FS}_2\mathsf{P}$ algorithm for range avoidance
that works at every input length. Applied to $C_N$, it selects a single
string that works for both searches on every truth table of length $N$.

In the other direction, Hirsch and Volkovich~\cite[Theorem~1]{HV25}
showed that an $\MCSP$ oracle suffices to solve range avoidance with
high probability.

\subsubsection*{The limits of randomization}

We extend the relativization barrier of Ren and Santhanam~\cite{RS22}
to randomized search.

\begin{maintheorem}[Randomized relativization barrier, informal]
\label{thm:oracle-informal}
No randomized polynomial-time search-to-decision reduction for $\MCSP$
with polynomial loss in circuit size can relativize. This holds even
if the recovered circuit need only agree with the given function on
two thirds of its inputs.
\end{maintheorem}

Write $s$ for the minimum cost of an $A$-circuit. \Cref{thm:oracle}
gives a single $A$ ruling out every polynomial loss in $s$. For each
integer $D\geq 1$, \cref{thm:padded} gives an oracle where decision takes
$O(m^D)$ time on $m$-bit inputs but search remains hard up to cost $2s^D$.
With linear-time decision and a budget of $2s$, \cref{cor:oraclelinear}
gives a search lower bound of $2^{\Omega(N/\log N)}$.

Our reduction treats $\MCSP$ as a black box. The proof of Wire
Detection relies on eliminating a binary gate by fixing one input.
An oracle gate may still depend on many inputs after such a restriction.

\subsubsection*{From truth tables to circuits}

Our final results answer \cref{q:sigma2} about saving a single gate.

\begin{maintheorem}[Circuit minimization]
\label{thm:sigma2}
Deciding whether a given Boolean circuit has a smaller equivalent
circuit is $\Sigma_2^P$-complete.
\end{maintheorem}

Hardness persists even when the given circuit is promised
to be at most one gate larger than optimal.
Taking complements immediately resolves the corresponding question
for \mbox{circuit minimality}.

\begin{maincorollary}[Circuit minimality]
\label{cor:pi2}
Deciding whether a given Boolean circuit is of minimum size for the
function it computes is $\Pi_2^P$-complete.
\end{maincorollary}

Both results hold for single-output circuits over either the full
binary basis or the De Morgan basis, under deterministic polynomial-time
many-one reductions.

\subsubsection*{Organization}

\Cref{sec:overview} outlines the search reduction. After the
preliminaries, \cref{sec:wires} develops Wire Detection and uses it
to recover a minimum circuit. \Cref{sec:circuit} applies the same
test to circuit minimization. \Cref{sec:edits,sec:near-linear}
prove \cref{thm:search} over the full binary basis in two stages.
\Cref{sec:extensions} covers fixed agreement, program synthesis,
range avoidance and the relativization barrier. The appendices give
the deferred proofs and the results for the De Morgan basis.

\subsection{Proof Overview}\label{sec:overview}

In this section, we give an overview of our search-to-decision reduction
over the full binary basis. We begin with a simple deterministic reduction
that recovers a minimum circuit in time $2^{O(n+s)}$. We then show how
randomness allows us to obtain a polynomial-time reduction at the expense
of a polynomial loss in circuit size. Finally, we introduce a new
ingredient that brings the size of the recovered circuit down to
$O_\varepsilon(s^{1+\varepsilon})$.

Throughout this section, we are given the truth table of a Boolean
function $f$ on $n$ variables and access to an $\MCSP$ oracle.
By binary search, we can determine $s=\mathcal{B}(f)$, the size of
the minimum circuit for $f$.

\subsubsection{Recovering a minimum circuit}\label{sec:ov-min}

Recall how we recovered a satisfying assignment using a $\mathsf{SAT}$
oracle. At each step, we fixed one variable and asked whether the partial
assignment could still be extended to a satisfying assignment.
Can we adopt a similar strategy for $\MCSP$?

\paragraph{Building the circuit.}
Think of a circuit as a directed acyclic graph (DAG). We would like to
construct this DAG one gate at a time.
Suppose we begin by computing $p_1=x_1\land x_2$. Can we still compute
$f$ using just $s-1$ additional gates? If so, we can safely retain this
gate and proceed to the next one.

More generally, given a partially constructed DAG $D$, let
$\mathsf{Extend}(D,f,B)$ denote the question of whether $D$ can be
extended to a circuit computing $f$ with at most $B$ gates in total.
We start with just the $n$ input variables and maintain the invariant that
$\mathsf{Extend}(D,f,s)=\mathrm{YES}$.

Suppose inductively that we have constructed $i$ gates computing
$p_1,\ldots,p_i$. We can now treat their outputs as additional inputs to
the remainder of our circuit.
We try every possible Boolean operation on every pair of values drawn from
$\{x_1,\ldots,x_n,p_1,\ldots,p_i\}$.
For each candidate $p_{i+1}$, let $D'$ be the DAG obtained by adding the
corresponding gate to $D$. We ask whether
\[
                  \mathsf{Extend}(D',f,s)=\mathrm{YES}.
\]
Equivalently, given $x_1,\ldots,x_n,p_1,\ldots,p_{i+1}$ for free, can we
compute $f$ using at most $s-i-1$ additional gates?
Since our current DAG can be extended to a minimum circuit, some
candidate must succeed. We add any such gate to $D$ and repeat.

There may be many minimum circuits computing $f$. The minimum circuit
witnessing a YES answer may change from one step to
the next, but it must always extend the \emph{entire} DAG constructed
so far.
After $s$ steps, we have recovered a minimum circuit computing $f$.

\paragraph{Simulating Extend using MCSP.}
It remains to show how to answer these queries using an ordinary $\MCSP$
oracle. When $D$ contains no gates,
$\mathsf{Extend}(\emptyset,f,B)=\MCSP(f,B)$.
Can we eliminate the gates of $D$ one at a time?

Over the full binary basis, we can identify an intermediate computation
with its complement. Any gate reading $\neg p$ can instead read
$p$ and absorb the negation into its Boolean operation at no additional
cost. We say that a circuit \emph{supplies} $p$ if it computes
either $p$ or $\neg p$.

We skip candidates that are constant or already supplied by $D$. If a
candidate computes $f$ or $\neg f$, we finish immediately, complementing
the output gate if necessary.
Until then, it suffices to ask whether some circuit of size at most $B$
computes $f$ and supplies every gate value of $D$. The circuit may
compute these values in an entirely different way. As we show in
\cref{lem:finish}, we can always modify such a circuit to extend $D$
without increasing its size.

The following lemma allows us to eliminate one gate at a time.

\begin{lemma}[One-Gate Elimination, informal]\label{ov:onegate}
Suppose $f$ depends on at least two variables.
Let $D'$ be obtained from $D$ by adding one new gate as above. We can
efficiently construct the truth table of a Boolean function $f'$ on three
additional input variables such that
\[
\mathsf{Extend}(D',f,B)
\quad\Longleftrightarrow\quad
\mathsf{Extend}(D,f',B+4).
\]
\end{lemma}

The forward direction is simple. Any extension of $D'$ computing $f$
already computes both $f$ and the value of the newly added gate. We
design $f'$ so that four additional gates suffice to combine these two
values with the three fresh input variables. The heart of the lemma is
establishing the converse. It follows from \cref{prop:tag,lem:finish}.

Let $D_i$ denote the DAG consisting of our first $i$ gates. To decide
whether to keep the proposed second gate, we apply the lemma twice.
\[
\begin{aligned}
\mathsf{Extend}(D_2,f,s)
&\iff \mathsf{Extend}(D_1,f',s+4)\\
&\iff \mathsf{Extend}(\emptyset,f'',s+8)\\
&\iff \MCSP(f'',s+8).
\end{aligned}
\]
We have thus reduced our question to a single $\MCSP$ query.

\paragraph{Where does the reduction break down?}
Fixing a variable in a satisfiability instance leaves us with one fewer
variable to set. Here, each gate we add leaves us with one fewer gate
to construct. But this downward self-reduction in the number of gates
is an \mbox{``upward''} self-reduction in the size of the $\MCSP$ instance.
Each application of the One-Gate Elimination Lemma adds three fresh
input variables, multiplying the truth table length by eight.

For a DAG with $\ell$ gates, our decision query consists of
the truth table of a function on $n+3\ell$ input variables and a size
threshold of $s+4\ell$. The largest query table has length at most
$N\cdot 8^s$.
Since we try only polynomially many candidates at each step, the entire
reduction runs in time $2^{O(n+s)}$. This proves \cref{thm:min} over the
full binary basis.

When $s=O(n)$, we recover a minimum circuit in polynomial time. However,
even for $s=n^2$, the length of our queries becomes prohibitively large.
Can we keep our queries polynomial in length if we are willing to settle
for a slightly larger circuit?

\subsubsection{Recovering a circuit by adaptive counting}
\label{sec:ov-s5}\label{ov:detect}

The difficulty with our previous reduction is that we insisted at every
step that our partially constructed DAG could be extended to a minimum
circuit.
Suppose we relax this requirement. If we are willing to tolerate a larger
circuit, perhaps we can afford to make some incorrect guesses along the
way.
This motivates a considerably simpler test.

\begin{lemma}[Wire Reuse]\label{lem:reuse}
If some minimum circuit for $f$ contains a gate computing $p$, then
\[
                     \mathcal{B}(f\xor p)\leq s+1.
\]
\end{lemma}

The circuit already computes both $f$ and $p$, so a single additional
XOR gate suffices to compute $f\xor p$.
We call the query
\[
 \MCSP(f\xor p,s+1)
\]
the \emph{XOR test}. The query table still has length $N$.
A NO answer tells us that no minimum circuit for $f$ supplies $p$.
A YES answer may be a false positive.

Return to the parity function $f=x_1\xor x_2\xor x_3$.
For $p=x_1\land x_2$, we have
\[
f\xor p=(x_1\lor x_2)\xor x_3.
\]
Thus $p$ passes the XOR test, even though no minimum circuit for $f$
contains a gate computing $p$.
What happens if we add this gate to our DAG anyway?

\paragraph{How many false positives can we tolerate?}
Even after adding $p=x_1\land x_2$, we can still compute $x_1\xor x_2$ and
subsequently $f$. We have wasted one gate, but we have lost none of our
ability to construct a circuit for $f$.
This observation holds more generally.

As before, begin with a DAG consisting of the input variables. Try every
possible Boolean operation on two available values. Whenever a new
intermediate computation passes the XOR test, add the corresponding gate
to our DAG.

Why can we always make progress?
Fix any minimum circuit $C$ computing $f$. Until we have computed $f$,
there must be some gate of $C$ whose operands are available in our DAG but
whose output we have yet to discover. By Wire Reuse, this gate must pass
the XOR test.
False positives may delay us, but they cannot prevent us from
adding this gate.

Now suppose we give ourselves a budget of $L$ gates. If we exhaust this
budget without computing $f$, we have discovered $L$ distinct functions
passing the XOR test, one for each gate we added. In particular, if
fewer than $L$ functions pass the XOR test, we are guaranteed to recover
a circuit for $f$ of size at most $L$.
This argument applies to a much more general class of tests.

\begin{lemma}[Gate Discovery, informal version of \cref{lem:scan}]\label{ov:scan}
Suppose we have a test that accepts every intermediate computation of some
circuit computing $f$. For any positive integer $L$, we can either
\begin{enumerate}[leftmargin=2.5em,topsep=4pt,itemsep=2pt,beginpenalty=10000,midpenalty=10000]
  \item Construct a circuit computing $f$ with at most $L$ gates, or
  \item Produce a list of $L$ distinct functions passing the test.
\end{enumerate}

The procedure takes polynomial time in $N$ and $L$, assuming oracle access
to the test.
\end{lemma}

\paragraph{A first attempt at counting.}
How many distinct functions can pass the XOR test?
Suppose Gate Discovery returns a list of $L$ distinct functions passing
the XOR test. For every $p$ in our list,~we~have
\[
 \mathcal{B}(f\xor p)\leq s+1.
\]
Since $f$ is fixed, distinct choices of $p$ give rise to distinct
functions $f\xor p$. We could therefore upper bound $L$ by counting
circuits of size $s+1$. Unfortunately, this gives only $L\leq s^{O(s)}$.%
\footnote{After discarding irrelevant inputs, each gate can be described
using $O(\log s)$ bits.}

Can we do better by encoding several choices at once?
Choose $p_0,\ldots,p_{r-1}$ independently from our list, allowing repetitions.
We would like to encode all $r$ choices into a single function $G$ of
circuit complexity $O(s)$. Since all our candidates modify the same
function $f$, we might hope to reuse the computation of $f$ across
these modifications.

Take $r+1$ to be a power of two and define
\[
 G=[f\xor p_0,\ldots,f\xor p_{r-1},f],
\]
where the additional address bits specify which entry to evaluate. That is,
\[
 G(x,i)=
 \begin{cases}
   f(x)\xor p_i(x) & 0\leq i<r,\\
   f(x)            & i=r.
 \end{cases}
\]

There are exactly $L^r$ possible functions $G$. Given the truth table
of $G$, we can recover each $p_i$ by XORing the corresponding entry
with the unchanged copy of $f$.

Suppose we could guarantee that $\mathcal{B}(G)=O(s)$. Taking
$r=\Theta(s)$ and counting circuits, we would obtain
\[
                  L^r\leq 2^{O(s\log s)}
                  \quad\Longrightarrow\quad
                  L\leq s^{O(1)}.
\]
This is precisely the polynomial bound we wanted.

\paragraph{Where does this argument fail?}
The XOR test guarantees that each individual entry of $G$ has circuit
complexity at most $s+1$.
Computing the entries separately and selecting the appropriate one gives
only
\[
                         \mathcal{B}(G)=O(s^2).
\]
Although every entry is obtained by modifying the same function $f$,
we have paid for the computation of $f$ separately for each entry.

In fact, exponentially many functions can pass the XOR test. Consider the
parity function on $s+1$ variables. The parity of every nonempty proper
subset of the variables passes the test, since XORing it with $f$
leaves the parity of the remaining variables.

We therefore cannot hope to fit all functions passing the XOR test in
a list of size polynomial in $s$. Instead, we stop Gate Discovery after
collecting $L$ distinct candidates and use this list to modify our test.

\paragraph{Paying for $f$ only once.}
Suppose we have already chosen $p_0$. When choosing $p_1$, knowing that
$f\xor p_1$ has a small circuit tells us very little about the circuit
complexity of
\[
 G=[f\xor p_0,\ f\xor p_1,\ f,\ f].
\]
What we really want to know is whether we can modify the second copy
cheaply while preserving the modification to the first.

This suggests choosing our candidates \emph{adaptively}. Start with
$r+1$ identical copies of $f$ and modify one copy at a time.
\[
\begin{array}{c|cccc}
 &00&01&10&11\\ \hline
G_0&f&f&f&f\\
G_1&f\xor p_0&f&f&f\\
G_2&f\xor p_0&f\xor p_1&f&f\\
G_3&f\xor p_0&f\xor p_1&f\xor p_2&f
\end{array}
\]

\begin{samepage}
Initially, $\mathcal{B}(G_0)=s$, since we can simply ignore the address
bits. If each modification costs only a constant number of gates on
average, then after $r=\Theta(s)$ modifications we have
\[
 \mathcal{B}(G_r)\leq s+O(r)=O(s),
\]
exactly as required by our counting argument.
\end{samepage}

Our goal throughout is to recover a circuit computing $f$. We use
$G_i$ only to determine which candidates to keep in Gate Discovery.
We never need to recover a circuit computing $G_i$.

\paragraph{The cost of modifying one copy.}
Having modified the first $i$ copies, we now wish to replace the copy
of $f$ at address $i$ by $f\xor p$, leaving all other copies unchanged.
Let $z$ denote the address bits and write $M_i(z)=[z=i]$. The resulting function is
$${G_{i+1}(x,z)=G_i(x,z)\xor(M_i(z)\land p(x))}.$$

Let $C_i$ be a circuit of size at most $U$ computing both $G_i$ and $M_i$.
Since $G_i(x,i)=f(x)$, fixing $z=i$ in $C_i$ gives a circuit $C$ computing $f$.
For every intermediate computation $p$ of $C$, some
wire $w$ supplied by $C_i$ satisfies $w(x,i)=p(x)$. Although $w$ may behave
arbitrarily on the other copies, we have
${M_i(z)\land w(x,z)=M_i(z)\land p(x)}$.
We can therefore compute $G_{i+1}$ using just two additional gates,
one AND and one XOR.

This suggests the following modification of our XOR test. Accept a
candidate $p$ whenever
\[
 \mathcal{B}\bigl(G_i\xor(M_i\land p)\bigr)\leq U+2.
\]

The circuit witnessing this inequality may be entirely different from
the original circuit. How do we ensure that it still computes the
selectors needed for subsequent modifications?

\paragraph{Revisiting our exact reduction.}
While we can afford false positives when recovering a circuit for $f$,
we need to preserve the computation of the address indicators exactly.
Fortunately, we only need to enforce the part of the circuit responsible
for indexing. Since there are $r+1=O(s)$ copies, each address consists
of $O(\log s)$ bits. We can therefore compute $M_i$ and all its prefix
indicators using just $O(\log s)$ gates.

Let $D_i$ denote the DAG computing these indicators.%
\footnote{We call the test for the simultaneous availability of prescribed
wires \emph{Wire Detection}. For a single gate computing $p$, we write
$T_p(f)$ for the function $f'$ of \cref{ov:onegate} (see \cref{sec:wires}).}
Our modified test asks whether
\[
             \mathsf{Extend}
             \bigl(D_i,G_i\xor(M_i\land p),U+2\bigr)
             =\mathrm{YES}.
\]
Recall that our exact reduction multiplies the length of the query
table by eight for every gate we enforce. Since $D_i$ contains only
$O(\log s)$ gates, the resulting query has length
\[
 N\cdot 8^{O(\log s)}=N\cdot s^{O(1)}.
\]

Visiting addresses in binary order lets us reuse prefix indicators.
For example, moving from address $010$ to $011$ requires only one
additional AND gate, since we already have the indicator for the
prefix $01$. We charge for each prefix only once. Over all $r$
modifications, the selectors cost at most $2r-2$ gates.

\par\medskip
\begingroup
\setlength{\fboxsep}{10pt}
\noindent\fbox{%
\begin{minipage}{\dimexpr\linewidth-2\fboxsep-2\fboxrule\relax}
\paragraph{The randomized reduction.}
Whenever Gate Discovery returns a list of $L$ candidates, we choose one
uniformly at random and use it to modify the next copy of $f$. This
modification determines the test we use in the next round.

\smallskip
Choose the smallest $r>s$ such that $r+1$ is a power of two.
Initialize $G_0$ with $r+1$ identical copies of $f$, leaving the last
copy unchanged throughout. We will determine $L$ shortly.

For $i=0,\ldots,r-1$, perform the following steps.
\begin{enumerate}[leftmargin=2em,topsep=4pt,itemsep=4pt]
  \item Run Gate Discovery from scratch using the modified XOR test
        against $G_i$. If it returns a circuit computing $f$, output
        it and stop.
  \item Otherwise, choose $p_i$ uniformly at random from the returned
        list of $L$ candidates.
  \item Set
        \[
          G_{i+1}=G_i\xor(M_i\land p_i),
        \]
        update the size budget and discard the list.
\end{enumerate}
If we complete all $r$ modifications without recovering $f$, restart
the procedure.
\end{minipage}%
}\par
\endgroup
\medskip
\noindent
Gate Discovery applies in every round by the two-gate argument above.
The earlier choices $p_0,\ldots,p_{i-1}$ affect the next search only
through the test on $G_i$, which keeps the total cost of the
modifications low. Each invocation of Gate Discovery starts from the
inputs of $f$ and must recompute any earlier candidate it uses.
Only the successful invocation contributes gates to the output circuit.

\paragraph{Why must we succeed?}
Suppose we exhaust all $r$ copies without recovering $f$. Every such
execution produces a final function $G_r$ of circuit complexity at most
\[
\underbrace{s}_{\text{initial function}}
+\underbrace{2r-2}_{\text{selectors}}
+\underbrace{2r}_{\text{modifications}}
<5r.
\]
We can describe each gate by specifying its Boolean operation and its
two inputs. Since there are $O(s)$ available wires, each gate has at
most $W=O(s^2)$ possible descriptions. Hence there are at most $W^{5r}$
possible final functions $G_r$.

\paragraph{Adaptive counting.}
Imagine choosing $r$ independent uniform random numbers
\[
 a_0,\ldots,a_{r-1}\in[L]
\]
before running a trial of our algorithm. Whenever Gate Discovery returns
a list in round $i$, we select the candidate at position $a_i$.%
\footnote{Gate Discovery scans candidates in a fixed order. For each
complement pair, we test and record only the function that vanishes at
the all-zero input.}

There are exactly $L^r$ equally likely sequences of random choices.
Some of these sequences lead us to recover a circuit for $f$. We would
like to count how many lead to failure.

\noindent We claim that distinct sequences leading to failure
produce distinct final functions~$G_r$.\par\nopagebreak

Consider two such sequences and let $i$ be the first position at which
they differ. Since all previous choices agree, Gate Discovery produces
the same list in round $i$. The two sequences select distinct candidates
from this list and therefore modify the $i$-th copy of $f$ differently.
This difference persists throughout the remainder of the algorithm,
since we never modify this copy again.

Since there are at most $W^{5r}$ possible final functions, we obtain
\[
 \Pr[\text{failure}]
 \leq
 \frac{\overbrace{W^{5r}}^{\text{possible final functions}}}
      {\underbrace{L^r}_{\text{possible random choices}}}
 =\left(\frac{W^5}{L}\right)^r.
\]

Taking $L=4W^5$ gives a failure probability of at most $4^{-r}$.
Restarting on failure yields a zero-error randomized algorithm that
recovers a circuit computing $f$ with $O(s^{10})$ gates in expected
polynomial time.

In \cref{sec:common}, we give a more efficient encoding of circuits
that allows us to take $W=O(s)$, improving the circuit size to $O(s^5)$.

\paragraph{Can we do better?}
The exponent five comes from our bound of $5r$ gates for $r$ random
choices. Whether we record one choice per copy or $k$, the cost of
computing $f$ and the selectors stays the same. If we can use just
$k+O(1)$ gates per copy on average, the cost per choice drops to
$1+O(1/k)$.

\subsubsection{Pushing to \texorpdfstring{$s^{1+\eps}$}{s to the power 1+epsilon}}
\label{sec:ov-eps}

Suppose we wish to record two choices $p$ and $q$ in a single copy of
$f$. A natural idea is to replace this copy by
\[
 f\xor p\xor q.
\]
If both $p$ and $q$ are wires of the same restricted circuit, we can
perform this modification using just three additional gates. We first
compute $p\xor q$ and then apply the same two-gate modification as before.

More generally, combining $k$ wires requires $k-1$ XOR gates. Including
the cost of modifying the copy, computing $f$ and the selectors, we
obtain an average cost of at most
\[
 \underbrace{1}_{f}
 +\underbrace{2}_{\text{selectors}}
 +\underbrace{(k-1)}_{\text{combining wires}}
 +\underbrace{2}_{\text{modification}}
 = k+4
\]
gates per copy. If $k$ independent choices from lists of size $L$ gave
$L^k$ distinct modifications of each copy, our counting argument would
now require
\[
 L^k>W^{k+4},\qquad\text{or equivalently}\qquad L>W^{1+4/k}.
\]

\paragraph{Where does our counting argument break down?}
Recall that we previously recorded each random choice in a separate
copy of $f$. Given the final truth table, we could recover every choice
we made.

\begin{samepage}
Once we record several choices in the same copy, we can only recover
their XOR. For example, the two sequences of choices
\[
 (x,y)\qquad\text{and}\qquad (z,x\xor y\xor z)
\]
produce exactly the same modification, since
\[
 x\xor y=z\xor(x\xor y\xor z).
\]
Consequently, $L^k$ distinct sequences of choices need not give rise
to $L^k$ distinct modifications.
\end{samepage}

There is a second difficulty. Even if $p$ and $q$ individually pass our
modified XOR test, they may be false positives witnessed by entirely
different circuits. We have no guarantee that we can cheaply modify a
copy using $p\xor q$.

\paragraph{Counting distinct modifications.}
Our counting argument only requires that we recover the modification
made to each copy. We need not recover the individual choices that
produced it.
This suggests a different approach. First construct a large list of
distinct modifications that we can afford to make, and then choose
uniformly at random from this list.

We can also afford some flexibility in the number of wires we combine.
If we use only $j<k$ wires, the average cost drops to at most $j+4$
gates per copy. Our counting argument now requires only $W^{j+4}$
distinct modifications per copy, up to a constant factor.

\paragraph{Weighting modifications by their cost.}
Saving one gate reduces the number of distinct modifications we need
by a factor of $W$. A modification of cost $j$ is therefore worth $W$
times as much as a modification of cost $j+1$.

More precisely, let $D_j(v)$ be the test that accepts $v$ if we can
compute
\[
 G_i\xor(M_i\land v)
\]
together with the required prefix indicators using at most $U+j+1$
gates. We call any $v$ passing this test an \emph{edit of cost $j$}.

Let $S_j$ be a set of distinct edits of cost $j$. We assign each edit
in $S_j$ weight $W^{-j}$, giving a total weight of
\[
 \sum_{j=0}^k \frac{|S_j|}{W^j}.
\]
In the ideal case, our $L^k$ sequences of choices would produce $L^k$
distinct edits of cost $k$, giving a total weight of
\[
 \frac{L^k}{W^k}=\left(\frac{L}{W}\right)^k.
\]
The following lemma shows how close we can come to this bound even
in the presence of false positives and collisions.

\begin{lemma}[List Merging, informal version of \cref{lem:merge}]\label{ov:merge}
Suppose there exists a circuit $C$ computing $f$ such that, for every
$0\leq j\leq k$, every XOR of $j$ wires supplied by $C$ passes $D_j$,
allowing repetitions.

For integers $k\geq 8$ and $2\leq\lambda\leq W$, let $L=16kW\lambda$.
We can either
\begin{enumerate}[leftmargin=2.5em,topsep=4pt,itemsep=2pt,beginpenalty=10000,midpenalty=10000]
  \item Construct a circuit computing $f$ with $O(kL)$ gates, or
  \item Produce sets $S_0,\ldots,S_k$ of distinct edits at each cost
        satisfying
        \[
         \sum_{j=0}^k\frac{|S_j|}{W^j}
         \geq\lambda^k
         =\left(\frac{L}{16kW}\right)^k.
        \]
\end{enumerate}
\end{lemma}

\paragraph{How do we merge lists?}
Suppose we have found a candidate wire $h$. We recursively search for
edits $v$ satisfying
\[
 D_j(v)=1 \qquad\text{and}\qquad D_{j+1}(v\xor h)=1,
 \qquad 0\leq j<k.
\]
If $h$ is supplied by $C$, these new tests satisfy the hypothesis of
the lemma with $k$ replaced by $k-1$. Even if $h$ is a false positive,
every edit $v$ we find gives us two valid edits, $v$ and $v\xor h$.

How many distinct edits do we obtain by repeating this procedure for
different choices of $h$? Think of $v$ and $v\xor h$ as vertices joined
by an edge labeled $h$. Traversing a path amounts to XORing its edge
labels. If two paths start at the same vertex and end at the same
vertex, the XORs of their labels must agree. By skipping candidates
that are short XORs of previously discovered wires, we can rule out
many such collisions. A counting argument in \cref{sec:merging-proof}
then gives the desired lower bound on the total weight.

\begin{samepage}
\paragraph{Why does the hypothesis hold?}
Recall that we have a circuit $C_i$ of size at most $U$ computing $G_i$
and the required prefix indicators. Since the copy at address $i$ is
still unmodified, fixing $z=i$ in $C_i$ gives a circuit $C$ computing $f$.
For $1\leq j\leq k$, take any $j$ wires $p_1,\ldots,p_j$ supplied by
$C$~and~write
\[
 v=p_1\xor\cdots\xor p_j.
\]
As before, each $p_\ell$ corresponds to a wire $w_\ell$ supplied by $C_i$
satisfying $w_\ell(x,i)=p_\ell(x)$. Hence
\[
 M_i\land v=M_i\land(w_1\xor\cdots\xor w_j).
\]
We can therefore reuse these wires to compute $G_i\xor(M_i\land v)$
using just $j+1$ additional gates. We need $j-1$ XOR gates to combine
the wires, one AND gate to select the desired copy and one final XOR
gate to modify it.
\end{samepage}

Thus $D_j(v)=1$. For $j=0$, the empty XOR is zero and the claim is
immediate. The same circuit $C$ works for every $j$ and every choice
of wires.

\paragraph{Putting it together (\cref{thm:search}).}
Recall that an edit of cost $j$ requires at most $j+4$ gates per copy
on average. To repeat our adaptive counting argument, we would like
to find some~$j$~for~which
\[
 |S_j|>W^{j+4},\qquad\text{or equivalently}\qquad
 \frac{|S_j|}{W^j}>W^4.
\]
If the List Merging Lemma returns sets, their total weight is at
least $\lambda^k$. By averaging, \mbox{some $j$ satisfies}
\[
 \frac{|S_j|}{W^j}\geq\frac{\lambda^k}{k+1}.
\]
This suggests choosing $\lambda$ of order $W^{4/k}$.

To encode the larger final circuit, take $W$ to be a sufficiently
large power of two of order $ks$~and~set
\[
 \lambda=\left\lceil 8W^{4/k}\right\rceil,\qquad L=16kW\lambda.
\]
The List Merging Lemma either recovers a circuit for $f$ or gives us
some $j$ satisfying
\[
 |S_j|\geq\frac{8^k}{k+1}W^{j+4}\geq 2^kW^{j+4}.
\]

We can now run essentially the same randomized reduction as before.
At each copy, invoke List Merging in place of Gate Discovery. If we
recover a circuit for $f$, we are done. Otherwise, choose the smallest
$j$ satisfying $|S_j|\geq 2^kW^{j+4}$ and sample uniformly from the
first $2^kW^{j+4}$ distinct edits in $S_j$ in lexicographic order.

\paragraph{Bounding the probability of failure.}
The only new difficulty is that different copies may be modified at
different costs.
Fix a sequence of costs $\mathbf{j}=(j_0,\ldots,j_{r-1})$ and write
$J(\mathbf{j})=\sum_{i=0}^{r-1}j_i$. If the algorithm fails with these
costs, the final function has circuit complexity at most
\[
 \underbrace{s}_{\text{original function}}
 +\underbrace{(2r-2)}_{\text{selectors}}
 +\underbrace{(r+J(\mathbf{j}))}_{\text{modifications}}
 <4r+J(\mathbf{j}).
\]
There are therefore at most $W^{4r+J(\mathbf{j})}$ possible final
functions. As before, each final function uniquely determines every
modification we made.

Since we choose the cost before sampling the edit in each round,
the probability of any particular failed execution with these costs is
\[
 \prod_{i=0}^{r-1}\frac{1}{2^kW^{j_i+4}}
 =\frac{1}{2^{kr}W^{4r+J(\mathbf{j})}}.
\]
Summing over all possible sequences of costs gives
\[
 \begin{aligned}
 \Pr[\text{failure}]
 &\leq \sum_{\mathbf{j}\in\{0,\ldots,k\}^r}
 \underbrace{W^{4r+J(\mathbf{j})}}_{\text{possible final functions}}
 \cdot
 \underbrace{\frac{1}{2^{kr}W^{4r+J(\mathbf{j})}}}_{\text{probability of each}}\\[4pt]
 &=\sum_{\mathbf{j}\in\{0,\ldots,k\}^r}2^{-kr}
 =\left(\frac{k+1}{2^k}\right)^r.
 \end{aligned}
\]
The factors involving $J(\mathbf{j})$ cancel for each cost sequence.
The extra factor of $2^k$ in each round lets us sum over all $k+1$
possible costs.

\paragraph{Circuit size.}
The circuit returned by the successful invocation of List Merging
has size
\[
 O(kL)=O(k^2W^{1+4/k})=O(k^3s^{1+4/k}).
\]
One trial takes $N\,\poly(n)s^{O(k^2)}$ time. Choosing a constant
integer $k\geq\max\{8,4/\eps\}$ gives a circuit of size
\[
 \boxed{O_\eps(s^{1+\eps})}
\]
in expected time $N\cdot\poly_\eps(n,s)$, proving \cref{thm:search}
over the full binary basis.

For \cref{cor:polylog}, we take $k=\max\{8,\lceil\log s\rceil\}$,
obtaining $O(s\log^3 s)$ gates in $N^{1+o(1)}$ expected time whenever
$\log^3 s=o(n)$. The full proof
doubles the depth to $2k$ to leave spare choices for range avoidance.
This preserves both bounds.

Over the De Morgan basis we store the $k$ choices in separate copies.
Selecting among them costs about two gates per choice. This gives
the exponent $2+\eps$.

\subsection{Related Work}
\label{sec:related}

\paragraph{MCSP and meta-complexity.}
Kabanets and Cai~\cite{KC00} connected the $\mathsf{NP}$-hardness
of $\MCSP$ to circuit lower bounds.
Subsequent work has revealed close connections between $\MCSP$, natural
proofs~\cite{RR97}, learning~\cite{CIKK16,OS17,HN23},
cryptography~\cite{ABK+06,AD17,S20,LP20,LP21},
derandomization~\cite{LP22} and hardness
magnification~\cite{OS18,OPS19,MMW19,CJW19}. Considerable progress has
also been made towards establishing hardness for restricted circuit
classes, multi-output functions and partial truth
tables~\cite{HOS18,I20b,ILO20,H22}. Under a cryptographic assumption
and two circuit lower bound assumptions, Hirahara and
Ilango~\cite[Theorem~I.1]{HI25} proved that $\MCSP$ is
$\mathsf{NP}$-hard under deterministic nonadaptive quasipolynomial-time
reductions. On the algorithmic side, Mazor and Pass~\cite{MP24c}
and Hirahara, Ilango and Williams~\cite{HIW24}
obtained nonuniform algorithms beating brute-force enumeration for
compression problems.

\paragraph{Downward self-reducibility.}
The study of self-reducibility goes back to Schnorr~\cite{S76} and
Meyer and Paterson~\cite{MP79}. Hemaspaandra et al.~\cite{HNOS96}
showed that if $\mathsf{E}\ne\mathsf{NE}$, there are languages in
$\mathsf{NP}$ for which search reduces to decision despite the
absence of self-reducibility.

Allender and Hirahara~\cite[Lemma~4]{AH17} approximate circuit size by
fixing input variables and querying $\MCSP$ on shorter truth tables.
Ilango~\cite[Theorem~54]{I20} gives a bottom-up search-to-decision
reduction for De Morgan formulas using truth tables of length at most
$2N$. Over the full binary basis, each gate we fix in our exact
reduction multiplies the truth table length by eight.

\paragraph{Time-bounded Kolmogorov complexity.}
Hirahara, Kabanets, Lu and Oliveira~\cite{HKLO24} give average-case
search-to-decision reductions for $K^t$ and its randomized analogue
$rK^t$. Their reductions recover a shortest program subject to a
given time bound. The result for $K^t$ assumes that $\mathsf{E}$
requires exponential-size circuits, while the result for $rK^t$ is
unconditional. In \cref{thm:mktp}, we approximate the sum of program
length and running time on every input.

\paragraph{Relativization.}
Hirahara and Watanabe~\cite{HW16} studied the limitations of
oracle-independent reductions to $\MCSP$. Ren and Santhanam~\cite{RS22}
subsequently initiated a systematic study of relativization barriers in
meta-complexity, separating deterministic search from decision for $\MCSP$.

Ilango~\cite{I21} observed that their oracle separation extends to
the Minimum Formula Size Problem, for which he gave a deterministic
polynomial-time search-to-decision reduction. Our results exhibit a
similar phenomenon for circuits. Moreover, our separation holds even
for randomized algorithms allowed to err on one third of the inputs.

\paragraph{\texorpdfstring{$\Sigma_2^P$}{Sigma-2-P}-completeness of minimization.}
Umans~\cite{U01} established the $\Sigma_2^P$-completeness of DNF
minimization. Buchfuhrer and Umans~\cite{BU11} subsequently proved
completeness for unrestricted Boolean formula minimization under
polynomial-time Turing reductions. Jaakkola~\cite{J26} recently
strengthened this to many-one reductions. For circuit gate count,
Hemaspaandra and Schnoor~\cite[Corollary~2.8]{HS11} give a classification
into polynomial-time solvable and coNP-hard cases.

Feldman, de Kleer and Matei~\cite[Section~7]{FKM19} study circuit
synthesis. Their hardness argument for single-output circuits restricts
each gate to fan-out one. In our setting, a gate may feed arbitrarily
many other gates. Our wire test lets us control which intermediate
computations are available for reuse.

\section{Preliminaries}\label{sec:prelim}

Let $[m]=\{1,\ldots,m\}$. We write $[E]$ for the indicator of $E$.
All logarithms are to base two.

We identify a Boolean function $f\colon\bits^n\to\bits$, $n\ge 1$,
with its truth table of length $N=2^n$. We order the inputs
lexicographically and number the rows from $0$ to $N-1$. For two
functions $p$ and $q$ on the same inputs, we write $pq$ for their
pointwise AND and $p\xor q$ for their pointwise XOR.

Let $g_0,\ldots,g_{2^a-1}$ be Boolean functions on $n$ variables.
We denote the concatenation of their truth tables by
\[
 G=[g_0,\ldots,g_{2^a-1}],\qquad G(x,i)=g_i(x).
\]
Here $i\in\{0,\ldots,2^a-1\}$ is written in binary using $a$ bits.
We order the rows of $G$ first by $i$ and then by $x$.

\subsection{Boolean circuits}\label{sec:pre-circuits}

We view a circuit $C$ as a sequence of gates in topological order.
Each gate reads input variables or outputs of preceding gates.
We refer to the input variables and gate outputs as \emph{wires}.
We allow unrestricted fan-out, and the same wire may feed both inputs
of a gate. We designate one wire as the output of $C$. The size $|C|$
is the number of gates in $C$.

We consider two bases. The \emph{full binary basis} consists of all
sixteen Boolean functions of two bits. The \emph{De Morgan basis}
consists of binary AND and OR gates and unary NOT gates. We denote
the minimum size of a circuit computing $f$ over these bases by
$\mathcal B(f)$ and $\mathcal U(f)$, respectively.

In either basis, the only functions of size zero are the projections
$x_i$. A negated input $\neg x_i$ costs one gate. Constants cost one
gate over the full binary basis and two over the De Morgan basis,
where we can compute $0$ as $x_1\land\neg x_1$ and $1$ as
$x_1\vee\neg x_1$.

Of the sixteen binary functions, ten depend on both inputs. We
partition these into two classes.
\begin{itemize}[leftmargin=2em,topsep=4pt,itemsep=3pt]
\item An \emph{AND-type} gate computes AND up to complementation of
      its inputs and output. These are the eight functions for which
      one output value occurs on exactly one input pair.
\item An \emph{XOR-type} gate computes XOR or its complement.
\end{itemize}
For each input of an AND-type gate, there is a value that forces
the output to a constant regardless of the other input. We call this
the \emph{controlling value} of that input. For an XOR-type gate,
fixing either input leaves the other input or its complement.

\begin{fact}\label{pre:sources}
In either basis, an $s$-gate circuit uses at most $s+1$ inputs per output.
\end{fact}

\begin{proof}
Discard all gates that have no path to the output. If no gates remain,
the output is an input variable. Otherwise, let $r\le s$ be the number
of remaining gates. Each of these gates except the output gate feeds
at least one other gate. Of the $2r$ possible input positions, at least
$r-1$ read gate outputs. This leaves at most $r+1\le s+1$ positions
for input variables.
\end{proof}

\begin{fact}\label{pre:size}
For every $f\colon\bits^n\to\bits$, we have $\mathcal B(f)<3N$ and
$\mathcal U(f)=O(N)$. In either basis, $O(n)$ queries to $\MCSP$
suffice to determine $\CC(f)$.
\end{fact}
\begin{proof}
Consider the complete decision tree for $f$ that queries the variables
in order. If the two children of a node querying $x_i$ compute $u$
and $v$, the node computes
\[
                 (\neg x_i\land u)\vee(x_i\land v).
\]
This takes three gates over the full binary basis, since the first AND
gate can absorb the negation of $x_i$. There are $N-1$ internal nodes,
and all leaves can share the same two constants. Thus
\[
                    \mathcal B(f)\le 3(N-1)+2<3N.
\]
Over the De Morgan basis we need at most $n$ additional gates to
compute the negated inputs. In either basis, binary search over the
possible sizes takes $O(\log N)=O(n)$ queries.
\end{proof}

We encode thresholds in binary. We charge for writing each query
in full and one step for the answer. In particular, a query on
$n+k$ variables requires writing a truth table of length $2^k N$.

\subsection{Prescribing wires}\label{sec:pre-wires}

Let $H,p_1,\ldots,p_\ell$ be Boolean functions of the same $n$
variables and let $P=(p_1,\ldots,p_\ell)$. We write $P,p$ for the
list obtained by appending $p$ to $P$.

For a wire computing $p$, we refer to $p$ and $\neg p$ as its two
\emph{signs}. Two functions agree \emph{up to sign} if they are equal
or complementary.

Over the full binary basis, a gate that reads $\neg p$ can read $p$
instead and absorb the negation into its Boolean operation. We can
therefore identify an intermediate computation with its complement.
The output wire must still compute $H$ itself.

\begin{definition}\label{def:supply}
A circuit $C$ over the full binary basis \emph{supplies} $p$ if
one of its wires computes $p$ or $\neg p$. We say that $C$ supplies
$P$ if it supplies $p_i$ for every $i\in[\ell]$. We define
\[
 \cost{H}{P}=\min\{\,|C| : C\text{ computes }H\text{ and supplies }P\,\}.
\]
\end{definition}

We will also consider circuits given $P$ as \emph{free sources}.
Such a circuit receives $p_1(x),\ldots,p_\ell(x)$ along with the
input bits of $x$, and we count only the additional gates.
By \cref{pre:sources}, a single output computed with $s$ additional
gates uses at most $s+1$ distinct sources, counting both the input
bits and the $p_i$.

In $\cost{H}{P}$ we count all gates of $C$, including those used
only to supply $P$. The circuit may compute the $p_i$ in any order
and share gates with the computation of $H$. In particular,
$\cost{H}{P}\ge \mathcal B(H)$, and
\[
 \cost{H}{P}=\mathcal B(H)
 \quad\Longleftrightarrow\quad
 \text{some minimum circuit for $H$ supplies every wire in $P$.}
\]

\section{Wire Detection}\label{sec:wires}

Suppose we want a circuit for $H(x)$ to supply a prescribed list of
wires. Over the full binary basis, \cref{prop:tag} gives conditions
under which a single $\MCSP$ query suffices to test this requirement.
Each wire adds three control bits to the input and exactly four gates
to the cost of computing $H$ and supplying the list.

For a single wire $p$, introduce three fresh control bits $a,b,d$ and
define
\[
 Q_p(a,b,d)=d\wedge\neg\bigl(b\wedge(a\xor p)\bigr),\qquad
 T_p(H)=H\xor Q_p(a,b,d).
\]
Given $H$ and $p$, we can compute $T_p(H)$ with four gates
(XOR, NAND, AND and XOR). If we have $\neg p$ instead, the first XOR
can absorb the negation.

\begin{samepage}
\begin{lemma}[Wire Detection]\label{prop:tag}
Let $H$ be a Boolean function of $x$ that depends on at least two
variables. Let $P=(p_1,\ldots,p_\ell)$ be a list of nonconstant Boolean
functions of $x$.\par\nopagebreak
Suppose that each wire in $P$ can be supplied using at most one gate
given the original inputs and the preceding wires in the list.

For each $i\in[\ell]$, introduce three fresh variables $a_i,b_i,d_i$
and define
\[
 T_P(H)=H\xor\bigoplus_{i=1}^{\ell}Q_{p_i}(a_i,b_i,d_i).
\]
Then
\begin{equation}\label{eq:tag}
 \mathcal B(T_P(H))=\cost{H}{P}+4\ell.
\end{equation}
\end{lemma}
\end{samepage}

This gives the query in \cref{sec:ov-min}. To test $\cost{H}{P}\le B$,
we query $\MCSP$ on $T_P(H)$ with $n+3\ell$ variables and threshold
$B+4\ell$. Taking $B=\mathcal{B}(H)$ tests whether
some minimum circuit for $H$ supplies all the wires in $P$.

\subsection{Recovering a minimum circuit}\label{sec:minimum}

To recover a minimum circuit, we use \cref{prop:tag} as a black box.
We test each new wire together with all previously accepted wires.

\begin{proof}[Proof of \cref{thm:min} over the full binary basis]
We handle constants and literals directly. Otherwise, we determine
$s=\mathcal B(f)$ by binary search.

Let $P=(p_1,\ldots,p_i)$ list the functions computed by the gates
we have constructed so far. Starting with the empty list, we maintain
the invariant
\[
 \cost{f}{P}=s.
\]
At each iteration, fix a minimum circuit $C$ computing $f$ and supplying
$P$. The invariant guarantees that such a circuit exists, though it may
change from one iteration to the next.

We try every Boolean operation on every pair of available wires, skipping
constants and values already supplied by our circuit. Thus the wires
in $P$ are distinct up to complementation and none is a constant or a
literal. They require $i$ distinct gates of $C$. Until we supply $f$,
the output gate of $C$ accounts for one more gate, so $i+1\leq s$.

If a candidate computes $f$ or $\neg f$, we return the circuit
immediately, complementing the final gate if necessary. Otherwise, for
a candidate $p_{i+1}$, let $P'=(p_1,\ldots,p_i,p_{i+1})$ and query
\[
 \MCSP\bigl(T_{P'}(f),s+4(i+1)\bigr).
\]
By \cref{prop:tag}, the answer is YES exactly when appending $p_{i+1}$
preserves the invariant. On a YES answer, we retain the gate and repeat
with $P'$.

To see why we always make progress, consider the first gate of $C$ in
topological order whose output we do not yet supply. We already supply
both its inputs, so we can try this gate, absorbing any input negations
into its operation. Either we finish or $C$ witnesses a YES answer.
We therefore finish within $s$ iterations and the circuit we return
is minimum.

Each query involves at most $n+3s$ variables. Since the number of
candidates per iteration and the work per truth table row are polynomial
in $n+s$, the total running time is $2^{O(n+s)}$.
\end{proof}

\subsection{Proof of the Wire Detection Lemma}\label{sec:wire-proof}

We remove one term $Q_p$ at a time. Removing the first term saves at
least four gates. If we save five or more, we can spend one gate to
recompute $p_1$. The key to the proof is that if we save exactly four,
some minimum circuit for the remaining function already supplies $p_1$.

\begin{lemma}[Deletion]\label{lem:delete}
Let $H$ and $p$ be Boolean functions of $x$, where $H$ depends on at least
two variables and $p$ is nonconstant. Introduce three fresh variables
$a,b,d$ and define
\[
 T_p(H)=H\xor\bigl(d\land\neg(b\land(a\xor p))\bigr).
\]
Then
\[
 \mathcal B(T_p(H))\geq\mathcal B(H)+4.
\]
Moreover, equality holds if and only if some minimum circuit computing
$H$ supplies $p$.

The statement remains valid when both circuits are given the same
arbitrary Boolean functions of $x$ and their complements as additional
inputs.
\end{lemma}

\begin{proof}[Proof of \cref{prop:tag} assuming \cref{lem:delete}]
We prove the identity by induction on $\ell$, allowing the same free
sources on both sides. These may be arbitrary functions of $x$ alone,
given in both signs. We may use them along with the original inputs
and the preceding wires to supply each $p_i$ in at most one gate.
This lets us treat $p_1$ as a free source when we recurse on the
remaining list.

For the upper bound, start with a circuit computing $H$ and supplying
every wire in $P$. We can compute each $Q_{p_i}$ using three gates and
XOR it with the current output using one additional gate. This gives
\[
 \mathcal B(T_P(H))\leq\cost{H}{P}+4\ell.
\]

For the lower bound, the case $\ell=0$ is immediate. Suppose $\ell\geq 1$.
Write $P'=(p_2,\ldots,p_\ell)$ and $G=T_{P'}(H)$, so that
\[
 T_P(H)=T_{p_1}(G).
\]
Let $C$ be a minimum circuit computing $T_P(H)$.

\paragraph{Step 1. Recovering the first wire.}
Since setting $d_2,\ldots,d_\ell$ to zero recovers $H$, the function
$G$ depends on at least two variables. By \cref{lem:delete},
\[
 \mathcal B(G)\leq |C|-4.
\]
If the inequality is strict, we can afford one additional gate to
supply $p_1$. If equality holds, \cref{lem:delete} gives us a minimum
circuit for $G$ that already supplies $p_1$. In either case, we can
compute $G$ and supply $p_1$ using at most $|C|-4$ gates.

\paragraph{Step 2. Recovering the remaining wires.}
If an input already supplies $p_1$, we apply the induction hypothesis
directly to $P'$. Otherwise, remove a gate supplying $p_1$ and give
the circuit $p_1$ and $\neg p_1$ as free sources. We now compute $G$
with at most $|C|-5$ gates, and $P'$ satisfies the one-gate hypothesis
with these additional sources. By induction, we can compute $H$ and
supply $P'$ using at most
\[
 |C|-5-4(\ell-1)\text{ gates}.
\]
The gate we removed may have depended on many earlier gates. Since
$p_1$ is first in the list, we can instead compute it directly from
the original inputs and the initial free sources using at most one
gate. If this is the output gate, we choose its sign to compute $H$.
We absorb negations at all other uses. This gives
\[
\begin{aligned}
 \cost{H}{P}&\leq |C|-5-4(\ell-1)+1\\
             &=|C|-4\ell.
\end{aligned}
\]
This establishes the desired lower bound.
\end{proof}

\subsection{Proof of the Deletion Lemma}\label{sec:deletion-proof}

\paragraph{Why the simpler test fails.}
For a proposed nonconstant wire $p$, try the output
$H\xor b(a\xor p)$, where juxtaposition denotes AND. Given $H$ and $p$,
three more gates suffice. Take
\[
                  H=(x\vee y)z,\qquad p=(\neg y)z.
\]
Two gates are necessary and sufficient for $H$. If the first gate
supplied $p$, the output gate would have to compute $H$ from $x$ and
$p$, which do not determine $H$. Yet
\[
                H\xor b(a\xor p)=H(x\xor b,y,z)\xor ab
\]
takes only five gates. The new variable can change what happens
\emph{inside} the old computation.

\paragraph{The role of the third control bit.}
In the simpler test, setting $b=0$ makes the output independent of
$a$. With the third control bit, we can make $a$ irrelevant while
leaving either $b$ or $d$ set to one.
\[
 \begin{array}{c|c}
 (b,d) & T_p(H)\\ \hline
 (1,0) & H\\
 (0,1) & \neg H\\
 (1,1) & H\xor\neg(a\xor p)
 \end{array}
\]
In the last row, changing $a$ flips the output for every $x$. We will
use the first two rows to force the three control gates onto one chain
and the last row to recover $p$.

\paragraph{Restrictions and gate elimination.}
We use Ilango's reverse gate elimination argument~\cite[Section~IV]{I20b}.
Write $F|_\rho$ for the restriction of $F$ by a partial assignment
$\rho$. All circuits have access to the same additional inputs as in
\cref{lem:delete}. These depend only on $x$, so fixing the controls
leaves them unchanged.

Fixing one input to a gate leaves a constant, the other input or its
complement. We can delete the gate, propagating constants and absorbing
negations into subsequent gates. Since the outputs we retain depend on
at least two variables, we can negate an output by complementing the
last gate or using the opposite sign of a free source. In a minimum
circuit every gate reaches the output, reads two distinct wires and
depends on both arguments. A gate reading the same wire twice or
ignoring an argument could be deleted in the same way.

\paragraph{Forcing a gate to a constant.}
Suppose the output is independent of a control bit $v$ and all paths
from $v$ to the output pass through a gate $J$. If for every $x$ we
can choose $v$ to force $J$ to the same constant, we can replace $J$
by that constant. The choice of $v$ may depend on $x$, but the circuit
never has to compute it.

In particular, suppose that for each $x$, changing $v$ flips one
input of $J$ and leaves the other unchanged. If $J$ is AND-type, we
can force the controlling value on the first input. If $J$ is XOR-type,
we can force its output to zero.

\begin{lemma}[Three deletions from two variables]\label{lem:silent}
Let $H(x)$ be as in \cref{lem:delete}, and let $G(x,u,v)$ be a Boolean
function satisfying the following conditions.
\begin{enumerate}[leftmargin=*,topsep=4pt,itemsep=2pt]
\item Fixing $u$ and $v$ in all four possible ways yields at least three
      distinct functions of $x$.
\item There exist $w\in\{u,v\}$ and $c\in\{0,1\}$ such that
      $G|_{w=c}\in\{H,\neg H\}$.
\end{enumerate}
Then $\mathcal B(G)\geq\mathcal B(H)+3$.
\end{lemma}

\begin{proof}
Let $C$ be a minimum circuit computing $G$. By symmetry, suppose
$G|_{u=c}\in\{H,\neg H\}$. Once we fix $u=c$, we can choose $v$
freely without affecting the output.

At least two gates receive $u$ or $v$. Otherwise, fixing $u$ and $v$
would yield at most two distinct functions, contradicting the first
hypothesis. If there are at least three such gates, setting $u=c$
and fixing $v$ arbitrarily eliminates them all.

It remains to consider the case of exactly two such gates. We can
force at least one of them to become constant.
\begin{itemize}[leftmargin=*,topsep=4pt,itemsep=4pt]
\item \textbf{If $u$ and $v$ feed into a common gate,} fixing both
      variables forces this gate to become constant.
\item \textbf{Otherwise,} $v$ feeds a unique gate. Its other input
      cannot depend on $v$, since this would create a cycle. We can
      choose $v$ for each $x$ to force this gate to a constant as above.
\end{itemize}
If the forced gate feeds the other gate of the pair, both inputs to
that gate are fixed, so it too becomes constant. Since $H$ is
nonconstant, propagating the constant toward the output must eliminate
a third gate outside the pair.

If we obtain $\neg H$, we absorb the output negation as before.
In either case, $\mathcal B(G)\geq\mathcal B(H)+3$.
\end{proof}

\begin{proof}[Proof of \cref{lem:delete}]
Let $C$ be a minimum circuit computing $T_p(H)$. Since $T_p(H)$
depends on each of $a,b,d$, fixing any one of them deletes at least
one gate. We want to apply \cref{lem:silent} to the remaining two
variables.

For example, setting $a=0$ gives
\[
 T_p(H)|_{a=0}=H\xor\bigl(d\land\neg(b\land p)\bigr).
\]
The four choices of $(b,d)$ yield $H,\neg H$ and $H\xor\neg p$,
and setting $d=0$ recovers $H$ independently of $b$.
\Cref{tab:controls} gives all four restrictions we will use.
\begin{table}[!ht]
\centering
\small
\renewcommand{\arraystretch}{1.4}
\begin{tabular*}{\linewidth}{@{\extracolsep{\fill}}ccll@{}}
\toprule
Restriction $\rho$ & Remaining variables & Distinct functions obtained & Further restriction \\
\midrule
$a=0$ & $b,d$ & $H,\neg H,H\xor\neg p$ & $d=0$ yields $H$ \\
$a=1$ & $b,d$ & $H,\neg H,H\xor p$ & $d=0$ yields $H$ \\
$b=1$ & $a,d$ & $H,H\xor p,H\xor\neg p$ & $d=0$ yields $H$ \\
$d=1$ & $a,b$ & $\neg H,H\xor p,H\xor\neg p$ & $b=0$ yields $\neg H$ \\
\bottomrule
\end{tabular*}
\caption{Each of the four restrictions satisfies the hypotheses of \cref{lem:silent}.}
\label{tab:controls}
\end{table}

Since $p$ is nonconstant, the three functions in each row are distinct.
For every restriction $\rho$ in \cref{tab:controls}, we obtain
\[
 \underbrace{\mathcal B(H)+3
 \leq\mathcal B(T_p(H)|_\rho)}_{\text{\cref{lem:silent}}}
 \leq |C|-1.
\]
Combining the bounds gives
\[
 \boxed{\mathcal B(T_p(H))\geq\mathcal B(H)+4.}
\]

If some minimum circuit for $H$ supplies $p$, the four gates in our
construction attain this bound.

It remains to prove the converse. Suppose
\[
 |C|=\mathcal B(H)+4.
\]
\begin{enumerate}[leftmargin=1.8em,topsep=8pt,itemsep=8pt]
\item We will show that each control feeds a unique gate.
\item We then trace the paths from the gate receiving $a$
      and show that they all reach the rest of the circuit through a single
      edge.
\item The gates receiving $b$ and $d$ must both lie on this chain.
\item Finally, we recover $p$ from the wire entering the chain.
\end{enumerate}

\paragraph{Step 1. Each control feeds a unique gate.}
Both inequalities above must be tight for each of the four restrictions
in \cref{tab:controls}. Each restriction eliminates exactly one gate,
so each of $a,b,d$ has fan-out one.

Let $A,B,D$ denote the unique gates into which $a,b,d$ feed,
respectively. We make three further observations.
\begin{enumerate}[leftmargin=1.8em,topsep=8pt,itemsep=8pt]
\item \textbf{The gates $A,B,D$ are distinct.}\\*
If two fresh variables fed into the same gate, fixing the third variable
as in \cref{tab:controls} would leave at most two distinct functions,
a contradiction.
\item \textbf{The gate $A$ is XOR-type.}\\*
Otherwise, setting $a=0$ or $a=1$ would force $A$ to a constant.
This would eliminate $A$ and an immediate successor, whereas each
restriction eliminates exactly one gate.
\item \textbf{At $b=1$, $B$ passes its other input up to complementation.}\\*
The same holds for $D$ at $d=1$. If either gate became constant, we
could again eliminate at least two gates.
\end{enumerate}

\paragraph{Step 2. A single edge into the rest of the circuit.}
Set $(b,d)=(1,0)$. The output is $H$, independently of $a$.
Since $A$ is XOR-type and $a$ feeds only $A$, we can choose $a$
separately for each $x$ to force $A$ to zero. Replacing $A$ by zero
and fixing $b,d$ eliminates $A,B,D$.

We can delete only one more gate. A fifth would give a circuit for
$H$ of size $\mathcal B(H)-1$.

On each path from $A$ to the output of $C$, consider the first gate
outside $\{A,B,D\}$. Since any intervening gates have their control
inputs fixed, the constant output of $A$ propagates through them,
allowing us to eliminate this first gate.
Such a gate must exist since $H$ is nonconstant.

\begin{enumerate}[leftmargin=1.8em,topsep=8pt,itemsep=8pt]
\item \textbf{Every such path must reach the same gate $J$.}\\*
Otherwise, we could eliminate at least two additional gates, giving
five eliminations in total.
\item \textbf{Every such path must enter $J$ through the same input.}\\*
Otherwise, $J$ becomes constant. Follow a path from $J$ to the output
until it leaves $\{A,B,D,J\}$, as it must since $H$ is nonconstant.
The constant propagates through any intervening control gates, giving
a fifth deletion at the first gate outside this set.
\end{enumerate}
If a path from $A$ branched before reaching $J$, the branches would
have to merge again before entering $J$ through that single input.
They cannot merge at $B$ or $D$, since each has only one input
besides its control bit. Thus there is a unique chain from $A$ to
$J$, with no other outgoing edges from the gates before $J$ on the
chain.

\paragraph{Step 3. Both $B$ and $D$ lie on the chain.}
Suppose $D$ lies outside the chain. Again set $(b,d)=(1,0)$, so
the output is $H$ independently of $a$. The only possible gate between
$A$ and $J$ is $B$, which passes its other input up to complementation
when $b=1$. Thus, for each fixed $x$, changing $a$ flips the chain
input of $J$ and leaves its other input unchanged.

Every path from $a$ to the output passes through $J$. We can therefore
choose $a$ separately for each $x$ to force $J$ to a constant.
Replacing $J$ by that constant makes $A$ unnecessary, and fixing $b,d$
eliminates $B,D$. Propagating the constant from $J$ now gives a fifth
deletion as in Step~2, a contradiction.

The same argument shows that $B$ lies on the chain. This time, setting
$(b,d)=(0,1)$ yields $\neg H$ independently of $a$, while $D$ passes
its other input up to complementation.

\paragraph{Step 4. Recovering $p$.}
Let $w$ be the other input to $A$ and $r$ the other input to $J$.
Since $a,b,d$ enter the circuit only along the chain, both $w$ and
$r$ depend only on $x$. We draw $B$ before $D$ below. The argument
does not depend on their order.
\[
\setlength{\unitlength}{1pt}
\begin{picture}(366,50)
  \put(0,11){\makebox(30,0)[r]{$w(x)$}}
  \put(35,11){\vector(1,0){30}}
  \put(65,0){\framebox(26,22){$A$}}
  \put(78,45){\makebox(0,0){$a$}}
  \put(78,38){\vector(0,-1){16}}
  \put(91,11){\vector(1,0){36}}
  \put(127,0){\framebox(26,22){$B$}}
  \put(140,45){\makebox(0,0){$b$}}
  \put(140,38){\vector(0,-1){16}}
  \put(153,11){\vector(1,0){36}}
  \put(189,0){\framebox(26,22){$D$}}
  \put(202,45){\makebox(0,0){$d$}}
  \put(202,38){\vector(0,-1){16}}
  \put(215,11){\vector(1,0){36}}
  \put(251,0){\framebox(26,22){$J$}}
  \put(264,45){\makebox(0,0){$r(x)$}}
  \put(264,38){\vector(0,-1){16}}
  \put(277,11){\line(1,0){14}}
  \put(301,11){\makebox(0,0){$\cdots$}}
  \put(311,11){\vector(1,0){19}}
  \put(335,11){\makebox(30,0)[l]{$T_p(H)$}}
\end{picture}
\]

Fix $x$. The rest of the circuit sees the controls only through the
single bit entering $J$ from the chain. Changing $a$ when $b=d=1$
flips the output. Hence the rest of the circuit must either preserve
this bit or negate it.

Now fix $a=b=1$ and change $d$ from zero to one. The output changes
from $H(x)$ to $H(x)\xor p(x)$, so it flips exactly when $p(x)=1$.
It flips if and only if the bit entering $J$ from the chain flips.
Whether that bit flips depends only on $w(x)$. Thus $p$ is a unary
Boolean function of $w$, and since $p$ is nonconstant,
\[
 \boxed{w=p\quad\text{or}\quad w=\neg p.}
\]

Eliminate $A,B,D,J$ as in Step~2. The wire $w$ survives, since it
enters $A$ from outside the chain. If a gate producing $w$ became
unnecessary, we could delete a fifth gate. The resulting circuit
computes $H$, supplies $p$ and has size $|C|-4=\mathcal B(H)$.
\end{proof}

\paragraph{Why we require two essential variables.}
Take $H=\neg x_1$ and $p=x_2$.
Using XNOR with $x_1$ in the last gate gives $T_p(H)$ in four gates.
All five inputs are essential, so $\mathcal B(T_p(H))=4=\mathcal B(H)+3$.

\paragraph{Why equality matters.}
Return to $H=(x\vee y)z$ and $p=(\neg y)z$. The circuit
\[
                  H(x\xor bd,y,z)\xor d\xor a(bd)
\]
computes $T_p(H)$ in seven gates by reusing $bd$. By \cref{lem:delete},
six gates would imply that some two-gate circuit for $H$ supplies $p$,
which we ruled out above. Thus this circuit is minimum, yet $b$ and
$d$ feed the same gate.

\section{From Wire Detection to Circuit Minimization}\label{sec:circuit}

In \cref{sec:minimum}, each prescribed wire multiplied the length of
the truth table by eight. When the input is a circuit, we can attach
the Wire Detection gadget directly at a cost of just four gates per
wire. This lets us prescribe an entire partial computation.

Given a formula with $k$ existential variables, we construct a partial
circuit that can always be completed with $k+1$ additional gates.
Any completion using only $k$ gates must choose one wire for each
existential variable. These choices encode an assignment. We prove
\cref{thm:sigma2,cor:pi2} over the full binary basis here and give
the changes for the De Morgan basis in \cref{sec:dm}.

\subsection{Prescribing a partial computation}\label{sec:prescribe}

An extension of $D$ retains all its gates, appends new gates and
designates an output. As in \cref{sec:ov-min}, $\mathsf{Extend}(D,F,B)$
asks whether such an extension can compute $F$ using at most $B$ gates
in total.

\begin{lemma}\label{lem:finish}
Let $D$ have $q$ gates with values $P=(p_1,\ldots,p_q)$ in topological
order. No two of the $p_i$ are equal or complementary, and none is a
constant or a literal. Suppose $F$ is a nonconstant function of the
same inputs and $D$ does not supply $F$.

If $t$ is the minimum number of additional gates needed to extend $D$
to compute $F$, then
\[
 \boxed{\mathcal B(T_P(F))=5q+t.}
\]
\end{lemma}

\begin{proof}
We first show that $\cost{F}{P}=q+t$. An extension using $t$ additional
gates computes $F$ and supplies $P$, giving the upper bound.

Conversely, let $C$ compute $F$ and supply $P$. For each $p_i$, choose
one gate of $C$ supplying it. Such a gate exists since $p_i$ is neither
a constant nor a literal, and the $q$ chosen gates are distinct.

Start with $D$, omit the chosen gates and append all other gates of $C$
in their original topological order. Whenever a gate reads the output
of a removed gate, use the corresponding wire of $D$, absorbing any
negation into the operation. The output gate of $C$ survives since
$D$ does not supply $F$. Thus $t\leq |C|-q$.

Each $p_i$ takes one gate given the inputs and preceding wires.
Also, $F$ depends on at least two variables since it is nonconstant
and the inputs of $D$ already supply every literal. By \cref{prop:tag},
\[
 \mathcal B(T_P(F))=\cost{F}{P}+4q=(q+t)+4q.\qedhere
\]
\end{proof}

\paragraph{One-gate elimination.}
We can now derive \cref{ov:onegate}. By \cref{lem:finish},
\[
 \mathsf{Extend}(D,F,B)\iff \mathcal B(T_P(F))\leq B+4q.
\]
Suppose appending a gate computing $p$ gives $D'$ satisfying the lemma
with $F$. Let $F'=T_p(F)$ and give extensions of $D$ access to its
three fresh inputs. Since $F'$ depends on all three, $D$ cannot supply
it. Up to renaming, $T_{(P,p)}(F)=T_P(F')$, so
\begin{align*}
 \mathsf{Extend}(D',F,B)
 &\iff \mathcal B(T_{(P,p)}(F))\leq B+4(q+1)\\
 &\iff \mathcal B(T_P(F'))\leq (B+4)+4q\\
 &\iff \mathsf{Extend}(D,F',B+4).
\end{align*}

\subsection{Encoding an existential assignment}\label{sec:encode-assignment}

We reduce from the standard $\Sigma_2^P$-complete problem of deciding
whether an $\exists\forall$-quantified DNF is true.
Equivalently, given a CNF formula $\Phi(z,y)=\bigwedge_{j=1}^m C_j(z,y)$,
we ask whether some assignment to $z=(z_1,\ldots,z_k)$ makes the
remaining formula unsatisfiable. That is, whether
\begin{equation}\label{eq:winning-assignment}
 \exists\alpha\in\bits^k\quad\forall y\quad\neg\Phi(\alpha,y).
\end{equation}
We call such an assignment $\alpha$ \emph{winning}.

Without loss of generality, assume $k,m\geq 1$ and that each clause
is nonempty and contains each variable at most once.

\paragraph{Forcing a choice.}
Introduce $k+1$ \emph{private variables} $a_0,\ldots,a_k$. We will
make $F$ depend on all of them while each source available to the
extension depends on at most one. These sources are the original
inputs and the gate outputs of $D$. By \cref{pre:sources}, $k$ additional
gates can use at most $k+1$ sources for a single output. Thus an extension
computing $F$ with $k$ gates must use exactly one source for each private
variable.

\paragraph{Saving a gate.}
We will construct two wires $W_0$ and $E$ in $D$. Of the private
variables, $W_0$ depends only on $a_0$ and $E$ depends on none.
Our target is
\[
 F=W_0\vee E\vee\bigvee_{i=1}^k a_i.
\]
Taking the OR of these $k+2$ wires costs $k+1$ gates. To save a gate,
we must avoid reading $E$ separately. For each $i\in[k]$ we give the
extension two alternatives to reading $a_i$ directly. For $b\in\bits$,
compute in $D$
\[
 U_{i,b}=E\wedge[z_i\ne b],\qquad W_{i,b}=a_i\vee U_{i,b}.
\]
Choosing $W_{i,\alpha_i}$ for each $i$ encodes $\alpha$.
Since $z\ne\alpha$ exactly when some $z_i\ne\alpha_i$,
\begin{equation}\label{eq:wire-choice}
 \bigvee_{i=1}^k W_{i,\alpha_i}
 =\left(\bigvee_{i=1}^k a_i\right)\vee\bigl(E\wedge[z\ne\alpha]\bigr).
\end{equation}
Whenever $z\ne\alpha$, the OR already includes $E$. At $z=\alpha$,
each chosen wire simply carries $a_i$.

\paragraph{The role of the slack variables.}
We use a single \emph{enable bit} $e$ to switch the formula on and off.
Taking $E=e\wedge\Phi(z,y)$ would make $E$ vanish at $z=\alpha$ for
every winning $\alpha$. But if $\Phi$ were unsatisfiable, $E$ would
be constant, violating the hypotheses of \cref{lem:finish}.

Give each clause $C_j$ its own \emph{slack variable} $r_j$ and define
\[
 L_j=r_j\vee C_j(z,y),\qquad
 E=e\wedge\bigwedge_{j=1}^m L_j,\qquad
 W_0=a_0\vee\bigvee_{j=1}^m r_j.
\]
When all slack variables are zero, $E=e\wedge\Phi(z,y)$ and $W_0=a_0$.
If any slack variable is one, $W_0$ forces $F$ to be one. We can then
use the slack variables to distinguish intermediate gate values without
affecting $F$. In particular, setting them all to one gives $E=e$.

\paragraph{Building $D$.}
Compute $L_j$ by an OR chain starting with $r_j$ and adding one literal
of $C_j$ at a time, absorbing its sign into the gate. Start the AND
chain for $E$ with $e$ and the OR chain for $W_0$ with $a_0$.
Each $U_{i,b}$ and $W_{i,b}$ takes one gate. Thus $D$ has
$q=\sum_{j=1}^m |C_j|+2m+4k$ gates, where $|C_j|$ counts literals.

\subsection{Proof of Theorem~\ref{thm:sigma2}}\label{sec:circuit-proof}

\begin{proof}
Membership in $\Sigma_2^P$ follows by guessing a smaller circuit and
verifying that the two circuits agree on every input. For hardness,
we reduce from \eqref{eq:winning-assignment} using the circuit $D$
of \cref{sec:encode-assignment}.

\paragraph{Step 1. Characterizing when we can save a gate.}
Let $t$ be the minimum number of gates we must append to $D$ to compute
$F$. We have seen that $t\leq k+1$. Setting $e$ and all slack variables
to zero gives $F=\bigvee_{i=0}^k a_i$. Thus $F$ depends on all $k+1$
private variables. Each source depends on at most one, so $t\geq k$.

We claim that $t=k$ exactly when a winning assignment exists.
For a winning $\alpha$, we have
\[
 F=W_0\vee\bigvee_{i=1}^k W_{i,\alpha_i}.
\]
If $W_0=1$, both sides equal one. Otherwise, all slack variables vanish,
so $E=1$ implies $\Phi(z,y)=1$ and hence $z\ne\alpha$. Substituting
$E\wedge[z\ne\alpha]=E$ into \eqref{eq:wire-choice} gives the claimed
identity. Taking the OR of these $k+1$ wires requires only $k$ gates.

Conversely, suppose $k$ gates suffice. The extension must use exactly
one source for each private variable, leaving no room to read $e$ or
$E$ directly. For $i\in[k]$, the only sources depending on $a_i$ are
$a_i,W_{i,0},W_{i,1}$. If the extension uses $W_{i,b}$, set $\alpha_i=b$.
If it uses $a_i$, choose $\alpha_i$ arbitrarily.

Suppose $\Phi(\alpha,y)=1$ for some $y$. Fix this $y$ and set
$z=\alpha$. Setting all private and slack variables to zero gives
\[
 F=E=e.
\]
Every selected source is zero for both values of $e$. For $i\in[k]$
this follows from $z_i=\alpha_i$. The source for $a_0$ is either
$a_0$ itself or a gate in the OR chain for $W_0$. No choice of binary
gates can distinguish two inputs that agree on every selected source,
yet changing $e$ changes $F$. Thus $\alpha$ is winning.

\paragraph{Step 2. Verifying the hypotheses of \cref{lem:finish}.}
By Step~1, $F$ is nonconstant and $D$ does not supply it. It remains
to check the gates of $D$. Equality and complementation survive every
restriction, so we first set all slack variables to one
(see \cref{tab:slack-restriction}).
\par\medskip
\noindent\begin{minipage}{\linewidth}
\captionsetup{type=table}
\centering
\small
\renewcommand{\arraystretch}{1.15}
\begin{tabular*}{0.82\linewidth}{@{\extracolsep{\fill}}ll@{}}
\toprule
Gate in $D$ & Restricted function \\
\midrule
Any gate in the OR chain for $L_j$ & $1$ \\
Any gate in the OR chain for $W_0$ & $1$ \\
Any gate in the AND chain for $E$ & $e$ \\
$U_{i,b}$ & $e\wedge[z_i\ne b]$ \\
$W_{i,b}$ & $a_i\vee(e\wedge[z_i\ne b])$ \\
\bottomrule
\end{tabular*}
\caption{Gate values in $D$ when $r_1=\cdots=r_m=1$.}
\label{tab:slack-restriction}
\end{minipage}
\par\medskip

The functions in the last two rows are nonconstant, nonliteral and
pairwise distinct. None is the complement of another, since all vanish
when $e$ and the private variables are zero. No chain gate can supply
any of these functions, since each chain gate restricts to $1$ or $e$.

To distinguish the chain gates, consider their dependence on the
variables before the restriction.
\begin{itemize}[leftmargin=*,topsep=4pt,itemsep=4pt]
\item A gate in the $L_j$ chain depends exactly on $r_j$ and the
      variables seen so far in $C_j$.
\item A gate in the $W_0$ chain depends exactly on $a_0$ and the slack
      variables seen so far.
\item Each gate in the chain for $E$ depends on $e$ and, among the
      slack variables, precisely those corresponding to the clauses
      included so far. To see the dependence on $r_j$, falsify $C_j$
      and set $e$ and all other slack variables to one.
\end{itemize}
These sets are distinct and each has size at least two. Since
complementation preserves them, the chain gates also satisfy the
hypotheses of \cref{lem:finish}.

\paragraph{Step 3. Applying Wire Detection.}
Let $P$ list the $q$ gate values of $D$ in topological order.
Extend $D$ to compute $F$ using $k+1$ gates, then append four gates
per wire in $P$ to compute $T_P(F)$. The $3q$ fresh control bits are
distinct from all inputs of $F$, including the private variables.
The circuit has size $M=5q+k+1$. By \cref{lem:finish} and Step~1,
\[
 \mathcal B(T_P(F))=5q+t=
 \begin{cases}
 M-1 & \text{if a winning assignment exists},\\
 M   & \text{otherwise}.
 \end{cases}
\]
The construction takes polynomial time in the length of the formula.
\end{proof}

\begin{proof}[Proof of \cref{cor:pi2}]
Circuit minimality is the complement of the problem in \cref{thm:sigma2}.
\end{proof}

The version with an arbitrary threshold $B$ is also $\Sigma_2^P$-complete.
Given $(C,B)$, accept if $B\geq |C|$. Otherwise, guess an equivalent
circuit of size at most $B$ and verify it as above. Hardness follows
by taking $B=M-1$. The truth table of the constructed circuit can have
exponential length, so this gives no hardness conclusion for $\MCSP$.

\section{Recovering a Circuit by Adaptive Counting}\label{sec:edits}

Let $s=\mathcal B(f)$. In \cref{sec:ov-s5}, we obtained a bound of
$O(s^{10})$ by naming both inputs of every gate. A backwards traversal
lets us describe a circuit with $q$ gates by naming only $q+1$ wires.
With this encoding, our zero-error randomized reduction recovers a
circuit computing $f$ with $O(s^5)$ gates in expected time
$N\cdot\poly(n,s)$ using an $\MCSP$ oracle.

Here and in \cref{sec:near-linear}, we handle $s\leq 1$ by checking
the inputs and all one-gate circuits.

\subsection{Gate Discovery}\label{sec:discovery}

Gate Discovery treats the test for candidate gates as a black box.
Here each call takes a single $\MCSP$ query. Later we implement such
a test using an $\mk_U$ query.

\begin{lemma}[Gate Discovery]\label{lem:scan}
Fix a Boolean basis of bounded fan-in. Let $f\colon\bits^n\to\bits$ be
a Boolean function and let $\mathcal T$ be a test on $n$-variable Boolean
functions. Suppose there exists a circuit $C$ computing $f$ such that
every gate of $C$ computes a function accepted by $\mathcal T$.

Then, for every positive integer $L$, a deterministic algorithm given
the truth table of $f$ and oracle access to $\mathcal T$ can either
\begin{enumerate}[leftmargin=2.5em,topsep=4pt,itemsep=2pt]
\item construct a circuit computing $f$ with at most $L$ gates, or
\item produce an ordered list of $L$ distinct Boolean functions accepted by $\mathcal T$.
\end{enumerate}
The algorithm makes $\poly(n,L)$ queries to $\mathcal T$ and runs in
time $N\cdot\poly(n,L)$.
\end{lemma}

\par\medskip
\begingroup
\setlength{\fboxsep}{10pt}
\noindent\fbox{%
\begin{minipage}{\dimexpr\linewidth-2\fboxsep-2\fboxrule\relax}
\textbf{Gate Discovery}\par\smallskip
\emph{Input.} The truth table of $f$, oracle access to a test
$\mathcal T$ and a list size $L$.
\begin{enumerate}[leftmargin=2em,topsep=4pt,itemsep=4pt]
\item Initialize a fresh DAG consisting of the input variables and any
      freely available constants.
\item If $f$ is already available, return the corresponding circuit.
\item While the DAG has fewer than $L$ gates, scan all possible gates
      on the available wires in a fixed order. Compare the truth table
      of each candidate $h$ with that of $f$.
      \begin{itemize}[leftmargin=1.5em,topsep=2pt,itemsep=2pt]
      \item If $h=f$, return the resulting circuit.
      \item If the truth table of $h$ is not already available and $h$
            passes $\mathcal T$, add the gate to the DAG and repeat
            step 3 with the enlarged set of wires.
      \end{itemize}
      If a complete scan adds no gate, report failure.
\item After adding $L$ gates, return their truth tables in order of discovery.
\end{enumerate}
\end{minipage}%
}\par
\endgroup

\begin{proof}
Fix a circuit $C$ as in the hypothesis. Until we compute $f$, consider
the first gate of $C$ in topological order whose output is missing.
Its inputs are available and its output passes $\mathcal T$, so the
scan cannot stall.

If we compute $f$ within $L$ iterations, we return the resulting
circuit. Otherwise, the $L$ gates we have added give $L$ distinct
functions accepted by $\mathcal T$.

At each iteration we have at most $n+L+2$ available values. Since the
fan-in is bounded, we try only $\poly(n,L)$ gates. Evaluating a gate
and comparing its truth table with those already available takes
$N\cdot\poly(n,L)$ time, giving the claimed bounds.
\end{proof}

Over the full binary basis, we also stop if $h=\neg f$, complementing
the final gate. Suppose that for every wire $p$ of $C$, both $p$ and
$\neg p$ pass the test.

For each pair $\{h,\neg h\}$, we choose the unique representative
\[
 \widehat h=h\xor h(0^n)
\]
that vanishes at the all-zero input. We test $\widehat h$ and, if
accepted, store it by complementing the candidate gate's operation
if necessary. Since gates can absorb input negations, the proof of
\cref{lem:scan} still applies. This convention simplifies the XOR
sums in the next section.

\subsection{Encoding choices using copies of \texorpdfstring{$f$}{f}}\label{sec:copies}

Each invocation of Gate Discovery searches for a circuit computing
$f$. Whenever it returns a list, we choose a candidate at random
from this list and record it in one copy of $f$. We use the resulting
truth table to define the test for the next invocation.

\paragraph{Making copies.}
Introduce $a\geq 2$ fresh address variables $z=(z_1,\ldots,z_a)$ and
let $r=2^a-1$. We think of $G_0(x,z)=f(x)$ as consisting of $r+1$
copies of $f$. We will modify the first $r$ copies one at a time,
leaving the last copy unchanged.

Let $M_i=[z=i]$ denote the indicator of the $i$-th copy. For
$0\leq i<r$, we record the candidate $h_i$ chosen for copy $i$ by setting
\[
 G_{i+1}=G_i\xor(M_i\land h_i).
\]
The last copy gives us $f$. XORing it with copy $i$ recovers $h_i$.
We keep the truth table of $G_i$ and never need to construct a
circuit for it.

\paragraph{Prefix indicators.}
If a circuit for $G_i$ supplies $M_i$ and $h_i$, two additional gates
suffice to compute $G_{i+1}$. To keep the cost of computing the
indicators small, we reuse the prefixes that consecutive addresses
share. Write $i$ in binary as $i_1,\ldots,i_a$, most significant bit
first. For each $j\in[a]$, define
\[
 M_{i,j}=[z_1=i_1,\ldots,z_j=i_j].
\]
At full length, $M_{i,a}=M_i$. The first indicator $M_{i,1}$ is a
literal, and for every $j\geq 2$,
\[
 M_{i,j}=M_{i,j-1}\land[z_j=i_j].
\]
We maintain the list $P_i=(M_{i,2},\ldots,M_{i,a})$ and write
$d_i=|P_{i+1}\setminus P_i|$ for the number of new indicators needed
at the next address. Each costs at most one gate, since an AND-type
gate can absorb the negations of its inputs.

We visit the addresses in increasing order, so the addresses with
any given prefix form a single interval. We therefore pay for each
prefix only once. Including the initial list and the final transition
to the unchanged copy, we have
\[
 (a-1)+\sum_{i=0}^{r-1}d_i=\sum_{j=2}^a 2^j=2r-2.
\]
Of these $2r-2$ indicators, we need to prescribe only the $a-1$
indicators in $P_i$ at any given step.

\paragraph{The invariant.}
Let $t\geq\mathcal B(f)$ be a given upper bound. Throughout the
algorithm, we maintain a size bound $U_i$ satisfying
\[
 \boxed{\cost{G_i}{P_i}\leq U_i.}
\]
Initially, since $G_0(x,z)=f(x)$ and computing the indicators in $P_0$
requires $a-1$ additional gates, we can set $U_0=t+a-1$.

To modify the $i$-th copy, we test a candidate function $h$ of $x$ as follows.
\begin{equation}\label{eq:one}
 \boxed{\mathcal T_i(h)=1
 \iff \mathcal B\bigl(G_i\xor(M_i\land h)\mid P_i\bigr)\leq U_i+2.}
\end{equation}
We require a small circuit for the modified function that still supplies
the indicators in $P_i$. We do not require this circuit to supply $h$.

The indicators satisfy the hypotheses of \cref{prop:tag}, and the
unchanged copy of $f$ ensures that the modified function depends on
at least two variables. Thus a single $\MCSP$ query with threshold
$U_i+2+4(a-1)$ implements the test. The extra $4(a-1)$ gates are
needed only for the query and do not enter the next size bound.

\paragraph{Gate Discovery applies.}
There is a single circuit $C$ computing $f$ for which both signs
of every wire pass $\mathcal T_i$. To see this, fix a circuit $C_i$
of size at most $U_i$ computing $G_i$ and supplying every wire in
$P_i$, as guaranteed by the invariant. Since we have yet
to modify the $i$-th copy, $G_i(x,i)=f(x)$. Setting $z=i$ in $C_i$ and
propagating constants gives the desired circuit $C$.

Let $w(x,z)$ be a wire of $C_i$ and let $h(x)=w(x,i)$. Since $w$
and $h$ agree when $z=i$,
\[
 M_i\land w(x,z)=M_i\land h(x).
\]
Since $C_i$ already supplies both $M_i$ and $w$, we can compute
$G_i\xor(M_i\land h)$ using just two additional gates. Hence $h$
passes $\mathcal T_i$, as does $\neg h$ by the same argument.
Every wire of $C$ is the restriction of a wire of $C_i$ up to
complementation, so \cref{lem:scan} applies with representatives.

\paragraph{The invariant is preserved.}
Every candidate $h_i$ accepted by $\mathcal T_i$ preserves the
invariant, even a false positive. By \eqref{eq:one},
\[
 \cost{G_{i+1}}{P_i}\leq U_i+2.
\]
We can supply the new indicators in $P_{i+1}$ with at most $d_i$
additional gates, so
\[
 \cost{G_{i+1}}{P_{i+1}}\leq U_i+2+d_i.
\]
We set $U_{i+1}=U_i+2+d_i$. The circuit witnessing the invariant
may change entirely after each modification.

\paragraph{The total cost.}
After modifying all $r$ copies, the resulting function $G_r$ satisfies
\begin{equation}\label{eq:total-edit-cost}
 \mathcal B(G_r)\leq
 \underbrace{t}_{\text{original circuit}}
 +\underbrace{2r}_{\text{modifications}}
 +\underbrace{(2r-2)}_{\text{prefix indicators}}
 =t+4r-2.
\end{equation}

\subsection{The randomized reduction}\label{sec:randomized-reduction}

We describe one trial for a fixed integer budget $2\leq t\leq 3N$.
Using an upper bound lets us choose the same parameters for all
$n$-variable functions with $\mathcal B(f)\leq t$. For an individual
target, we can take $t=\mathcal B(f)$ by binary search with an $\MCSP$
oracle (\cref{pre:size}).

\paragraph{Setting the parameters.}
By \cref{pre:sources}, $f$ depends on at most $t+1$ inputs. We use
$m=\min\{n,t+1\}$ inputs for every target. This lets us name an input
using $O(\log t)$ bits and count failed trials for all targets together.
To identify the essential inputs, we compare the two restrictions of
$f$ for each variable. We keep the essential inputs in increasing
order and pad with dummy inputs to reach $m$. Substituting a retained
input for every irrelevant input in a circuit for $f$ preserves its
output without increasing its size.

The trial uses only this normalized function, still denoted by $f$.
We restore the original input names in the output circuit, assigning
dummy inputs to unused variables.

Choose the smallest number of address bits $a$ for which
\[
 r=2^a-1>t.
\]
Then $a\geq 2$ and $t<r\leq 2t+1$. By \eqref{eq:total-edit-cost},
the final table costs at most $t+4r-2<5r$ gates, fewer than five
gates per choice on average. We will choose a power of two
$L=O(t^5)$ in \cref{sec:common}.

\par\medskip
\begingroup
\setlength{\fboxsep}{10pt}
\noindent\fbox{%
\begin{minipage}{\dimexpr\linewidth-2\fboxsep-2\fboxrule\relax}
\paragraph{One trial.}
Initialize $G_0(x,z)=f(x)$ and $U_0=t+a-1$, as in \cref{sec:copies}.

For each $i=0,\ldots,r-1$, perform the following steps.
\begin{enumerate}[leftmargin=2em,topsep=4pt,itemsep=4pt]
\item Run Gate Discovery from scratch with test $\mathcal T_i$ and
      list size $L$. If it returns a circuit for $f$, output it and stop.
\item Otherwise, use $\log L$ fresh random bits to select a position
      uniformly in the ordered list. Let $h_i$ be the function at
      that position.
\item Set
      \[
       G_{i+1}=G_i\xor(M_i\land h_i),\qquad U_{i+1}=U_i+2+d_i.
      \]
      Discard the list and proceed to the next copy.
\end{enumerate}
If all $r$ iterations are completed, report failure.
\end{minipage}%
}\par
\endgroup
\par\medskip
\noindent
The previous choices $h_0,\ldots,h_{i-1}$ influence Gate Discovery
only through the test $\mathcal T_i$. Each invocation starts from the
inputs of $f$ and must recompute any earlier candidate it uses.
Over $r$ rounds we may construct up to $rL$ gates. Only the successful
invocation contributes gates to the output circuit, so it has at most
$L$ gates.

\paragraph{Running time.}
Each application of Gate Discovery makes $\poly(m,L)$ queries to
$\mathcal T_i$. Since $P_i$ consists of $a-1$ prefix indicators,
\cref{prop:tag} gives an $\MCSP$ query on $m+a+3(a-1)=m+4a-3$
variables for each such test. The length of each query table is
\[
 2^{m+4a-3}=O(Nt^4).
\]
Since $r=O(t)$ and $L$ is polynomial in $t$, the total running time,
including the time to write the queries, is $N\cdot\poly(n,t)$.

\subsection{Bounding the probability of failure}\label{sec:common}

A failed trial uses $r\log L$ random bits and produces a function
$G_r$ of circuit complexity less than $5r$. We show that a description
of a circuit computing $G_r$ determines all the random bits used by
the trial. We will choose $L$ so that this description saves two bits
per iteration on average.

Recall that the final truth table is
\[
 G_r=[f\xor h_0,\ldots,f\xor h_{r-1},f].
\]
The unchanged copy lets us recover $f$ and every selected candidate.
\begin{equation}\label{eq:read}
 \begin{aligned}
  f(x)&=G_r(x,r),\\
  h_i(x)&=G_r(x,i)\xor G_r(x,r)\qquad (0\leq i<r).
 \end{aligned}
\end{equation}
To recover the random bits, we will need to find the position of
each $h_i$ in the list from which we selected it.

\paragraph{Encoding a circuit.}
We traverse the circuit backwards from its output. When we encounter
a gate for the first time, we describe its operation and recursively
describe its two inputs. Only input variables and previously visited
gates need to be named.

\begin{lemma}[Circuit Encoding]\label{lem:code}
Let $p,B$ be positive integers and let $W$ be a power of two satisfying
$W\geq 128(p+B)$. Every Boolean function $f$ on $p$ variables
satisfying $\mathcal B(f)\leq B$
admits a circuit description of length $(B+1)\log W$ bits from which a
circuit computing $f$ can be recovered in time $\poly(p,B,\log W)$.
\end{lemma}

\begin{proof}
Let $C$ be a circuit computing $f$ with $q\leq B$ gates, all reachable
from the output. Starting at the output, perform a depth-first traversal
of $C$, expanding both inputs of each gate on its first visit.
An input variable or a previously visited gate ends the branch.
The resulting ordered binary tree
has $q$ internal nodes and $q+1$ leaves.

We encode the tree in preorder.
\begin{itemize}[leftmargin=*,topsep=4pt,itemsep=3pt,
                beginpenalty=10000,midpenalty=10000]
\item \textbf{Tree structure.} Write one bit per node indicating
      whether it is an internal node or a leaf.
\item \textbf{Internal nodes.} Write four bits specifying the gate's
      Boolean operation.
\item \textbf{Leaves.} Write $\lceil\log(p+B)\rceil$ bits naming an
      input variable or a completed gate.
\end{itemize}
Since the circuit is acyclic, any gate encountered for a second time
must have already been completely traversed. We number the gates in
the order in which their traversals are completed. At a leaf, the
decoder looks up the indicated input or completed gate. After reading
both children of an internal node, it creates the corresponding gate.

The total description length in bits is at most
\[
 \underbrace{2q+1}_{\text{tree structure}}
 +\underbrace{4q}_{\text{gate operations}}
 +\underbrace{(q+1)\lceil\log(p+B)\rceil}_{\text{leaves}}
 \leq (B+1)\log W.
\]
The decoder stops when the tree is complete, so we
can pad the description with zeros to obtain the desired length.
\end{proof}

\paragraph{Adaptive counting.}
Here each list has exactly $L$ candidates. In \cref{sec:near-linear},
both the size and the contents of the list may depend on our previous
choices. A failed trial may then leave some random bits unread.
We record these bits as well so that we can recover the entire tape.

\filbreak
\begin{lemma}[Adaptive Counting]\label{lem:records}
Let $A$ be an algorithm with input $f\in\mathcal F$ and a uniformly
random tape $\rho\in\bits^R$. At iteration $i$, $A$ deterministically
constructs an ordered list of $2^{b_i}$ distinct candidates from $f$
and the previous choices. It uses the next $b_i$ bits to select a
candidate $h_i$ by its position. The algorithm uses no other randomness.

Suppose that for every failed trial there is a string of $R-S$ bits
from which, given $f$, we can recover the sequence of selected
candidates and the unused suffix of $\rho$. Then for each $f\in\mathcal F$,
\[
 \Pr_\rho[A(f;\rho)\text{ fails}]\leq 2^{-S}.
\]
If a single decoder can also recover $f$ from the string alone, then
\[
 \Pr_\rho[\exists f\in\mathcal F\text{ such that }A(f;\rho)
             \text{ fails}]\leq 2^{-S}.
\]
\end{lemma}

\begin{proof}
Given $f$ and the string, replay $A$ up to each successive choice.
The previous choices determine the next list and its size. Since its
entries are distinct, the position of the recorded candidate $h_i$
uniquely determines the next $b_i$ bits. Appending the unused suffix
recovers $\rho$. This replay is only for counting and may use the same
oracle as $A$.

For fixed $f$, at most $2^{R-S}$ of the $2^R$ tapes can cause failure.
If the string also determines $f$, we can recover the tape without
knowing the input in advance. The same count then bounds the number
of tapes that cause failure on at least one input in $\mathcal F$.
\end{proof}

\paragraph{Bounding the failure probability.}
Write $\nextpow{x}$ for the smallest power of two at least $x$.

\begin{proposition}\label{prop:warm}
Fix $n$ and an integer $2\leq t\leq 3N$. Let $W=\nextpow{4096t}$
and $L=4W^5$. On any $n$-variable function $f$ with $\mathcal B(f)\leq t$,
one trial of \cref{sec:randomized-reduction} runs in time
$N\cdot\poly(n,t)$ and either returns a circuit computing $f$ with at
most $L=O(t^5)$ gates or reports failure.

With probability at least $1-4^{-r}$, the same random tape succeeds
for all such $f$.
\end{proposition}

\begin{proof}
Suppose the algorithm reports failure. The final function $G_r$ has
$m+a$ variables and circuit complexity at most $5r-1$. Since
$m\leq t+1\leq r$, $a\leq r$ and $r\leq 2t+1$, we have
\[
 W\geq 128(m+a+5r-1).
\]
By \cref{lem:code}, we can describe a circuit computing $G_r$ in
$5r\log W$ bits. This costs $5\log W$ bits per iteration on average.
To save two bits per iteration, we chose $L=4W^5$, so that
\[
 R=r\log L=5r\log W+2r.
\]
Evaluating the circuit and applying \eqref{eq:read} recovers both
the normalized target and every selected candidate. Inputs with the
same normalization fail on exactly the same tapes. Applying
\cref{lem:records} to the family of normalized targets with $S=2r$
therefore gives
\[
 \boxed{\Pr_\rho[\text{failure on some }f\text{ with }\mathcal B(f)\leq t]
 \leq 2^{-2r}=4^{-r}.}
\]
Since $W=O(t)$, we have $L=O(t^5)$. The remaining bounds follow
from \cref{sec:randomized-reduction}.
\end{proof}

Take $t=s=\mathcal B(f)$ and repeat independently on failure. The
expected number of trials is at most $1/(1-4^{-r})<2$. Since we
return a circuit only after verifying its truth table, this gives a
zero-error randomized reduction that recovers a circuit computing
$f$ with $O(s^5)$ gates in expected time $N\cdot\poly(n,s)$.

The fifth power comes from spending at most five gates per choice
on average. In the next section, we show how to record several choices
in one copy even when different choices give the same XOR.

\section{Recovering a Circuit of Size \texorpdfstring{$O_\varepsilon(s^{1+\varepsilon})$}{O epsilon of s to the power 1+epsilon}}\label{sec:near-linear}

We now prove \cref{thm:search} and \cref{cor:polylog} over the full
binary basis. Each round selects one edit from a list of distinct
XORs. The number of wires we combine can vary across rounds.

\subsection{Testing edits at different costs}\label{sec:many-choices}

Fix an iteration $i$ of the algorithm in \cref{sec:edits}. Recall that
we maintain the invariant
\[
 \cost{G_i}{P_i}\leq U_i.
\]
Given $j\geq 1$ wires of a circuit for $G_i$ supplying $P_i$, we can
compute their XOR using at most $j-1$ gates and modify the $i$-th
copy using two more. This suggests the following test for each $j\geq 0$.
\begin{equation}\label{eq:test}
 \boxed{D_j(v)=1
 \iff \mathcal B\bigl(G_i\xor(M_i\land v)\mid P_i\bigr)\leq U_i+j+1.}
\end{equation}
We call $v$ an \emph{edit of cost $j$} if $D_j(v)=1$. The cost
specifies an upper bound of $j+1$ additional gates. The same edit
may be available at several costs.

The test $D_1$ is precisely $\mathcal T_i$ from \cref{sec:copies}.
We include $D_0$ for the empty XOR, which will serve as the base case
of our recursion. As in \cref{sec:copies}, a single $\MCSP$ query
with threshold $U_i+j+1+4(a-1)$ implements $D_j$.

\begin{claim}\label{clm:edit-tests}
There exists a circuit $C$ computing $f$ such that, for every $j\geq 0$
and every choice of $j$ wires $h_1,\ldots,h_j$ supplied by $C$, allowing
repetitions,
\[
 D_j(h_1\xor\cdots\xor h_j)=1.
\]
\end{claim}

\begin{proof}
By our invariant, there exists a circuit $C_i$ of size at most $U_i$
computing $G_i$ and supplying every wire in $P_i$. Since we have yet
to modify the $i$-th copy, setting $z=i$ in $C_i$ and propagating
constants yields a circuit $C$ computing $f$.

Fix any $j\geq 1$ wires $h_1,\ldots,h_j$ supplied by $C$. For each
$\ell\in[j]$, there exists a wire $w_\ell$ supplied by $C_i$ such that
$h_\ell(x)=w_\ell(x,i)$. Taking XORs and masking by the indicator gives
\[
 M_i\land\bigoplus_{\ell=1}^j h_\ell(x)
 =
 M_i\land\bigoplus_{\ell=1}^j w_\ell(x,z).
\]
Since $C_i$ already supplies $M_i,w_1,\ldots,w_j$, at most $j+1$
additional gates suffice, so the XOR passes $D_j$. For $j=0$, the
invariant gives $D_0(0)=1$.
\end{proof}

\subsection{The List Merging Lemma}\label{sec:merge}

We generalize Gate Discovery to a family of tests as in
\cref{clm:edit-tests}. By \cref{lem:code}, each additional gate
costs $\log W$ bits to describe. To save the same number of bits,
we need $W$ times as many choices at cost $j+1$ as at cost $j$.
We therefore give each edit of cost $j$ weight $W^{-j}$.

For a family $S=(S_0,\ldots,S_d)$ of sets of edits, write
\[
 \wt(S)=\sum_{j=0}^d\frac{|S_j|}{W^j}.
\]
The edits within each $S_j$ are distinct, but different sets may
overlap. Our goal is to increase the total weight by a factor of
$\lambda$ at each level of the recursion.

\begin{lemma}[List Merging]\label{lem:merge}
Fix integers $k\geq 8$ and $2\leq\lambda\leq W$, and set
$L=16kW\lambda$. Let $f\colon\bits^m\to\bits$ be a Boolean function
and let $D_0,\ldots,D_k$ be tests on $m$-variable Boolean functions.

Suppose there exists a circuit $C$ computing $f$ such that, for every
$0\leq j\leq k$ and every choice of $j$ wires $h_1,\ldots,h_j$
supplied by $C$, allowing repetitions,
\[
 D_j(h_1\xor\cdots\xor h_j)=1.
\]
Then a deterministic algorithm given the truth table of $f$ and
oracle access to $D_0,\ldots,D_k$ can either
\begin{enumerate}[leftmargin=2.5em,topsep=4pt,itemsep=2pt]
\item construct a circuit computing $f$ with $O(kL)$ gates, or
\item produce a family $S=(S_0,\ldots,S_k)$ with $\wt(S)\geq\lambda^k$
      such that $D_j(v)=1$ for every $v\in S_j$ and every $0\leq j\leq k$.
\end{enumerate}
The algorithm makes $(m+L)^{O(k^2)}$ oracle queries and runs in time
$2^m(m+L)^{O(k^2)}$.
\end{lemma}

If the algorithm returns sets, averaging gives some $0\leq j\leq k$
for which
\[
 |S_j|\geq W^j\cdot\frac{\lambda^k}{k+1}.
\]
The factor $W^j$ pays for the $j$ gates beyond the one gate common
to all costs. The remaining factor $\lambda^k/(k+1)$ is independent of $j$.

\subsection{Proof of the List Merging Lemma}\label{sec:merging-proof}

Even if two candidates $h$ and $g$ individually pass $D_1$, their
XOR need not pass $D_2$. We therefore test $h$ by recursively searching
for edits that remain valid when combined with $h$.

\paragraph{Testing a candidate.}
Given $D=(D_0,\ldots,D_d)$ with $1\leq d\leq k$, we test $h$ by
recursing on the family $D^h$ defined by
\begin{equation}\label{eq:combine}
 \boxed{D_j^h(v)=D_j(v)\land D_{j+1}(v\xor h),
        \qquad 0\leq j<d.}
\end{equation}
For example, at depth two, testing $h$ and then $g$ gives the
following test of the empty XOR.
\[
 (D^h)^g_0(0)
 =D_0(0)\land D_1(h)\land D_1(g)\land D_2(h\xor g).
\]

If the circuit $C$ in \cref{lem:merge} supplies $h$, it also works
for $D^h$. For any XOR $v$ of $j$ wires supplied by $C$, $v\xor h$
is an XOR of $j+1$ such wires. Even for a false positive $h$, each
$v$ passing $D_j^h$ gives two valid edits, $v$ at cost $j$ and
$v\xor h$ at cost $j+1$.

\paragraph{The inductive hypothesis.}
We induct on $d$, keeping $k,L,W,\lambda$ fixed.
Since a recursive call may violate the hypothesis of \cref{lem:merge},
we allow arbitrary tests $D_0,\ldots,D_d$. The algorithm either
\begin{enumerate}[leftmargin=2.5em,topsep=4pt,itemsep=2pt]
\item constructs a circuit computing $f$ with at most $16k(L+1)$ gates,
\item returns $S=(S_0,\ldots,S_d)$ with $\wt(S)\geq\lambda^d$
      and $D_j(v)=1$ for all $v\in S_j$, or
\item reports failure.
\end{enumerate}
Under the hypothesis of \cref{lem:merge} up to depth $d$, failure is
impossible. We can therefore discard a candidate if its recursive
call fails. Taking $d=k$ gives the lemma.

\paragraph{Base case.}
For $d=0$, return $S_0=\{0\}$ if $D_0(0)=1$, and report failure
otherwise. Under the hypothesis of the lemma, $D_0$ accepts the
empty XOR and $\wt(S)=1=\lambda^0$.

\begin{proof}[Inductive step]
Suppose $d\geq 1$ and the statement holds for $d-1$.
Each call starts with a fresh list consisting of the inputs of $f$.
The candidate $h$ affects the recursive search only through the
tests $D_0^h,\ldots,D_{d-1}^h$.

\paragraph{Short sums.}
An XOR of at most $8k-1$ distinct wires on our list is a
\emph{short sum}. This includes the empty sum. Since gates may read
any two short sums, we can skip a candidate that is already a short
sum and still use it later.

No nonempty subset of at most $8k$ added wires can have XOR zero,
since its last wire would have been a short sum. We use this fact
to compare two walks of length $4k$ when counting collisions.

\par\medskip
\begingroup
\setlength{\fboxsep}{10pt}
\noindent\fbox{%
\begin{minipage}{\dimexpr\linewidth-2\fboxsep-2\fboxrule\relax}
\textbf{List Merging at depth $d\geq 1$}\par\smallskip
Start with the input wires and empty sets $S_0,\ldots,S_d$.
Before each scan, if $f$ is a short sum up to sign, return the
resulting circuit. Scan all binary gates on pairs of short sums
in a fixed order. For each candidate $h$, proceed as follows.
\begin{enumerate}[leftmargin=2em,topsep=4pt,itemsep=3pt]
\item If $h=f$ up to sign, return the resulting circuit.
\item Replace $h$ by $h\xor h(0^m)$ as in \cref{sec:discovery}.
      If $h$ is a short sum, skip it.
\item Recursively apply List Merging to $D_0^h,\ldots,D_{d-1}^h$.
\begin{itemize}[leftmargin=1.5em,topsep=3pt,itemsep=2pt]
\item On failure, skip $h$.
\item If the call returns a circuit for $f$, return it.
\item If it returns $T_0,\ldots,T_{d-1}$, add $h$ to the list and
      for $0\leq j<d$ set
\begin{equation}\label{eq:merge}
 \begin{aligned}
 S_j&\gets S_j\cup T_j,\\
 S_{j+1}&\gets S_{j+1}\cup\{v\xor h:v\in T_j\}.
 \end{aligned}
\end{equation}
\end{itemize}
\end{enumerate}
Restart the scan after each addition. Stop and return $S_0,\ldots,S_d$
after $L$ additions. If a complete scan adds no wire, report failure.
\end{minipage}%
}\par
\endgroup

\paragraph{Progress.}
Fix a circuit $C$ satisfying the hypothesis of the lemma. Suppose $f$
is not a short sum up to sign, and consider the first gate of $C$ in
topological order whose output is not a short sum up to sign.
Both inputs to this gate are short sums up to sign. Since binary gates
can absorb input negations, the algorithm will consider the
representative $h$ of this gate unless it has already made progress.

By construction, $h$ is not a short sum. Since $C$ supplies
$h$, the tests $D_0^h,\ldots,D_{d-1}^h$ satisfy the hypothesis of the
lemma. By induction, the recursive call cannot report failure, so
we either recover a circuit computing $f$ or add a new wire to our list.

\paragraph{Correctness.}
We now allow arbitrary tests. A nonempty short sum costs at most
$8k-2$ XOR gates, and the empty sum costs one gate. Computing two short sums
and applying a binary gate therefore costs at most $16k$ gates.
We check the output against $f$ directly and can complement the final
gate if necessary. A complemented input costs one gate.

With at most $L$ additions and one final output computation, the
circuit has at most $16k(L+1)$ gates. Each recursive call starts
from the inputs of $f$, so the same bound holds by induction for
any circuit returned by a recursive call.

We next verify that every function in $S_j$ is accepted by $D_j$.
For every $v\in T_j$, the inductive hypothesis gives $D_j^h(v)=1$.
By \eqref{eq:combine}, this means
\[
 D_j(v)=1\qquad\text{and}\qquad D_{j+1}(v\xor h)=1.
\]
Thus, both additions in \eqref{eq:merge} are valid, even when $h$
is a false positive.

\paragraph{Counting collisions.}
Let $H$ be the set of $L$ wires added to our list and let
$T^h=(T_0^h,\ldots,T_{d-1}^h)$ be the family returned by the
recursive call for $h\in H$. By induction, $\wt(T^h)\geq\lambda^{d-1}$
for every $h\in H$. Before accounting for collisions, these families
have total weight at least $L\lambda^{d-1}$. Since
\[
 \frac{L\lambda^{d-1}}{16kW}=\lambda^d,
\]
it suffices to show that merging the sets reduces the total weight by
a factor of at most $16kW$, unless we have already reached our target.

\begin{claim}[Counting collisions]\label{clm:collisions}
For every $0\leq j<d$, if $|S_j|<W^{2k}$, then
\begin{equation}\label{eq:density}
 \boxed{\sum_{h\in H}|T_j^h|\leq 8k\bigl(W|S_j|+|S_{j+1}|\bigr).}
\end{equation}
\end{claim}

We first show how the claim completes the induction. If
$|S_j|\geq W^{2k}$ for some $j<d$, then
\[
 \wt(S)\geq\frac{|S_j|}{W^j}\geq W^{2k-j}\geq\lambda^d,
\]
since $j<d\leq k$ and $\lambda\leq W$. Otherwise, dividing
\eqref{eq:density} by $W^j$ gives
\[
 \frac{\sum_{h\in H}|T_j^h|}{W^j}
 \leq 8kW\left(\frac{|S_j|}{W^j}
                 +\frac{|S_{j+1}|}{W^{j+1}}\right).
\]
Summing over $0\leq j<d$ counts each term of $\wt(S)$ at most twice.
Hence
\[
 L\lambda^{d-1}\leq\sum_{h\in H}\wt(T^h)\leq 16kW\cdot\wt(S),
\]
which gives $\wt(S)\geq\lambda^d$.
\end{proof}

\begin{proof}[Proof of \cref{clm:collisions}]
Fix $0\leq j<d$ and suppose $|S_j|<W^{2k}$. Construct a bipartite
graph with a copy of $S_j$ on the left and a disjoint copy of
$S_{j+1}$ on the right.
For every $h\in H$ and every $v\in T_j^h$, add an edge labeled $h$
between $v$ and $v\xor h$.

The label is the XOR of the endpoints, so we add each edge exactly once.
\[
 |E|=\sum_{h\in H}|T_j^h|.
\]
At a given vertex, distinct neighbors give distinct labels.

\paragraph{Counting walks.}
Suppose, towards a contradiction, that
\[
 |E|>8k\bigl(W|S_j|+|S_{j+1}|\bigr).
\]
Repeatedly remove any vertex on the left of degree at most $8kW$ or
any vertex on the right of degree at most $8k$, together with its
incident edges. Since this removes at most $8k(W|S_j|+|S_{j+1}|)$
edges, the resulting graph is nonempty.

Fix a surviving vertex on the left and consider walks of length
$4k$ starting there. We allow repeated vertices but forbid repeated
edge labels.

At each step, fewer than $4k$ labels are forbidden. We can choose
from at least $4kW$ edges at a left vertex and at least $4k$ at a
right vertex. Multiplying these bounds over the steps gives at least
\[
 (4kW)^{2k}(4k)^{2k}
\]
such walks.

\paragraph{Counting distinct endpoints.}
Traversing an edge labeled $h$ in either direction amounts to XORing
the current vertex with $h$.
If two walks with label sets $A$ and $B$ have the same endpoint,
then
\[
 \bigoplus_{h\in A}h=\bigoplus_{h\in B}h.
\]
The labels in their symmetric difference have XOR zero. Since each
walk has length $4k$, the difference contains at most $8k$ labels.
By our choice of $H$, this is possible only if $A=B$.

Each ordering of a fixed set of labels determines at most one walk
from our starting vertex, so at most $(4k)!$ walks can have the same
endpoint. Since every such walk ends on the left, we obtain
\[
 |S_j|\geq\frac{(4kW)^{2k}(4k)^{2k}}{(4k)!}\geq W^{2k},
\]
a contradiction.
\end{proof}

\paragraph{Running time and number of queries.}
Each call maintains a list of at most $m+L$ wires. Since a short sum
uses fewer than $8k$ wires, we can enumerate all short sums and try
every binary gate on every pair of short sums using $(m+L)^{O(k)}$
truth table operations. Even accounting for at most $L$ restarts,
each call makes at most $(m+L)^{O(k)}$ recursive calls. Since the
recursion has depth $k$, the total number of calls is at most
$(m+L)^{O(k^2)}$.

We evaluate the tests only in the base case. By \eqref{eq:combine},
each test reduces to two tests at the preceding level. Thus, each
base case requires at most $2^k$ queries to the original tests
$D_0,\ldots,D_k$, giving at most
\[
 2^k(m+L)^{O(k^2)}=(m+L)^{O(k^2)}
\]
oracle queries in total.

It remains to bound the cost of merging the sets. The base case
returns at most one entry. Each call merges at most $L$ families of
sets, and by \eqref{eq:merge} each entry contributes at most two
entries to the merged sets. A call with parameter $d$ produces at
most $(2L)^d$ entries across all its sets. Even comparing every
pair to remove duplicates takes only $(m+L)^{O(k)}$ truth table
operations per call.

Each truth table operation, including writing an oracle query, takes
$O(2^m)$ time. Hence the total running time is
$2^m(m+L)^{O(k^2)}$. This completes the proof of \cref{lem:merge}. \qed

\subsection{The randomized reduction}\label{sec:trade}

We replace Gate Discovery in \cref{sec:randomized-reduction} by List
Merging. The cost of the selected edit, and hence the number of
random bits we use in each round, may now depend on all previous
choices.

\begin{theorem}\label{thm:trade}
Fix $n$ and integers $2\leq t\leq 3N$ and $8\leq k=O(\log t)$.
Let $r$ be the smallest integer greater than $t$ for which $r+1$
is a power of two.
There exists a randomized algorithm that, given the truth table of an
$n$-variable Boolean function $f$ satisfying $\mathcal B(f)\leq t$
and oracle access to $\MCSP$, runs in time $\bound t^{O(k^2)}$ and
either constructs a circuit computing $f$ of size $O(k^3t^{1+4/k})$
or reports failure.

Moreover, with probability at least $1-2^{-kr}$, a single random tape
succeeds simultaneously for every $n$-variable Boolean function $f$
satisfying $\mathcal B(f)\leq t$.
\end{theorem}

\paragraph{Setting the parameters.}
We normalize $f$ and choose $m,a,r$ as in \cref{sec:randomized-reduction}.
For an edit of cost $j$, we allow $j+1$ gates for the modification.
Averaged over the $r$ copies, we also pay at most one gate for $f$
and two for the prefix indicators. This gives a budget of
\[
 \underbrace{1}_{\text{original circuit}}
 +\underbrace{2}_{\text{prefix indicators}}
 +\underbrace{(j+1)}_{\text{modification}}=j+4
\]
gates per copy. We therefore allow $(j+4)\log W$ bits per round to
describe the final circuit.

We apply \cref{lem:merge} with depth $h=2k$ in place of $k$ and set
\[
 W=\nextpow{4096ht},\qquad
 \lambda=\nextpow{8W^{4/k}},\qquad L=16hW\lambda.
\]
Since $k\geq 8$, we have $\lambda\leq 16\sqrt W\leq W$. At cost
$j$, we use
\[
 b(j)=(j+4)\log W+2k
\]
random bits. Of the extra $2k$ bits, $k$ suffice to record the
chosen cost, since $h+1=2k+1\leq 2^k$. We save the remaining $k$
bits. Fix a uniformly random tape $\rho$ of length $R=rb(h)$.

\par\medskip
\begingroup
\setlength{\fboxsep}{10pt}
\noindent\fbox{%
\begin{minipage}{\dimexpr\linewidth-2\fboxsep-2\fboxrule\relax}
\paragraph{One trial.}
Initialize $G_0(x,z)=f(x)$ and $U_0=t+a-1$.
For each $i=0,\ldots,r-1$, perform the following steps.
\begin{enumerate}[leftmargin=2em,topsep=4pt,itemsep=4pt]
\item Run List Merging from scratch with the tests $D_0,\ldots,D_h$
      from \eqref{eq:test}. If it returns a circuit computing $f$,
      output it and stop.
\item Otherwise, let $S_0,\ldots,S_h$ be the returned sets. Choose
      \[
       j_i\in\argmax_{0\leq j\leq h}\frac{|S_j|}{W^j},
      \]
      breaking ties in favor of the smallest index.
\item Use the next $b(j_i)$ bits of $\rho$ to select $v_i$ uniformly
      from the first $2^{b(j_i)}$ elements of $S_{j_i}$ in
      lexicographic order.
\item Set
      \[
       G_{i+1}=G_i\xor(M_i\land v_i),\qquad
       U_{i+1}=U_i+j_i+1+d_i.
      \]
      Discard the sets and proceed to the next copy.
\end{enumerate}
If all $r$ iterations are completed, report failure.
\end{minipage}%
}\par
\endgroup

\paragraph{Availability of edits.}
In \cref{sec:ov-eps}, we chose the first cost with sufficiently
many edits. Here we maximize the weight to obtain extra choices
for \cref{sec:avoid}. By \cref{clm:edit-tests}, the tests satisfy
the hypothesis of \cref{lem:merge}. If the algorithm returns sets,
the largest weight is at least the average. Writing $j=j_i$, we get
\begin{equation}\label{eq:plenty}
 \begin{aligned}
 |S_j|&\geq W^j\frac{\lambda^h}{h+1}
       \geq \frac{8^h}{h+1}W^{j+8}\\
      &\geq 2^h W^{j+8}
       =W^4\cdot 2^{b(j)}
       \geq 4r^2\cdot 2^{b(j)}.
 \end{aligned}
\end{equation}
Here $8^h/(h+1)\geq 2^h$ and $W^4\geq 4r^2$. Doubling the depth
while keeping the exponent $4/k$ in $\lambda$ gives the extra factor
of $W^4$. The randomized trial uses only the first $2^{b(j)}$ edits.
The shared labels argument in \cref{sec:avoid} uses the larger set.

Every $v_i\in S_j$ passes $D_j$, so
$\cost{G_{i+1}}{P_i}\leq U_i+j+1$. Computing the $d_i$ new prefix
indicators preserves the invariant, as in \cref{sec:copies}.

\subsection{Bounding the probability of failure}\label{sec:circrecord}

\begin{proof}[Proof of \cref{thm:trade}]
In \cref{sec:ov-eps}, we summed over all possible sequences of costs.
Here we record the cost of each selected edit. Suppose the trial
fails and let $J=\sum_{i=0}^{r-1}j_i$. The trial reads
\[
 \sum_{i=0}^{r-1}b(j_i)=rh+(4r+J)\log W
\]
bits of $\rho$. The circuit complexity of the final function satisfies
\[
 \mathcal B(G_r)\leq
 \underbrace{t}_{\text{original circuit}}
 +\underbrace{(2r-2)}_{\text{prefix indicators}}
 +\underbrace{(r+J)}_{\text{modifications}}
 \leq 4r+J-1.
\]
Since $J\leq hr$, $m+a\leq 2r$ and $r\leq 2t+1$, our choice of $W$
satisfies the hypothesis of \cref{lem:code}. We can thus describe a
circuit computing $G_r$ using $(4r+J)\log W$ bits.

\paragraph{Encoding a failed trial.}
We use $k$ bits for each cost and append the circuit description and
the unused suffix of the tape.
\begin{center}
\begin{tabular}{@{}ll@{}}
\toprule
Information & Number of bits\\
\midrule
The costs $j_0,\ldots,j_{r-1}$ & $rk$\\
A circuit computing $G_r$ & $(4r+J)\log W$\\
The unused suffix of the random tape & $R-rh-(4r+J)\log W$\\
\midrule
Total & $R-r(h-k)=R-rk$\\
\bottomrule
\end{tabular}
\end{center}
The costs determine the lengths of the remaining two fields.
The terms involving $J$ cancel, so we save $rk$ bits for every
sequence of costs. This description works for any choice of
$v_i\in S_{j_i}$ in each round, a fact we will use in \cref{sec:avoid}.

As in \cref{prop:warm}, the final table
$G_r=[f\xor v_0,\ldots,f\xor v_{r-1},f]$ determines the normalized
target and every selected edit by \eqref{eq:read}. Applying
\cref{lem:records} to the family of normalized targets gives
\[
 \boxed{\Pr_\rho[\text{failure on some }f\text{ with }\mathcal B(f)\leq t]
 \leq 2^{-kr}.}
\]

\paragraph{Circuit size.}
Only the successful call contributes gates to the output circuit.
By the explicit bound in \cref{sec:merging-proof}, with $h$ in
place of $k$, the circuit has at most
\[
 \begin{aligned}
 16h(L+1)&=O(h^2W\lambda)\\
          &=O(h^2W^{1+4/k})\\
          &=O(k^3t^{1+4/k})
 \end{aligned}
\]
gates, where we used $h=2k$, $W=O(kt)$ and $k^{4/k}=O(1)$.

\paragraph{Running time.}
Since $k=O(\log t)$, both $m$ and $L$ are polynomial in $t$.
We invoke List Merging at most $r=O(t)$ times, each with depth $h=2k$.
By \cref{lem:merge}, these invocations make at most
\[
 r(m+L)^{O(h^2)}=t^{O(k^2)}
\]
queries to the tests $D_0,\ldots,D_h$ and take time
$2^m t^{O(k^2)}$ given oracle access to these tests. Each call
returns at most $(2L)^h$ entries, so sorting the edits in
lexicographic order fits within the same time bound.

As in \cref{sec:randomized-reduction}, we can implement each test
with a single $\MCSP$ query whose truth table has length
$2^{m+4a-3}=O(Nt^4)$.
Including the time to write the queries, normalize the input and
verify the output circuit, the total running time is
\[
 \boxed{N\cdot\poly(n)\cdot t^{O(k^2)}.}\qedhere
\]
\end{proof}

\begin{proof}[Proof of \cref{thm:search} over the full binary basis]
We first compute $s=\mathcal B(f)$ by binary search using $O(n)$
queries to $\MCSP$. If $s\leq 1$, we check the inputs and all one-gate
circuits directly. Otherwise, we apply \cref{thm:trade} with
\[
 t=s \qquad\text{and}\qquad k=\max\{8,\lceil 4/\eps\rceil\}.
\]
Since $k$ depends only on $\eps$ and $4/k\leq\eps$, the output circuit
has size $O(k^3s^{1+4/k})=O_\eps(s^{1+\eps})$.

We repeat with fresh randomness until we obtain a circuit. Each trial
fails with probability at most $2^{-kr}<1/2$, so we need fewer than
two trials in expectation. Every circuit returned computes $f$ exactly.
The expected running time is therefore
\[
 \bound s^{O(k^2)}=N\cdot\poly_\eps(n,s).
\]
When $s=2^{o(n)}$, this is $N\cdot 2^{o(n)}=N^{1+o(1)}$.
\end{proof}

\begin{corollary}[Size bounds for smaller circuits]\label{cor:polylog}
In the setting of \cref{thm:search}, we can achieve the following
circuit sizes in zero-error expected time $N^{1+o(1)}$.
\begin{itemize}[leftmargin=*,itemsep=2pt,topsep=4pt]
 \item \textbf{Full binary basis.} If $s=2^{o(n^{1/3})}$, the output
       circuit has size $O(s\log^3 s)$.
 \item \textbf{De Morgan basis.} If $s=2^{o(\sqrt n)}$, the output
       circuit has size $O(s^2\log^2 s)$.
\end{itemize}
\end{corollary}

We prove the De Morgan case in \cref{sec:dm}.

\begin{proof}[Proof of \cref{cor:polylog} over the full binary basis]
We follow the proof of \cref{thm:search}, now choosing
$k=\max\{8,\lceil\log s\rceil\}$ for $s\geq 2$. Since $s^{4/k}\leq 16$,
the output circuit has size
\[
 O(k^3s^{1+4/k})=O(s\log^3 s).
\]
We still need fewer than two trials in expectation. The expected
running time is therefore
\[
 \bound s^{O(k^2)}=N\cdot\poly(n)\cdot 2^{O(\log^3 s)}=N^{1+o(1)},
\]
where the last equality follows from $\log^3 s=o(n)$.
\end{proof}

\paragraph{Choosing \texorpdfstring{$k$}{k} for the applications.}
In \cref{sec:agreement,sec:avoid} we need polynomial time for every
budget $2\leq t\leq 3N$. For fixed $\eps>0$, take
\[
 k=\begin{cases}
 \max\{8,\lceil\log t\rceil\} & \text{if }\lceil\log t\rceil^3\leq n,\\
 \max\{8,\lceil 4/\eps\rceil\} & \text{otherwise}.
 \end{cases}
\]
The first choice applies for all sufficiently large $n$ when
$t=\poly(n)$ and gives $O(t\log^3 t)$ gates. Whenever we use it,
a trial takes at most $N\cdot\poly(n)\cdot 2^{O(n)}=\poly(N)$ time.
The second choice gives polynomial time by the proof of
\cref{thm:search}.

\section{Extensions and Limitations}\label{sec:extensions}

We first adapt the search to a fixed agreement threshold. We then
show how an oracle for KT complexity lets us recover both small
circuits and short programs. As in the $\MCSP$ search, a failed
trial admits a short description. We use these descriptions to
derandomize both circuit searches with a single query to range
avoidance. Finally, we show why the reduction cannot relativize.

\subsection{Fixed Agreement}\label{sec:agreement}

Fix $1/2<\alpha<1$. By binary search with $\MCSP_\alpha$, we can
find the least number of gates $t$ needed to agree with $f$ on at
least an $\alpha$ fraction of inputs. We know that some $t$-gate
circuit achieves this agreement, but we do not know where it errs.
Our first step is to find the truth table $g$ of one such circuit.
We can then apply \cref{thm:trade} to recover a circuit computing
$g$ exactly.

Write $\dist(y,g)$ for the Hamming distance between two truth tables,
the number of positions on which they differ. For a truth table $y$
of length $M$, let
\[
 \delta_b(y)=\min_{\mathcal B(g)\le b}\dist(y,g),\qquad
 e(M)=\lfloor(1-\alpha)M\rfloor.
\]
Here $\delta_b(y)$ is the fewest errors a circuit of size at most
$b$ can make on $y$. Our oracle tests whether $\delta_b(y)\le e(M)$.
We will use it to test $\delta_b(y)\le d$ for any $0\le d\le e(M)$.

\paragraph{Finding a nearby truth table.}
Suppose $\delta_b(y)\le d$ for some $1\le d\le e(M)$. We first test
whether $\delta_b(y)\le d-1$. If so, we can lower the allowance
without changing $y$. Otherwise, a closest table of circuit complexity
at most $b$ differs from $y$ in exactly $d$ positions. Flipping any
one of these bits brings us within distance $d-1$ of that table.
We try each position in turn and keep the first change that passes
the test at allowance $d-1$.

Starting with $y=f$ and $b=t$, we lower the allowance from $e(N)$
to zero. The closest table may change along the way. All we need
is that each step changes at most one bit and preserves
$\delta_b(y)\le d$ for the new allowance $d$. Thus the final table
$g$ satisfies
\[
 \dist(f,g)\le e(N) \qquad\text{and}\qquad \mathcal B(g)\le t.
\]
We can now simulate the $\MCSP$ oracle in \cref{thm:trade} as well.
To ask whether $y$ has circuit complexity at most $b$, we simply
set the error allowance to zero.

\paragraph{Tightening the error allowance.}
We pad $y$ with random bits. Each random bit increases the number
of errors a fixed circuit makes by $1/2$ in expectation, while the
oracle allows only $1-\alpha<1/2$ errors per bit. The padding thus
leaves fewer errors to spend on $y$.

For example, take $\alpha=3/4$ and a table $y$ of length $16$.
The oracle allows four errors, and we would like to test whether
two suffice. Form a table of length $64$ by concatenating three
copies of $y$ and a block of $16$ random bits. The oracle now
allows $16$ errors.

A fixed circuit makes eight errors on the random block in expectation.
Counting these eight errors, we can afford two errors per copy of
$y$, but three would exceed the allowance.
\[
 \underbrace{3\cdot 2+8}_{14\text{ errors}}
 < \underbrace{16}_{\text{allowance}}
 < \underbrace{3\cdot 3+8}_{17\text{ errors}}.
\]
Even one extra correct prediction on the random block could change
the answer. To widen the gap, take a large power of two $K$. With $3K$
copies of $y$ and $K$ independent random blocks, the estimates become
$14K$ and $17K$, with an allowance of $16K$. The gap grows linearly
in $K$, while the standard deviation for a fixed circuit grows
only as $\sqrt K$.

\paragraph{A simultaneous agreement bound.}\label{pre:noise}
The circuit witnessing a YES answer may depend on the padding.
We need a bound that holds for every small circuit and every padding length.

Fix $H$ predictions, each specifying bits on a subset of $L\ge 1$
positions. Fill the positions with independent fair bits. Let $X_j$
count the errors of prediction $j$ on its $\ell_j$ positions. For $a>0$,
\[
 \Pr\left[\max_{j\in[H]}\left|X_j-\frac{\ell_j}{2}\right|\ge a\right]
 \le 2H\exp(-2a^2/L).
\]
For $\ell_j>0$, $X_j$ is a sum of $\ell_j$ independent fair bits.
Hoeffding's inequality~\cite{Hoeffding} bounds the probability of a
deviation of at least $a$ by $2\exp(-2a^2/\ell_j)$. An empty
prediction makes no errors. A union bound over $j$ gives the claim.

\begin{lemma}[Tightening the error allowance]\label{lem:agreement-padding}
Given access to $\MCSP_\alpha$, we can compute $e(M)$ exactly and
test $\delta_b(y)\le d$ for $0\le d\le e(M)$ in randomized polynomial time.
The tests use a common random string for each length $M$. With
probability at least $7/8$, they are correct simultaneously for all
lengths and all $y,b,d$, even for adaptive queries.
\end{lemma}

\begin{proof}
We can determine $e(M)$ even if $\alpha$ is not computable. Take the
truth table of a projection and change $w$ of its ones to zeros.
Since every projection has $M/2$ ones, the resulting table has
distance exactly $w$ from its nearest projection. Only projections
cost zero, so binary search on $0\le w\le M/2$ at gate budget zero
determines $e(M)$.

\paragraph{The padded table.}
We check projections directly when $b=0$, and $3M$ gates suffice
for every table of length $M$. For $M<16$ we use exhaustive search.
Hence assume $1\le b<3M$ and $M\ge16$.

Let $R=M^7$. Draw $R$ independent uniform $M$-bit strings
$Z_1,\ldots,Z_R$ and reuse them for all queries of length $M$.
For $0\le q\le R$, form the table
\[
 Y_q=[\underbrace{y,\ldots,y}_{q\text{ copies}},Z_{q+1},\ldots,Z_R].
\]
Varying $q$ leaves the length $RM=M^8$ and hence the error allowance
unchanged. We claim that with probability at least $1-2^{-M}$,
simultaneously for all $y,b,q$ in the stated ranges,
\[
 \delta_b(Y_q)=q\delta_b(y)+(R-q)\frac M2\pm M^6.
\]

Fixing the address of a block and propagating constants leaves a
circuit of size at most $b$. Thus every such circuit makes at least
$q\delta_b(y)$ errors on the first $q$ blocks. An optimal circuit
for approximating $y$ attains this bound by ignoring the address.

On the remaining blocks, each fixed circuit makes $(R-q)M/2$ errors
in expectation. \Cref{lem:code} with $W=M^4$ gives at most
$M^{4(3M+1)}$ functions of $8\log M$ inputs computed by circuits of
size at most $3M$. By the \hyperref[pre:noise]{simultaneous agreement
bound}, the probability of a deviation exceeding $M^6$ for any such
function and any $q$ is at most
\[
 2(R+1)M^{4(3M+1)}\exp\left(-\frac{2M^{12}}{M^8}\right)\le 2^{-M}.
\]
The tolerance $M^6$ is small compared with $R$ but large enough
for the union bound over circuits and suffixes. The event depends
only on the random suffixes, so the bound holds for every $y$.

\paragraph{Choosing the number of copies.}
If $d=e(M)$, query the original oracle directly. Otherwise put
$E=e(RM)$ and $B_j(q)=qj+(R-q)M/2$. If $\delta_b(y)\le d$, the
padded table has distance at most $B_d(q)+M^6$ from a circuit of
size at most $b$. If $\delta_b(y)\ge d+1$, this distance is at
least $B_{d+1}(q)-M^6$. We therefore want
\[
 B_d(q)+M^6\le E<B_{d+1}(q)-M^6.
\]
Start with all random blocks and replace them one at a time by
copies of $y$ until the first inequality holds. At $q=0$ it fails,
since $E<RM/2$. At $q=R$ it holds, since
$E\ge R e(M)\ge R(d+1)$ and $M^6\le R$.

Each replacement decreases $B_d(q)$ by $M/2-d$. Since we stop at
the first such $q$, we have $B_d(q)>E-M^6-M/2$. An additional
error per copy would add $q$ errors, giving
\[
 B_{d+1}(q)-M^6=B_d(q)+q-M^6>E+q-2M^6-M/2.
\]
For $q>2M^6+M$ the second inequality holds as well. Provided the
suffix bound holds, the oracle accepts $(Y_q,b)$ exactly when
$\delta_b(y)\le d$.

If $q\le 2M^6+M$, use exhaustive search. This affects only
bounded lengths for each fixed $\alpha$, since
$(R-q)M/2\le E\le(1-\alpha)RM$ implies $q\ge(2\alpha-1)R$.

For each length the bound holds for all $y,b,q$ at once, so it
covers every choice of $d$, including adaptive queries.
Summing over lengths gives total failure probability at most
$\sum_{M\ge16}2^{-M}<1/8$. Each padded table has length $M^8$, so
the procedure runs in polynomial time.
\end{proof}

\begin{proof}[Proof of \cref{cor:agreement}]
Compute $t=\mathcal B_\alpha(f)$ by binary search with $\MCSP_\alpha$.
If $t\le1$, enumerate all circuits of size at most $t$ and return one
of maximum agreement. This also handles $\alpha\le1/2$, since a
majority constant costs one gate.

Use \cref{lem:agreement-padding} to carry out the one-bit changes
described above with gate budget $t$. Each decrease in the allowance
requires at most $N+1$ tests. When all tests are correct, the resulting
table $g$ satisfies $\dist(f,g)\le e(N)$ and $\mathcal B(g)\le t$.
In fact $\mathcal B(g)=t$, since any smaller circuit for $g$ would
also achieve the required agreement with $f$.

Run one trial of \cref{thm:trade} on $g$ with the original budget $t$,
choosing $k$ as in \cref{sec:circrecord}. Answer each ordinary
$\MCSP$ query using \cref{lem:agreement-padding} with error allowance
zero. For $\alpha=1$, take $g=f$ and use the original oracle directly.

We reuse the same padding at each length throughout both steps.
By \cref{lem:agreement-padding}, the probability that any answer
is wrong is at most $1/8$. By \cref{thm:trade}, a single random
tape succeeds on every possible $g$ of circuit complexity at most
$t$ except with probability at most $2^{-kr}$. A union bound gives
\[
 \Pr[\text{failure}]\le\frac18+2^{-kr}<\frac12.
\]
Even if a padded query gives an incorrect answer, we can verify the
output directly. We computed $e(N)$ and $t$ exactly, so for the
returned circuit $C$ we check
\[
 \dist(f,C)\le e(N) \qquad\text{and}\qquad |C|\le 16h(L+1),
\]
where $h,L$ are chosen for budget $t$ as in \cref{sec:circrecord}.
We restart with fresh randomness if any step fails, either check
fails or the polynomial time bound is exceeded.

The claimed circuit sizes follow from the choice of $k$ in
\cref{sec:circrecord}. Each query incurs only polynomial overhead,
so the expected running time is polynomial in $N$.
\end{proof}

\subsection{Circuit and Program Recovery}\label{sec:kt}

In \cref{sec:agreement} we used the fixed agreement oracle to answer
ordinary $\MCSP$ queries. With an $\mk_U$ oracle we return directly
to Gate Discovery. Even when our goal is to find a short program,
we first recover a circuit.

Recall that Gate Discovery needs a test that accepts every gate of
some circuit computing $f$. We obtain such a circuit by unrolling
a computation. Suppose a program computes a string $G$ containing
$r$ copies of the truth table of $f$. Fix one copy and consider the
computation on the entry indexed by $x$ in that copy. For example,
the bit indicating whether a tape head is at a particular cell
after a given number of steps is itself a Boolean function of $x$.

For a program of cost at most $r^2$, we can name the copy, the step
and the cell using $O(\log r)$ bits. We construct $U$ so that a request
to report this bit throughout the chosen copy leaves the rest of
$G$ unchanged and takes only $O(\log r)$ additional steps.
We arrange that every gate of the unrolled circuit computes a bit
we can request in this way.

We can now test a candidate $h$ without knowing the program. Replace
the chosen copy of $f$ by the truth table of $h$ and ask $\mk_U$
whether the modified string fits within the increased budget.
Once we replace the first copy, the blocks of $G$ may differ.
We therefore state the lemma for an arbitrary string $G$.

For a power of two $r$ and $0\le m\le r$, let $G$ be a string of
length $4r^2 2^m-1$. Following the layout in Appendix~\ref{sec:machine},
we designate $r$ disjoint blocks $G_0,\ldots,G_{r-1}$ of $2^m$ bits
each. We view each block as a truth table and write $G[j\gets h]$
for the string obtained by replacing $G_j$ with the truth table of $h$.

\begin{lemma}[Intermediate Value Lemma]\label{lem:ktedit}
There exist a fixed efficient universal machine $U$ and positive
integers $c,d$ such that the following holds for every sufficiently
large power of two $r$.

Suppose $\kt_U(G)\le r^2$. For every block $G_j$, there is a circuit
$C_j$ computing $G_j$ with free constants and gates of fan-in at
most $d$ such that every gate computes a function $h$ satisfying
\begin{equation}\label{eq:ktedit}
             \kt_U(G[j\gets h])\le \kt_U(G)+c\log r.
\end{equation}
\end{lemma}

We prove \cref{lem:ktedit} in Appendix~\ref{sec:machine}.

\begin{proof}[Proof of \cref{thm:mktp} assuming \cref{lem:ktedit}]
By \cref{thm:search}, we can already recover a circuit using $\MCSP$.
We begin with the corresponding search using $\mk_U$.

\paragraph{Recovering a circuit.}
Let $s=\mathcal B(f)$. Handle constants and literals directly.
Removing inessential variables leaves $m\le s+1$ variables.

Start with a sufficiently large power of two $r\ge m$ of order $m+1$.
Construct a string $G$ containing $f$ in each of its $r$ blocks
and zeros elsewhere. Double $r$ and rebuild $G$ until
\[
 \mk_U(G,r)=1.
\]
A program storing $m$, $\log r$ and a minimum circuit for $f$ can
read the block header, evaluate the circuit on the local input and
handle the filler and endmarker at cost $\poly(s+\log r)$. Thus the
doubling search stops at $r=s^{O(1)}$. Since $s<3N$ by \cref{pre:size},
we can fix a positive integer $a$ depending only on $U$ and this
circuit evaluator such that $r\le (3N)^a$ for every input.

Starting with a KT budget of $r$, we allow another $c\log r$ for
each block we replace. After replacing the first $j$ blocks we
maintain the invariant
\[
 \kt_U(G)\le B_j:=r+jc\log r.
\]
For sufficiently large $r$, we have
$B_j\le B_r=r+cr\log r\le r^2$, so \cref{lem:ktedit} applies
throughout. For $j=0,\ldots,r-1$, define the test
\[
 \mathcal T_j(h)=\mk_U(G[j\gets h],B_j+c\log r).
\]
Since block $j$ still contains $f$, \cref{lem:ktedit} gives a circuit
$C_j$ computing $f$ such that every gate of $C_j$ passes $\mathcal T_j$.

In each round, run Gate Discovery (\cref{lem:scan}) from scratch with
the $m$ inputs and free constants, using gates of fan-in at most $d$.
We treat $h$ and $\neg h$ as distinct functions since \cref{lem:ktedit}
only guarantees that the function computed by each gate passes the test.

We use four more random bits per round than the increase in the
KT budget. Set
\[
 b=c\log r+4,\qquad L=4r^2\cdot 2^b.
\]
If we recover a circuit computing $f$, return it. Otherwise, use
$b$ fresh random bits to select uniformly among the first $2^b$
functions on the returned list. Replace block $j$ by the selected
function. By definition of $\mathcal T_j$, any of the $L$ choices
preserves the invariant. The extra factor of $4r^2$ in the list
size will let us change how we choose edits in \cref{sec:avoid}.

\paragraph{Bounding the failure probability.}\label{sec:ktrecord}
Suppose we replace all $r$ blocks without recovering a circuit.
We have used $rb$ random bits and $\kt_U(G)\le B_r=r+cr\log r$.
After accounting for the initial budget of $r$, the four extra
bits per round leave us with $3r$ bits to spare. We use one of them
to delimit the program. Let $(\pi,t)$ witness $\kt_U(G)\le B_r$.
Our description consists of the $B_r+1$ bits
\[
 0^{B_r-|\pi|}1\,\pi.
\]
To recover $G$, simulate $U^\pi(i,0)$ and $U^\pi(i,1)$ in parallel
for up to $B_r$ steps at each position $i$. Only the correct bit is
accepted within $t$ steps, so the first acceptance determines the bit
at position $i$ even though we did not record $t$.

For every sequence of accepted edits, the blocks reveal the selected
functions without any oracle queries. With the $B_r$-step limit,
decoding takes $\poly(2^m,r)$ time on every record.

Given $f$ and access to $\mk_U$, we can now reconstruct each list.
The position of the selected function gives us the $b$ random bits
used in that round. The number of bits saved is
\[
 rb-(B_r+1)=r(c\log r+4)-(r+cr\log r+1)=3r-1.
\]
By Adaptive Counting (\cref{lem:records}), for every fixed $f$,
\[
 \boxed{\Pr[\text{failure}]\le 2^{-(3r-1)}\le 2^{-2r}.}
\]

\paragraph{Circuit size and running time.}
Only the successful scan contributes gates. Since $d$ is constant,
converting to binary gates and restoring the input names gives a
circuit of size $O(L)=O(r^{c+2})=s^{O(1)}$. Each trial makes
$\poly(r)$ queries on strings of length $O(2^m r^2)$. Restarting
independently on failure gives expected time $N\cdot\poly(n,s)$.

\paragraph{Recovering a program.}
We now use either circuit search to find a short program for $x$.
The idea is to view $x$ as a truth table and store a circuit for it.
Unrolling an optimal program for $x$ will give us an upper bound
on the size of the circuit we need to recover.

Fix any efficient universal machine $V$ in our model. Given
$x\in\bits^N$, write $K=\kt_V(x)$ and $n=\lceil\log N\rceil$.
To tell where $x$ ends after padding, our program also stores $N$.
When $K$ is small, even storing $N$ may be too
expensive (see~\cite[Theorem~11]{ABK+06} and its clarification~\cite{AM}).

Handle $N=1$ directly. Try all pairs $(\pi,t)$ with
$|\pi|+t\le\lfloor\sqrt n\rfloor$ in increasing order of cost.
For each pair, check all $3(N+1)$ queries by simulating $V^\pi$
for up to $t$ steps on each. This takes $N\cdot 2^{O(\sqrt n)}=N^{1+o(1)}$ time.
If a pair works, return it. Otherwise $n<K^2$, so we can afford
to~store~$N$.

Pad $x$ with zeros to length $2^n<2N$. We claim that the resulting
truth table has a circuit of size $K^{O(1)}$. To see this, let
$(\pi_*,t_*)$ be an optimal witness for $x$. On input
$u\in\{0,\ldots,2^n-1\}$, output zero if $u\ge N$. Otherwise
output one exactly when $V^{\pi_*}(u+1,1)$ accepts within $t_*$
steps. Each tape head visits at most $K+1$ cells. To simulate a
random read, compare the address with each position in the source,
which has at most $n+1$ index bits or $K$ program bits. Thus unrolling
the computation takes $\poly(n,K)=K^{O(1)}$ gates.

We need the optimal witness only for this size bound. Using either
oracle, recover a circuit $C$ of size $K^{O(1)}$ for the padded table.
Compile $C$ and $N$ into a program $\pi$ for $V$.
On query $(i,b)$, the program accepts exactly when $b=C(i-1)$ for
$i\in[N]$ or $b=\star$ for $i=N+1$. It halts on every query.
Run it on all $3(N+1)$ queries and let $t$ be the largest running
time observed. Since evaluating $C$ takes time polynomial in $K$,
efficient universality gives
\[
 |\pi|+t\le K^{O(1)}=\kt_V(x)^{O(1)}.
\]
Storing $x$ explicitly gives $K\le\poly(N)$, so the expected
running time is polynomial in $N$. When $K=\poly(\log N)$,
it is $N^{1+o(1)}$.
\end{proof}

\subsection{Derandomization via Range Avoidance}\label{sec:avoid}

Both the $\MCSP$ search of \cref{sec:near-linear} and the $\mk_U$
search of \cref{sec:kt} use randomness only to choose edits.
In each case we bounded the failure probability by showing that
a failed trial admits a short description. For range avoidance,
saving even \emph{one bit} suffices.

Suppose that whenever either search fails on a $B$-bit tape, we can
describe the tape in $B-1$ bits. If a single polynomial-time decoder
can recover the tape from this description and $1^N$ alone, the
decoder itself gives us a circuit
\[
 C_N\colon\bits^{B-1}\to\bits^B
\]
whose range contains every tape on which either search fails for
some truth table of length $N$. Any string outside its range works
for both searches on every such truth table. The decoder need
never check whether a search actually failed.

There is one obstacle. The descriptions in \cref{sec:circrecord,sec:kt}
give us the selected edits. The random bits, however, specify the
\emph{positions} of these edits in their lists. To recover those
positions, Adaptive Counting (\cref{lem:records}) replays the search.
This may require both the input $f$ and access to the decision oracle.

\paragraph{Recovering the random bits.}
We change how the search selects an edit. Suppose the next three
random bits are $101$. Ordinarily we would select the sixth edit
in the list. Instead, we assign a label to every available edit
and select one whose label begins with $101$. Given the edit and
the labeling function, we can read off the three bits without
reconstructing the list.

We must now describe the labeling functions as well. Storing one
for each choice could cost more bits than we save. We therefore run
several executions in parallel on the same input. If any execution
finds a circuit, we are done. If all of them fail, we save bits
on each execution, but pay for just one labeling function per round.

This is where we use the extra edits reserved in
\cref{sec:trade,sec:kt}. Once we know the lists and the next bits
of each tape, we can choose a single function that gives us the
desired label in every list. The lists may overlap and different
executions may request different numbers of bits.

\begin{lemma}[Shared Labels]\label{lem:hash}
Let $S_1,\ldots,S_P$ be lists of $D$-bit strings. The strings within
each list are distinct, but the lists may overlap. For each $i\in[P]$,
fix $1\le b_i\le b$ and a string $z_i\in\bits^{b_i}$.

If $|S_i|\ge 4P\cdot 2^{b_i}$ for every $i$, there exists a single
function $H\colon\bits^D\to\bits^b$ such that each $S_i$ contains
a string $v_i$ satisfying
\[
 H(v_i)_{[b_i]}=z_i,
\]
where the subscript $[b_i]$ denotes the first $b_i$ bits of the label.

The function $H$ has a description of length $O(\log D+\log P+b)$.
We can find and evaluate it deterministically in time polynomial
in $D,P,2^b$.
\end{lemma}

\begin{proof}
For each $i$, keep only the first $4P\cdot 2^{b_i}$ strings of $S_i$.
Since $b_i\le b$, the union of the truncated lists contains at most
$M=4P^2 2^b$ distinct strings.

\paragraph{Distinguishing the strings.}
Let $\ell$ be the smallest integer satisfying $2^\ell>DM^2$.
Identify each string $v\in\bits^D$ with the polynomial
\[
 p_v(X)=\sum_{j=1}^D v_j X^{j-1}
\]
over $\F_{2^\ell}$. Two distinct strings give polynomials that
agree on at most $D-1$ points. Since $2^\ell>DM^2$, there exists
an $x\in\F_{2^\ell}$ at which all distinct strings in the union of
the truncated lists have distinct evaluations.

\paragraph{Assigning labels.}
Choose $a,c\in\F_{2^\ell}$ independently and uniformly at random.
Define $H(v)$ to be the first $b$ bits of $a p_v(x)+c$ in a fixed
$\ell$-bit representation of the field. For two distinct evaluations,
any two prescribed field values determine $a,c$ uniquely. Taking
the first $b$ bits preserves uniformity and pairwise independence.

For each $i\in[P]$, let $X_i$ count the strings in the truncated
list $S_i$ whose labels begin with $z_i$. By pairwise independence,
\[
 \expect[X_i]=4P,\qquad \Var(X_i)\le 4P.
\]
Chebyshev's inequality gives $\Pr[X_i=0]\le 1/(4P)$. A union bound
over all $P$ lists gives
\[
 \Pr[\exists i\in[P]:X_i=0]\le\frac14.
\]
Thus some choice of $a,c$ satisfies every list simultaneously.

The three field elements $x,a,c$ specify $H$ using
$3\ell=O(\log D+\log P+b)$ bits. Since $2^\ell\le 2DM^2$, we can
construct the field and find suitable $x,a,c$ by exhaustive search
in time polynomial in $D,P,2^b$. For the field representation, use
the first monic irreducible binary polynomial of degree $\ell$,
testing irreducibility by trial division.
\end{proof}

\begin{proof}[Proof of \cref{thm:avoid}]
Fix one of the two searches and its parameters. If all parallel
executions fail after $r$ rounds, we will save $r^3$ bits in
describing their tapes. This leaves room to specify the search
and its parameters to a single decoder.

Let $b$ be the maximum number of bits requested in one round.
We use labels of length $b$ and tapes of length $R=rb$. We recall
the bounds from \cref{sec:circrecord,sec:kt}.
\begin{center}
\begin{tabular}{@{}lcc@{}}
\toprule
 & $\MCSP$ & $\mk_U$\\
\midrule
Bits requested in round $i$ & $b(j_i)$ & $c\log r+4$\\
Tape length $R$ & $r b(h)$ & $r(c\log r+4)$\\
Bits saved per failed execution & $rk$ & $3r-1$\\
\bottomrule
\end{tabular}
\end{center}

\paragraph{Parallel executions.}
Set $P=r^2$. Split $y\in\bits^{PR}$ into $P$ tapes of length $R$
and run $P$ executions in parallel on the same truth table $f$.
If any execution recovers a circuit, return it immediately.

Fix a round $i$. For each execution $p\in[P]$, let $b_p$ be the
number of bits requested in this round and let $L_p$ be its full
list of available edits. For $\MCSP$ this is the set of maximum
weight chosen by execution $p$, in lexicographic order. For $\mk_U$
it is the list returned by Gate Discovery. By \eqref{eq:plenty}
and \cref{sec:kt}, respectively,
\[
 |L_p|\ge 4r^2\cdot 2^{b_p}=4P\cdot 2^{b_p}.
\]
The randomized search samples from the first $2^{b_p}$ edits.
Here we use the first $4P\cdot 2^{b_p}$.

Let $z_p$ be the next $b_p$ bits of tape $p$. Given all the lists
and all the $z_p$, we use \cref{lem:hash} to find a single labeling
function $H_i$ such that each list contains an edit $v_p$ satisfying
\[
 H_i(v_p)_{[b_p]}=z_p.
\]
In each execution, select the first such edit. We choose a new
labeling function in the next round, since the lists and the
number of bits requested may depend on all previous choices.

\paragraph{Encoding failure.}
The choice of an edit in one execution can now depend on all $P$
tapes. Every available edit preserves the invariant, so the circuit
size bound still holds. The descriptions in \cref{sec:circrecord,sec:kt}
also work for every sequence of available edits.

Suppose all $P$ executions fail. Each description saves at least
$2r$ bits, so we pad it to $R-2r$ bits. It determines the edits,
the number of bits read in each round and the unused tape suffix.

Spending half of the $2rP$ bits saved on the $r$ labeling functions
gives us $P$ bits per function. This is why we chose $P=r^2$.
In both searches, $D=2^m$ is the length of an edit, $m\le r$
and $b=O_\eps(\log^2 r)$. For sufficiently large $r$, the
description length in \cref{lem:hash} satisfies
\[
 O(\log D+\log P+b)=O_\eps(r+\log^2 r)\le P.
\]
For bounded $r$, exhaustive search suffices since $m\le r$.

Pad the description of each labeling function to $P$ bits.
We now have a description of all $P$ tapes of total length
\[
 \underbrace{P(R-2r)}_{\text{failure records}}
 +\underbrace{rP}_{\text{labeling functions}}
 =PR-rP=PR-r^3.
\]
To recover each tape, apply $H_i$ to the edit selected in round $i$
and read the requested number of bits from the beginning of its
label. Concatenate these bits in order and append the unused suffix.
This recovers all $PR$ bits of $y$ without access to $f$ or to
either decision oracle.

\paragraph{A single decoder for both searches.}
We want to make the range avoidance query before seeing $f$, when
we do not yet know the length $PR$. We use a string long enough
for every choice of parameters and copy any unused bits verbatim.

Given $1^N$, consider every $\MCSP$ budget $2\le t\le 3N$, choosing
$k$ as in \cref{sec:circrecord}. For $\mk_U$, consider every possible
number $m\le\log N$ of remaining input variables and every power of
two $r$ with $m\le r\le (3N)^a$, where $a$ is fixed in \cref{sec:kt}.
Let $B$ be the largest value of $PR$ over these choices. Each search
uses the first $PR$ bits of the same string $y\in\bits^B$.

Suppose all $P$ executions fail for some target and some choice of
parameters. Encode the search type and its parameters in a
self-delimiting header. For $\MCSP$, it suffices to specify $t<r$,
since $N$ and $t$ determine $m=\min\{\log N,t+1\}$, $r$ and $k$.
For $\mk_U$, we specify $m$ and $r$, where $m\le r$.
The header therefore takes $O(\log r)$ bits. The entire string $y$
can now be described using at most
\[
 \underbrace{O(\log r)}_{\text{header}}
 +\underbrace{(PR-r^3)}_{\text{encoded prefix}}
 +\underbrace{(B-PR)}_{\text{unused suffix}}
 \le B-1
\]
bits for sufficiently large $r$.

Pad the description to $B-1$ bits. The decoder checks that the
parameters in the header lie in the stated ranges. They determine
the lengths of the remaining fields, so the decoder can read the
$P$ records and the $r$ labeling functions. It recovers the first
$PR$ bits as above and copies the remaining $B-PR$ bits verbatim.
On malformed inputs it outputs $0^B$.

There are only polynomially many parameter choices. For $\MCSP$,
$b=b(h)=O(k\log t)$. When we choose $k$ logarithmic in $t$,
$\lceil\log t\rceil^3\le n$, so $b=O(\log^2 t)=O(n^{2/3})$.
Otherwise $k$ is constant and $b=O_\eps(n)$. For $\mk_U$,
$b=c\log r+4=O(n)$. Thus $r$ and $2^b$ are polynomial in $N$,
and both searches and the decoder run in polynomial time.
From $1^N$ alone we can construct an ordinary Boolean circuit
\[
 C_N\colon\bits^{B-1}\to\bits^B
\]
implementing the decoder. In particular, the search uses its
decision oracle to build the lists, but the decoder never sees
these lists. It reads the random bits directly from the labels
of the recorded edits.

Make one range avoidance query on $C_N$ and fix any answer
$y\in\bits^B\setminus\operatorname{Range}(C_N)$. Given $f$, we
determine $t=\mathcal B(f)$ by binary search with $\MCSP$, or
find $r$ by the doubling search of \cref{sec:kt} with $\mk_U$.
Run the parallel executions on the first $PR$ bits of $y$ using
the shared labels.

If all executions failed for even one $f$, the resulting
description would give an input on which $C_N$ outputs $y$.
Thus the same answer works for both searches on every truth
table of length $N$.
\end{proof}

\subsection{The Relativization Barrier}\label{sec:relativization}

Our search uses $\MCSP$ as a black box, but it relies on the
structure of the gates in the circuits we seek. We now show that
this dependence is necessary, answering \cref{q:relativize} in
the negative.

Following Ren and Santhanam~\cite[Section~3.1]{RS22}, we hide a
hard truth table in an oracle $A$. The search algorithm already
knows the entire truth table of $f$. What we hide is its location.
For example, suppose that
\[
 A(01x)=f(x)
\]
and all other entries of this length are zero. A single oracle gate
with its first two inputs fixed to $0$ and $1$ computes $f$.

Now move the table from $01$ to $10$. Any circuit can compensate
by interchanging the first two inputs of every oracle gate of this
fan-in. This costs nothing. Thus moving the table preserves the
circuit complexity of \emph{every} Boolean function, and hence
every answer to $\MCSP^A$.

With a longer prefix, we have exponentially many locations of
the same Hamming weight, all related by permutations. We can
therefore fix all decision answers before choosing the locations.
This lets us see how a randomized algorithm distributes its queries
and place each table where both the algorithm and the circuit it
returns are unlikely to look.

We use the oracle circuit model studied by Allender, Holden and
Kabanets~\cite{AHK15}. In our cost convention, an oracle gate of
fan-in $d\geq 1$ costs $d$, a binary gate costs one, and constants
are free. Write $\mathcal B^A(f)$ for the minimum cost of an
$A$-circuit computing $f$, and $\MCSP^A$ for the corresponding
decision problem. We reject malformed decision queries.

\begin{theorem}[Randomized Oracle Separation]\label{thm:oracle}
There exist a computable oracle $A$, a computable sequence of
$n$-variable Boolean functions $f_n$, and a constant $c>0$ such
that, for all sufficiently large $n$,
\[
 \mathcal B^A(f_n)=n^2.
\]
For every uniform randomized algorithm with access to $A$ and
$\MCSP^A$, the following holds for all sufficiently large $n$.

Given the truth table of $f_n$ and $2^{n^2/3}$ steps, the probability
of recovering an $A$-circuit of cost at most $cN/n$ agreeing with
$f_n$ on at least two thirds of its inputs is at most $2^{-\Omega(n^2)}$.
\end{theorem}

Since $cN/n$ eventually exceeds every polynomial in $n^2$, this
single oracle rules out every polynomial loss in size.

\begin{proof}
Fix a sufficiently large starting index $n_0$. For $n\ge n_0$,
let $k_n=n^2-n$. We store $f_n$ at a single $k_n$-bit prefix $p_n$,
which we call its \emph{key}. For $y\in\bits^{k_n}$ and $x\in\bits^n$,
define
\[
 A(yx)=[y=p_n]f_n(x).
\]
All remaining entries are zero. Set $f_n=0$ for $n<n_0$.

Since $k_n$ is even, we choose $p_n$ from the set $\mathcal P_n$ of
$k_n$-bit strings of Hamming weight $k_n/2$. The central binomial
coefficient is the largest in its row, so
\[
 |\mathcal P_n|=\binom{k_n}{k_n/2}\ge \frac{2^{k_n}}{k_n+1}.
\]

Let the \emph{public oracle} $P$ store each $f_n$ at the
lexicographically first key in $\mathcal P_n$. A permutation
takes this key to $p_n$. As in the example above, we can convert
any $P$-circuit to an $A$-circuit of the same cost by permuting
the first $k_n$ input pins of every oracle gate of fan-in $n^2$,
separately for each $n$. The inverse permutations give the converse.
Thus
$\mathcal B^A(g)=\mathcal B^P(g)$ for every Boolean function $g$
and every choice of the actual keys. In particular,
\[
 \boxed{\MCSP^A=\MCSP^P.}
\]

\paragraph{Choosing the tables.}
Knowing the key gives a circuit of cost $n^2$ for $f_n$. We choose
$f_n$ so that even a much larger circuit cannot approximate it
using only the earlier tables. Fix a sufficiently small rational
constant $c>0$ and let
\[
 S_n=\left\lfloor\frac{cN}{n}\right\rfloor.
\]
Write $P_{<n}$ for the public oracle containing only the tables
$f_{n_0},\ldots,f_{n-1}$. We choose the tables in increasing order
of $n$ so that every $P_{<n}$-circuit $C$ of cost at most $S_n$
satisfies
\[
 \Pr_x[C(x)=f_n(x)]<\frac23.
\]

There are at most $2^{O(S_n\log(n+S_n))}$ such circuits. Indeed,
it suffices to specify the type and fan-in of each gate, the sources
of at most $2S_n$ input pins and the output.

By the \hyperref[pre:noise]{simultaneous agreement bound}, the probability that any such circuit agrees
with a uniformly random truth table on at least two thirds of its
inputs is at most
\[
 2^{O(S_n\log(n+S_n))}\cdot 2\exp(-N/18)<1
\]
for sufficiently small $c$. We choose the lexicographically first
table satisfying the hardness requirement by exhaustive search.
This defines the entire public oracle $P$ before we choose any
actual keys. Both $P$ and $\MCSP^P$ are computable by exhaustive
search. A decision query may therefore depend on later tables
without depending on their keys.

By the preceding permutation argument, the same hardness guarantee
holds for every choice of the earlier keys. Since $S_n\ge n^2$ for
sufficiently large $n$, no circuit of cost less than $n^2$ can
compute $f_n$, as it can access only earlier tables. Conversely, a
single oracle gate with $p_n$ hardwired computes $f_n$. Thus, for
every choice of the keys,
\[
 \boxed{\mathcal B^A(f_n)=n^2.}
\]

\paragraph{Choosing the keys.}
A search algorithm on input $f_n$ may query locations reserved
for later tables. We therefore record the distribution of its
queries and take it into account when choosing every key $p_j$
with $j\ge n$.

Enumerate the uniform randomized oracle machines $M_1,M_2,\ldots$.
We choose the keys in increasing order of $n$, starting at $n_0$.

Before choosing $p_n$, simulate each $M_i$ with $i\le n$ on the
truth table of $f_n$ for at most $T_n=2^{\lceil n^2/3\rceil}$ steps.
Answer direct queries using only the earlier tables at their actual
keys. Answer all decision queries using $\MCSP^P$.

The returned circuit could query a key that the machine never tried.
If the machine returns a circuit of cost at most $S_n$, evaluate it
on all $2^n$ inputs using only the earlier tables. By construction,
every simulation fails.

For each random tape, record all direct queries, including those
made during circuit evaluation. A uniform $T_n$-bit tape gives one
distribution on lists of queries for each pair $(i,n)$. Keep these
records unchanged as we choose subsequent keys.

A query of length $j^2$ guesses a key through its first $k_j$ bits.
When choosing $p_j$, we have at most $j^2$ recorded distributions,
one for each pair $(i,n)$ with $i\le n$ and $n_0\le n\le j$. On any
tape there are at most $T_n+2^n S_n\le T_j+2^{2j}$ guesses.

Choose $p_j\in\mathcal P_j$ to minimize the sum, over these pairs,
of the probabilities of ever guessing $p_j$. We can compute these
probabilities by enumerating all random tapes. Breaking ties
lexicographically makes $A$ computable.

By averaging over $\mathcal P_j$, the minimum sum, and hence each
individual probability, is at most
\[
 \frac{j^2(T_j+2^{2j})}{|\mathcal P_j|}
 \le 2^{-2j^2/3+j+O(\log j)}
 \le 2^{-j^2/2}
\]
for sufficiently large $j$.

\paragraph{Comparing the two executions.}
Fix $M_i$ and take $n\ge i$ sufficiently large. Compare the recorded
simulation of $M_i$ on $f_n$ with its actual execution using $A$ and
$\MCSP^A$ on the same random tape. Include the evaluation of the
returned circuit in both computations.

Since the recorded simulation fails, success in the actual execution
requires some oracle answer to differ. Consider the first such query.
Up to this point the two computations are identical, so this query
also occurs in the recorded simulation. Since $\MCSP^A=\MCSP^P$,
it must be a direct query to $A$. The two oracles agree on all earlier
tables, so the query must guess $p_j$ for some $j\ge n$.

The simulation of $M_i$ on $f_n$ was included when choosing each
such $p_j$. A union bound therefore gives
\[
 \Pr[M_i\text{ succeeds on }f_n]
 \le \sum_{j\ge n}2^{-j^2/2}
 \le 2^{1-n^2/2}
 = 2^{-\Omega(n^2)}.\qedhere
\]
\end{proof}

\paragraph{Making decision easy.}
\Cref{thm:oracle} rules out every polynomial loss in circuit size
with a single oracle $A$. For this oracle, decision itself must
be hard. To see why, suppose $\MCSP^A\in\mathsf{P}^A$.

Since $\mathcal B^A(f_n)=n^2$, the
relativized learner~\cite[Theorem~44]{IKV18} can recover, with
probability at least $2/3$, a circuit of size $\poly(n)$ agreeing
with $f_n$ on at least two thirds of its inputs. The circuit may
contain $\MCSP^A$ gates, each with inputs of length $\poly(n)$.

Unrolling the decision algorithm would let us replace each such
gate by an $A$-circuit of cost $\poly(n)$. This would give a
randomized polynomial-time algorithm
recovering an $A$-circuit of cost $\poly(n)$ with the same agreement,
contradicting \cref{thm:oracle}.

If we fix the polynomial bound on output size \emph{first}, we
can make decision easy by storing the decision answers in the oracle.
We must take care that a small circuit cannot use these answers to
approximate $f_n$. We pad the queries so that every answer accessible
to a circuit within the cost bound is already determined when we
choose $f_n$.

\begin{theorem}\label{thm:padded}
For every integer $D\ge1$ there is a computable oracle $A_D$ such that
$\MCSP^{A_D}$ is decidable with one query to $A_D$ in deterministic
time $O(m^D)$ on inputs of length $m$. The conclusions of
\cref{thm:oracle} hold for $A_D$ with the output cost bound $cN/n$
replaced by $2n^{2D}$.
\end{theorem}

\begin{proof}
Repeat the construction of \cref{thm:oracle} with $S_n=2n^{2D}$.
For each input $w$ of length $m\ge1$, let
\[
 L(m)=4(3m)^D+2,\qquad \widehat w=w1\,0^{L(m)-m-1}.
\]
Since $L(m)\equiv 2\pmod 4$, it is never a square. We can therefore
reserve these positions for decision answers without interfering
with the hidden tables. Set
\[
 P(\widehat w)=A_D(\widehat w)=\MCSP^P(w).
\]
Moving the hidden tables leaves these entries unchanged, so the
permutation argument still gives $\MCSP^{A_D}=\MCSP^P$. A
single query to $A_D$ at $\widehat w$ decides $\MCSP^{A_D}(w)$ in
time $O(m^D)$.

We first construct $P$. For a valid input $w$, the truth table
has length at most $m$, so a tree of selectors computes it with at
most $3m$ gates. Larger thresholds give YES immediately. For smaller
thresholds, exhaustive search uses only oracle gates of fan-in at
most $3m$. Since $3m<L(m)$, each padded entry depends only on
shorter entries.

To choose $f_n$, we also need every padded entry accessible to a
circuit of cost at most $S_n$ to be independent of $f_n$ and all
later tables. This follows from
\[
 L(m)\le 2n^{2D}\quad\Longrightarrow\quad 3m<n^2.
\]
We can therefore fill all padded entries through length $S_n$ in
increasing order using only earlier tables and shorter padded entries.
We choose $f_n$ against circuits whose oracle contains these entries
and the earlier tables at their public keys, with zeros elsewhere.
Since $S_n\le cN/n$ for sufficiently large $n$, the same counting
argument applies.

Once $P$ is defined, we choose the actual keys. In each simulation
we retain \emph{all} padded entries at their final values, even
those beyond length $S_n$. The first differing query must still
guess a key, so the probability bound of \cref{thm:oracle} is unchanged.
\end{proof}

Taking $D=1$ gives linear-time decision. To strengthen the lower
bound for search, we increase the key length while keeping twice
the optimum cost within the counting bound $cN/n$.

\begin{corollary}\label{cor:oraclelinear}
There is a computable oracle $A$ such that $\MCSP^A$ is decidable
in deterministic linear time with one query to $A$. Randomized search
with access to $A$ and $\MCSP^A$ and success probability at least
$2/3$ requires $2^{\Omega(N/\log N)}$ time, even allowing twice the
optimum cost and agreement on only two thirds of the inputs.
\end{corollary}

\filbreak
\begin{proof}
Take $D=1$ in the construction of \cref{thm:padded}. Since
$L(m)=12m+2$, writing the decision query takes linear time.

For the gate accessing $f_n$, replace the fan-in $n^2$ by the
largest integer $d_n\le cN/(2n)$ congruent to $n^2$ modulo $4$.
This keeps the key length $k_n=d_n-n$ even and the hidden tables
disjoint from the padded entries. Set $S_n=2d_n$ and
$T_n=2^{\lceil d_n/3\rceil}$. Since
\[
 2d_n\le cN/n
 \qquad\text{and}\qquad
 L(m)\le 2d_n\ \Longrightarrow\ 3m<d_n,
\]
the same construction gives $\mathcal B^A(f_n)=d_n$ with output
cost bound $2d_n$.

We have $d_n=\Theta(N/\log N)$ and $d_{n+1}/d_n\to 2$, so the
lengths are eventually strictly increasing.
As $j=o(d_j)$, averaging over the keys as in \cref{thm:oracle}
bounds the probability of guessing $p_j$ by
\[
 \frac{j^2(T_j+2^{2j})}{|\mathcal P_j|}
 \le 2^{-2d_j/3+j+O(\log d_j)}
 \le 2^{-d_j/2}.
\]
Thus the probability of success within $2^{d_n/3}$ steps is at most
\[
 \sum_{j\ge n}2^{-d_j/2}=2^{-\Omega(d_n)}.\qedhere
\]
\end{proof}

\paragraph{The approximation factor.}
The same proof works for any fixed integer $b\geq 2$ in place of
two. Take $L(m)=12bm+2$ and choose $d_n$ as above with upper bound
$cN/(bn)$. Then $bd_n\leq cN/n$ and $L(m)\leq bd_n$ still implies
$3m<d_n$. The oracle and the hard functions depend on $b$.
Since the optimum is $\Theta(N/\log N)$, Lupanov's
construction~\cite{L58} gives a constant-factor approximation in
polynomial time from the truth table alone. The factor can exceed $b$.

\paragraph{Fixed agreement.}
We conclude by returning to the problem of \cref{sec:agreement}.
For every fixed $\alpha\in(1/2,1]$, the search guarantee of
\cref{cor:agreement} fails to relativize even with polynomial loss
in size. In the proof of \cref{thm:oracle}, choose the tables using
a rational $\beta\in(1/2,\alpha)$ in place of $2/3$. By
the \hyperref[pre:noise]{same bound}, it suffices to decrease $c$. Since no circuit of
cost less than $n^2$ achieves agreement $\beta$, we still have
$\mathcal B^A_\alpha(f_n)=n^2$. Permuting the keys preserves all
answers to $\MCSP^A_\alpha$.

To keep $A$ computable even when $\alpha$ is not, record each
simulation on $f_n$ for all $T_n+1$ choices of the error allowance
$e(T_n)$ from \cref{sec:agreement}. Each queried table length
$M\le T_n$ divides $T_n$ since both are powers of two. Dividing
by the integer $T_n/M$ and rounding down gives
\[
 e(M)=\left\lfloor\frac{(1-\alpha)T_n}{T_n/M}\right\rfloor
     =\left\lfloor\frac{e(T_n)}{T_n/M}\right\rfloor.
\]
Thus one choice of $e(T_n)$ gives the correct answers to every
query, even when the queries are adaptive. When choosing $p_j$,
the extra simulations increase the averaging bound by a factor of
at most $T_j+1$, so the probability of guessing $p_j$ is at most
$2^{-j^2/3+O(j)}$. Summing over $j\ge n$ gives a success probability
of at most $2^{-\Omega(n^2)}$.

\pdfbookmark[0]{AI Statement}{ai-statement}
\section*{AI Statement}

The results in this paper were developed through a series of conversations
with GPT Astra 6.3. While initially exploring interactive proofs for MCSP,
the author realized that one of the gadgets arising in these discussions
lent itself naturally to a search-to-decision reduction.

In developing applications of these techniques, the author used GPT Astra 6.3
and Claude Opus 5.5 to check the arguments. Both models also assisted in
drafting and editing the manuscript. Considerable effort over multiple
rounds of discussion went into simplifying the proofs and making their
underlying ideas more accessible.

The author takes full responsibility for the contents of this paper,
including any errors.

\pdfbookmark[0]{References}{references}
\newcommand{\etalchar}[1]{$^{#1}$}

\clearpage
\appendix
\pdfbookmark[0]{Appendices}{appendices}
\addtocontents{toc}{\protect\setcounter{tocdepth}{1}}
\section{The De Morgan Basis}\label{sec:dm}
We describe the changes needed to prove \cref{thm:search,thm:min,thm:sigma2}
and Corollaries~\ref{cor:pi2} and~\ref{cor:polylog} over the De Morgan basis.

\subsection{Wire Detection}\label{dm:test}

Over the De Morgan basis, a circuit supplies a wire $p$ if it contains
a wire computing $p$ itself. Write $\mathcal U(H\mid P)$ for the
minimum size of a circuit computing $H$ and supplying every wire in $P$.

For nonconstant Boolean functions $H$ and $p$, introduce five fresh
variables $b,u_1,v_1,u_2,v_2$ and define
\[
 D_{u,v}(q)=u\wedge(v\vee q),\qquad
 T_p(H)=(b\wedge H)\vee D_{u_1,v_1}(D_{u_2,v_2}(p)).
\]
Setting $(u,v)=(1,0)$ passes $q$ unchanged, so we can remove either
pair of controls while leaving the other intact. With $b=0$, setting
both pairs to $(1,0)$ reveals $p$. With $b=1$, setting both pairs to
$(0,1)$ recovers $H$.

\begin{lemma}[Wire Detection]\label{dm:joint}
Let $H$ be nonconstant and let $P=(p_1,\ldots,p_\ell)$ be a list of
nonconstant Boolean functions of the same inputs. Suppose each wire
in $P$ can be supplied using at most one gate given the original
inputs and the preceding wires in the list.

Using fresh variables for each application of $T$, define
\[
 T_P(H)=T_{p_1}(T_{p_2}(\cdots T_{p_\ell}(H)\cdots)).
\]
Then
\[
 \boxed{\mathcal U(T_P(H))=\mathcal U(H\mid P)+6\ell.}
\]
\end{lemma}

As in \cref{sec:wire-proof}, it suffices to analyze a single wire.

\begin{lemma}[Deletion]\label{dm:one}
Let $H$ and $p$ be nonconstant Boolean functions of the same inputs.
Then
\[
 \mathcal U(T_p(H))\ge \mathcal U(H)+6,
\]
with equality if and only if some minimum circuit computing $H$
supplies $p$. The statement remains valid when both circuits are
given the same additional inputs depending only on the original
variables.
\end{lemma}

\begin{proof}
Let $C$ be a minimum circuit for $T_p(H)$ and put $F=b\wedge H$.
We have $\mathcal U(F)=\mathcal U(H)+1$. One AND gate suffices
to compute $F$ from $H$. Conversely, since $H$ is nonconstant,
$F$ depends on $b$, so setting $b=1$ deletes at least one gate
and leaves a circuit for $H$.

\paragraph{Deleting six gates.}
Set either pair $(u_i,v_i)$ to $(1,0)$. In either order, fixing
the first variable leaves the second essential, as we see by setting
$b=0$ and the other pair to $(1,0)$. Thus we delete at least two
gates, leaving $F\vee D_{u,v}(p)$ for the remaining pair $(u,v)$.
Discard any gates that no longer reach the output.

The four settings of $(u,v)$ give $F,F,F\vee p,1$. As in the proof
of \cref{lem:silent}, three distinct functions require at least two
gates receiving $u$ or $v$. If there are at least three such gates,
setting $u=0$ and fixing $v$ arbitrarily deletes them all and leaves $F$.

\filbreak
Suppose there are exactly two such gates. With $u=0$, we can force one gate
to a constant. If $u$ and $v$ feed a common gate, fixing $v$ suffices.
Otherwise $v$ feeds a unique gate. Set $v=0$ for an AND or $v=1$
for an OR. Either value works for a NOT. If the forced gate feeds
the other gate of the pair, both inputs to that gate are fixed, so
it too becomes constant. Since $F$ is nonconstant, propagating the
constant deletes a third gate outside the pair. Hence
\[
 \boxed{\mathcal U(T_p(H))\ge\mathcal U(F)+2+3=\mathcal U(H)+6.}
\]
If a minimum circuit for $H$ supplies $p$, the formula for $T_p(H)$
attains this bound.

\paragraph{The four gates form a single chain.}
Suppose equality holds. We may start with any $u_i=1$ or $v_i=0$.
Since the remaining restrictions delete at least four more gates
to recover $F$, the first step deletes exactly one. Each control
feeds a unique gate that passes its other input, since a constant
would eliminate a second gate. Thus each $u_i$ feeds an AND and
each $v_i$ feeds an OR.

These four gates are distinct. Setting $b=u_2=0$ and $v_2=1$ leaves
$u_1\wedge v_1$. A shared AND would eliminate the dependence on
$u_1$, and a shared OR would eliminate the dependence on $v_1$.

Now set both pairs to $(0,1)$. All four gates become constant and
the output is $F$. Since $|C|=\mathcal U(F)+5$, we can delete only
one more gate. Every gate receiving one of these constants can be
deleted, so all edges from the four gates to the rest of the circuit
enter the same gate $J$. If $J$ became constant, we would either
delete another gate or make $F$ constant. Thus $J$ receives just
one input from the four gates and passes its other input.

Every gate in $C$ reaches the output, so all four gates must reach
this single edge into $J$. Tracing it backwards gives a single chain,
since each gate has only one input besides its control.

\paragraph{Recovering the wire.}
The wire $w$ entering the chain is independent of all four controls,
which feed only their own gates. Fix $b=0$ and the original inputs.
The rest of the circuit computes a unary function of the chain's output.

For $t\in\{0,1\}$, setting all four controls to $t$ forces both
the last gate and the circuit to output $t$. Thus the unary function
is the identity. Setting both pairs to $(1,0)$ passes $w$ through
all four gates, regardless of their order. Since the required output
is $p$, we conclude that
\[
 \boxed{w|_{b=0}=p.}
\]

\paragraph{Preserving the wire.}
Set both pairs to $(0,1)$, leaving $b$ free. Deleting the four
gates on the chain and bypassing $J$ leaves a minimum circuit for
$F=b\wedge H$. The wire $w$ survives. If a gate computing $w$
became unnecessary, deleting it would leave fewer than
$\mathcal U(F)$ gates.

We claim that every wire reachable from $b$ vanishes at $b=0$.
Starting at $b$, advance while the current wire feeds a single AND
and no other gate. Call the last wire $g$.

Suppose $g$ is not the output. Keep the computation of $g$ and
replace each use of $g$ by one. Let $R$ be the resulting output.
When $g=1$, we have $R=F$. When $g=0$, setting $b=0$ leaves $g$
unchanged, since $g|_{b=0}=0$. Every path from $b$ to the output
passes through $g$, so $F$ is unchanged as well and must be zero.
Thus $F=g\wedge R$.
If $R$ is constant, then $F=g$, contradicting minimality. Otherwise
the replacement eliminates at least two gates while retaining $g$.
Indeed, either $g$ feeds at least two gates, or it feeds a single
OR or NOT, which becomes constant and eliminates a successor.
One AND gate restores $F$, again contradicting minimality.

We must reach the output along a single chain of AND gates, proving
the claim. Since $w|_{b=0}=p$ is nonconstant, $b$ cannot reach $w$.
Hence
\[
 \boxed{w=p.}
\]
Setting $b=1$ removes the first AND, leaving $\mathcal U(F)-1=\mathcal U(H)$
gates and preserving~$p$.
\end{proof}

\begin{proof}[Proof of \cref{dm:joint}]
As in \cref{sec:wire-proof}, we induct on $\ell$, allowing the same
free sources on both sides. These are functions of the original inputs,
each given only in its specified sign. Each $p_i$ must take at most
one gate given these sources, the original inputs and the preceding
wires. The case $\ell=0$ is immediate.
Let $P'=(p_2,\ldots,p_\ell)$ and $G=T_{P'}(H)$. Since $G$ restricts
to $H$, it is nonconstant. We first show that
\[
 \mathcal U(T_{p_1}(G))=\mathcal U(G\mid p_1)+6.
\]
If some minimum circuit for $G$ supplies $p_1$, this follows from
\cref{dm:one}. Otherwise, exactly one additional gate is needed
to supply $p_1$. In this case \cref{dm:one} gives a lower bound of
$\mathcal U(G)+7$, attained by computing $p_1$ and adding the six
gates of the test.

With $p_1$ as an additional input, we can apply the induction
hypothesis to $P'$. Giving $p_1$ for free reduces
$\mathcal U(G\mid p_1)$ and $\mathcal U(H\mid P)$ by the same amount.
If $p_1$ is already an input or a free source, both costs are unchanged.
Otherwise both decrease by exactly one. We can remove a gate supplying
$p_1$ and, since $p_1$ is first in the list, restore it with one gate
on the original inputs and initial free sources. Thus
\begin{align*}
 \mathcal U(T_P(H))
 &=\mathcal U(G\mid p_1)+6\\
 &=\mathcal U(H\mid P)+6(\ell-1)+6\\
 &=\mathcal U(H\mid P)+6\ell.\qedhere
\end{align*}
\end{proof}

\paragraph{Minimum recovery.}
For \cref{thm:min}, handle constants and literals directly. Otherwise
run the algorithm of \cref{sec:minimum} with AND, OR and NOT gates,
treating $p$ and $\neg p$ as distinct wires. We test $\neg f$ like
any other candidate and stop only when we compute $f$.
Let $s=\mathcal U(f)$. For a proposed list $P$ of length $\ell$,
\cref{dm:joint} lets us test $\mathcal U(f\mid P)=s$ with the
single query $\MCSP(T_P(f),s+6\ell)$. As before, the first missing
gate of a minimum circuit supplying the current list guarantees
progress. We recover $f$ after at most $s$ additions. Each query
uses at most $n+5s$ variables, giving a total running time of
$2^{O(n+s)}$.

\paragraph{Circuit minimization.}
For \cref{thm:sigma2}, modify the circuit $D$ of \cref{sec:encode-assignment}
by adding one shared NOT gate for each input whose negation is needed.
Let $q$ count all gates of the resulting circuit and let $P$ list their
values in topological order. The new negated inputs are distinct from
one another and from the old nonliteral values. Thus $P$ contains $q$
distinct functions, none of which is an input. The gate replacement
argument in the proof of \cref{lem:finish} gives $\mathcal U(F\mid P)=q+t$,
where $t$ is the minimum extension cost. The new wires depend on no
private variable, and both extensions use only OR gates, so \cref{sec:circuit-proof}
still gives $t=k$ on YES instances and $t=k+1$ on NO instances.
Extending $D$ by $k+1$ gates and appending six gates per wire gives
a circuit for $T_P(F)$ of size $M=7q+k+1$. By \cref{dm:joint},
the optimum is $M-1$ on YES instances and $M$ on NO instances.
Taking complements gives \cref{cor:pi2}.

\subsection{Randomized Recovery}

In \cref{sec:edits}, each round records one choice in one copy of $f$.
Here we record an ordered tuple of $k$ choices in $k$ separate copies.
We pay for selecting the group only once per round. This lets us
record the tuple using $2k+3$ gates, so the cost per choice approaches
two as $k$ grows.

\begin{proof}[Proof of \cref{thm:search,cor:polylog} over the De Morgan basis]
Find $s=\mathcal U(f)$ by binary search and handle constants, literals
and one-gate circuits directly. As in \cref{sec:randomized-reduction},
normalize $f$ to $m=\min\{n,s+1\}$ inputs.

\paragraph{Grouping the copies.}
Let $L$ be a power of two to be chosen below. Fix a power of two
$k\ge2$ and take $a$ minimal with
$r=2^a-1>\max\{s,k\}$. Start with $G_0(x,z,y)=f(x)$. The $a$ bits
of $z$ select one of $r+1$ groups, and the $\log k$ bits of $y$
select a copy within that group. We edit groups $0,\ldots,r-1$
in order, leaving group $r$ unchanged.

At the beginning of round $i$, every copy in group $i$ still
computes $f$. An edit replaces these copies by a tuple
$(h_0,\ldots,h_{k-1})$, giving the table
\[
 G'(x,z,y)=
 \begin{cases}
 h_y(x) & \text{if }z=i,\\
 G_i(x,z,y) & \text{otherwise.}
 \end{cases}
\]

\paragraph{Testing an edit.}
As in \cref{sec:copies}, we maintain $\mathcal U(G_i\mid P_i)\le U_i$.
We use $P_i$ to supply the indicator $M_i=[z=i]$ for the current
group and the indicators $Y_j=[y=j]$ for all $k$ copies.

First list all negated address bits, so every one-bit prefix
indicator is available. Then list the longer prefix indicators in
increasing order of length. For $z$ we need only the prefixes of $i$.
For $y$ we need every prefix. Each longer prefix requires one AND
gate, so we can set $U_0=s+|P_0|$.

We accept a tuple precisely when
\[
 \boxed{\mathcal U(G'\mid P_i)\le U_i+2k+3.}
\]
Group $r$ keeps $G'$ nonconstant, so by \cref{dm:joint} we can
implement the test with the single query
\[
 \MCSP\bigl(T_{P_i}(G'),\,U_i+2k+3+6|P_i|\bigr).
\]
The extra $6|P_i|$ gates are needed only for the query. For an accepted
tuple, set $G_{i+1}=G'$ and add one gate per new prefix to obtain
\[
 U_{i+1}=U_i+2k+3+|P_{i+1}\setminus P_i|.
\]

\paragraph{The cost of recording a tuple.}
Fix a circuit $C$ witnessing the invariant. For each $j$, set
$(z,y)=(i,j)$ in $C$ and propagate constants. This gives a circuit
$C_j$ for $f$. Let $V_j$ be the set of functions computed by its
gates. The circuits $C_j$ may differ across copies. We claim that
the test accepts every tuple in
$V_0\times\cdots\times V_{k-1}$.

For each $h_j\in V_j$ there is a wire $w_j$ of $C$ with
$w_j(x,i,j)=h_j(x)$. The indicators $M_i$ and $Y_j$ ensure that
the value of $w_j$ matters only on this copy. Thus
\[
 G'=(G_i\wedge\neg M_i)\vee
 \left(M_i\wedge\bigvee_{j=0}^{k-1}(Y_j\wedge w_j)\right).
\]
Selecting among the $k$ wires costs $k$ ANDs and $k-1$ ORs. The
outer selection uses one NOT, two ANDs and one OR. This gives the
claimed cost of $(2k-1)+4=2k+3$ gates.

\paragraph{Finding many accepted tuples.}
We use this product structure to find $L^k$ distinct accepted tuples
or recover a circuit for $f$ with at most $L$ gates. The algorithm
needs no knowledge of the circuits $C_j$ or the sets $V_j$.

For $k=2$, keep $h$ if we find $L$ distinct functions $g$ for which
$(h,g)$ passes. Each $h$ may have a different list. We still get
$L^2$ distinct pairs from $L$ distinct first entries.

We induct on the number $d$ of remaining coordinates. For an arbitrary
test on $d$ coordinates, the algorithm either returns a circuit for
$f$ with at most $L$ gates, returns $L^d$ distinct accepted tuples
or reports failure. Failure is impossible if the test accepts a
product $V_0\times\cdots\times V_{d-1}$ as above.

For $d=1$, this is Gate Discovery (\cref{lem:scan}). For $d>1$,
run Gate Discovery on the first coordinate. To test a candidate $h$,
fix the first coordinate to $h$ and recurse from scratch on the
remaining $d-1$ coordinates. Return any circuit for $f$ immediately.
If the recursive call fails, reject $h$. Otherwise retain $h$ with
its $L^{d-1}$ accepted completions. If the outer scan stalls, report
failure. Filling its list gives $L^d$ distinct accepted tuples, since
the tuples from different first entries are disjoint.

Under the product hypothesis, each $h\in V_0$ leaves a test accepting
$V_1\times\cdots\times V_{d-1}$. By induction the recursive call
cannot fail on such an $h$, so \cref{lem:scan} guarantees that the
outer scan makes progress.

\paragraph{Bounding the failure probability.}
In each round, return any circuit we find. Otherwise use $k\log L$
fresh bits to select a tuple uniformly from the $L^k$ tuples in
lexicographic order and perform the edit. The trial fails if we
edit all $r$ groups.

The negated address bits and $y$-prefixes are shared across all
groups. Each $z$-prefix is needed over a single interval, so we
charge for it only once. Counting prefixes of length at least two,
the total cost of the selectors is
\[
 \underbrace{a+\log k}_{\text{negations}}
 +\underbrace{(2k-4)}_{y\text{-prefixes}}
 +\underbrace{(2r-2)}_{z\text{-prefixes}}
 \le 6r.
\]
Since $s+1\le r$, we obtain
\[
 U_r+1\le s+1+6r+(2k+3)r\le(2k+10)r.
\]
Set $W=\nextpow{4096kr}$. For the encoding we can view a NOT as a
binary gate that ignores one input. Thus $\mathcal B(G_r)\le
\mathcal U(G_r)\le U_r$. Since $G_r$ has $m+a+\log k\le3r$ variables
and $W\ge128(3r+U_r)$, \cref{lem:code} encodes $G_r$ in at most
$(2k+10)r\log W$ bits.

We recover $f$ from the unchanged group and read the $j$-th entry
of the tuple chosen in round $i$ directly as $h_{i,j}(x)=G_r(x,i,j)$.
Replaying the deterministic scans recovers the position of each
tuple in its list and hence all the random bits.

Dividing the description length by $kr$, we spend at most
$(2+10/k)\log W$ bits per choice. To save two bits per choice, set
\[
 L=\nextpow{4W^{2+10/k}}.
\]
A failed trial uses all $kr\log L$ random bits. We save at least
$2kr$ bits, so Adaptive Counting (\cref{lem:records}) gives
$\Pr[\text{failure}]\le4^{-kr}$. We restart independently on failure.

\paragraph{Size and running time.}
Only the scan that finds $f$ contributes gates, so the output has
size at most $L$. Each scan makes $\poly(m,L)$ calls. The depth-$k$
recursion therefore uses $(m+L)^{O(k)}$ tests per group. Sorting
the $L^k$ tuples takes $2^m(m+L)^{O(k)}$ time even by pairwise
comparison. Each query has $m+a+\log k+5|P_i|=m+O(a+k)$ variables,
so writing its truth table takes $2^m r^{O(1)}2^{O(k)}$ time.
Since $r=O(s+k)$ and $L=(s+k)^{O(1)}$, the expected time, including
restoring input names, is $N\poly(n)(s+k)^{O(k)}$.

For \cref{thm:search}, choose a fixed power of two
$k\ge\max\{2,10/\eps\}$. Then $L=O_\eps(s^{2+\eps})$ and the
expected time is $N\poly_\eps(n,s)$.

For \cref{cor:polylog}, take $k=\nextpow{\max\{2,\lceil\log s\rceil\}}$.
Then $W=O(s\log s)$ and $W^{10/k}=O(1)$, giving $L=O(s^2\log^2 s)$.
The expected time is $N\poly(n)2^{O(\log^2 s)}=N^{1+o(1)}$
whenever $s=2^{o(\sqrt n)}$.
\end{proof}

\section{Proof of the Intermediate Value Lemma}\label{sec:machine}

We construct $U$ so that replacing a block by the truth table of a
gate amounts to adding one request to a program. The machine $U$
simulates a fixed universal interpreter $A$ at constant cost per
step. Each request names a block and an intermediate bit of the
same computation of $A$. Thus successive replacements never require
nested simulations. We show that each costs $O(\log r)$ bits and
$O(\log r)$ additional steps.

\subsection{The machine model}\label{sec:ktmodel}

On a query $(i,b)$, a deterministic machine $M$ has random access to
its binary advice $z$ and to the binary representation of $i$, written
most significant bit first. The trit $b\in\{0,1,\star\}$ is given
separately.

The machine has a fixed number of one-sided work tapes and two
persistent address tapes, one for each source. All tapes start
blank, with each head at cell one. A head moves at most one cell
per step. In one step the machine may read one bit from each source
without clearing either address. A valid address is a positive
integer written in binary, least significant bit first, ending in
a one followed only by blanks. Invalid or out-of-range reads
return $\star$.

\paragraph{Efficient universality.}
For each fixed $M$, an efficient universal machine $V$ has a
polynomial-time compiler that maps $z$ to a program $\pi$ of length
at most $|z|+O_M(1)$, independently of $(i,b)$. On every query,
$V^\pi(i,b)$ simulates $t$ steps of $M^z(i,b)$ in
$O_M((t+1)\log(t+2))$ steps, preserving acceptance and rejection.

If $(\pi,t)$ is a witness for $x$, then $V^\pi(i,b)$ accepts
within $t$ steps if and only if $b=x_i$~\cite[Definition~10]{ABK+06}.
An incorrect trit may be accepted later, so we use only the first
$t$ steps of the original computation.

\paragraph{Locating the blocks.}\label{sec:ktlayout}
For $r$ a power of two and $0\le m\le r$, put $\ell=\log r$ and
$q=m+2\ell+2$. The string in \cref{sec:kt} has length
$4r^2 2^m-1=2^q-1$. Write the block number $0\le j<r$ in $\ell$
bits, including leading zeros. The index of row $u$ in the truth
table $G_j$ has binary representation
\[
 i=\underbrace{1\,1^\ell 0\,j}_{\text{header}}\,u,
 \qquad j\in\bits^\ell,\quad u\in\bits^m.
\]
The first zero determines $\ell$ and hence the length of the
header. The headers are therefore prefix-free even for different
values of $\ell$. A request matching one index in a block matches
every index in it. Positions outside these blocks are filler up to
the endmarker.
The endmarker at $2^q$ is the only required index with $q+1$ bits.

\subsection{Exposing a gate}\label{sec:expose}

Fix an efficient universal interpreter $A$ whose compiled programs
begin with zero. We construct one in \cref{sec:ktseed}. For a base
program $p$, consider the first $D$ steps of $A^p(i,1)$ on indices
$i$ in block $j$. If $A$ halts early, we use its final configuration
at every later step. As the last $m$ bits $u$ of $i$ vary, each bit of the
configuration at a fixed step becomes a Boolean function of $u$.
One example is the indicator that a given tape head is at cell $k$
after $s\le D$ steps. We call these functions \emph{observations}. We
also include certain intermediate bits used to select the scanned
symbols and perform random reads.

We choose the observations and construct an efficient universal
machine $U$ so that the following two properties hold.

\begin{enumerate}[leftmargin=*,topsep=4pt,itemsep=5pt]
\item \label{prop:ktcompute}\textbf{Computing observations.}
For every $p,D$ and $j$, a single circuit on $u$ computes all
observations through step $D$. It has free constants and gates of
fan-in at most a fixed constant $d$. Every gate of this circuit
itself computes an observation.

\item \label{prop:ktrequest}\textbf{Requesting an observation.}
Let $(\pi,t)$ be any witness for $G$ on $U$ with $|\pi|+t\le r^2$,
even if $\pi$ already contains requests. We can choose a common $p$
and $D$ for all blocks such that each $G_j$ is an observation on
block $j$ through step $D$.
For any block $j$ and any observation $h$ on it through step $D$,
adding one request gives a witness $(\pi',t')$ for $G[j\gets h]$
on $U$ with
\[
 |\pi'|\le|\pi|+O(\log r)
 \qquad\text{and}\qquad
 t'\le t+O(\log r).
\]
\end{enumerate}

\begin{proof}[Proof of \cref{lem:ktedit}]
Take an optimal witness $(\pi,t)$ for $G$ on $U$, so that
$|\pi|+t=\kt_U(G)\le r^2$. Choose $p$ and $D$ as in
Property~\ref{prop:ktrequest}. Fix a block $j$. Since $G_j$ is an
observation, it is one of the outputs of the circuit in
Property~\ref{prop:ktcompute}. Retain only the gates needed for
this output to obtain $C_j$. Every gate of $C_j$ computes an
observation $h$ on block $j$ through step $D$. Applying
Property~\ref{prop:ktrequest} to $h$ gives
\[
 \kt_U(G[j\gets h])\le|\pi'|+t'
 \le|\pi|+t+O(\log r)
 =\kt_U(G)+O(\log r).
\]
The implicit constant is independent of $G$, $j$ and $h$, so a single
positive integer $c$ suffices in \eqref{eq:ktedit}.
\end{proof}

\subsection{Computing and requesting observations}\label{sec:ktobs}

\begin{proof}[Proof of Property~\ref{prop:ktcompute}]
Fix $p,D$ and a block $j$. We unroll $A^p(i,1)$ for $D$ steps.
At step $s$ we record the state bits (including acceptance) and
the symbol bits and head indicators in cells $1$ through $s+1$
of each tape as observations.

To compute the next configuration, we need the symbols under the
heads and the two random reads. Both involve selecting one bit from
many positions. We perform the selection one position at a time so
that even the intermediate gates have a simple interpretation.
Let $a_k$ be the bit at position $k$ and $E_k$ the indicator that
this position is selected. Include the observations
\[
 B_0=0,\qquad B_k=B_{k-1}\vee(E_k\wedge a_k).
\]
The value of $B_k$ is the selected bit if its position is at most $k$,
and zero otherwise. Each update is a single ternary gate.

For a tape, $E_k$ is the head indicator at cell $k$. Run the
recurrence through $k=s+1$ for each bit of the scanned symbol.

For a source $z$ equal to the digits of $i$ or the bits of $p$,
run it through $k=|z|$ with $a_k=z_k$. Here $E_k$ tests whether
the address tape holds $k$. Compare its $s+1$ cells in order with
the binary address of $k$ padded by blanks, including every prefix
equality as an observation. Each additional cell takes one gate.
Set $E_k=0$ if $k$ needs more than $s+1$ digits. A second copy of
the recurrence with all $a_k=1$ distinguishes a read of zero from
$\star$.

The initial configuration is constant and each source bit is a
constant or a bit of $u$. Given the state, scanned symbols and
reads, updating a cell or head indicator uses only local bits from
that cell and its neighbors. Since $A$ is fixed, each bit of the next
configuration takes one gate of bounded fan-in. Induction on $s$
now gives one circuit for all the observations. Every gate computes
a configuration bit, a prefix equality or a bit $B_k$.
\end{proof}

\paragraph{Reading one observation.}
An observation is specified by its step $s$, its kind and a constant
number of coordinates. Suppose these and the source lengths fit in
$w$ bits. Given the configuration at step $s$, we can report any
observation in $O(s+w)$ steps. A scan of the $s+1$ cells suffices
for a configuration bit or a prefix equality. For $B_k$, we can
skip the entire recurrence. Check whether the head or the valid
address lies in the first $k$ positions. If so, read the selected
bit directly. Otherwise return zero. This takes at most one source
read, however large $k$ is.

To locate a named cell we use a $w$-bit binary counter. A run of
$a$ increments or a run of $a$ decrements takes $O(a+w)$ steps
including returns to the low bit. In either case,
bit $\ell$, counting from zero, changes at most $1+a/2^\ell$ times.

After adding requests to $p$, we must still return $\star$ for reads
beyond $|p|$. To simulate each step of $A$ in constant time, we
must maintain this comparison as the address changes.

\begin{lemma}[Maintaining an address test]\label{lem:ktaddress}
A fixed finite-state test on an address and fixed parallel tracks
can be maintained in constant time per write or unit head move
after initialization linear in the width in use. The test ignores
trailing blanks.
\end{lemma}
\begin{proof}
Each interval induces a map on the finite state set. Keep the maps
of the intervals strictly to the left and right of the head.
Together with the current symbol these determine the answer. Store
the saved maps and the parallel tracks on a work tape whose head
moves with the address head.

On moving right, save the left map at the departing cell and
extend it through that cell. Retrieve the right map saved at the
arriving cell on the last move left.
No cell farther right has changed since then. Moving left is
symmetric. Two sweeps initialize the maps. Unvisited cells use the identity.
\end{proof}

\begin{proof}[Proof of Property~\ref{prop:ktrequest}]
The machine $U$ uses two formats for its program $\pi$. An \emph{ordinary}
program $p$ is empty or begins with zero. Write $\widehat p$ for
$p$ with its leading zero replaced by one, or the single bit $1$
if $p$ is empty.
\begin{center}
\begin{tabular}{@{}lll@{}}
\toprule
Program & Encoding & Computation on $(i,b)$\\
\midrule
Ordinary & $p$ & Simulate $A^p(i,b)$\\
With requests & $\widehat p\;\text{requests}\;\text{suffix}$
 & Use the last match or the default\\
\bottomrule
\end{tabular}
\end{center}
On ordinary programs, after $P$ startup steps, $U$ takes exactly
$C$ steps per step of $A$ and reports acceptance only at step
boundaries. We choose the constant $C$ below. Since the compiler for
$A$ produces ordinary programs, $U$ is efficiently universal.

\paragraph{Programs with requests.}
A program beginning with one specifies $p$, an index length $q'$,
a number $D$ of steps to simulate and a list of requests of total
length $L$. Each request gives a block header and an observation
of $A^p(i,1)$ at a step $s\le D$.

For a $q'$-bit index $i$, report the observation in the last
request whose header matches $i$. If none matches, or if $i$ is
shorter, report the acceptance bit of $A^p(i,1)$ after $D$ steps.
For both rules use the frozen configuration if $A$ has already halted.
For longer indices report $\star$ after the wait described below.
In each case $U$ accepts exactly when the reported trit equals $b$.
For a valid witness we must have $q'=q$. A smaller value reports
$\star$ too early and a larger one misses the endmarker.

\paragraph{Reading the program.}
The suffix gives $|p|,q',D$ in three $w$-bit fields followed by $0\,1^w$.
Use the smallest $w$ that accommodates $|p|,q'$ and $D+1$. Each
request uses a constant number of $w$-bit fields after its header.
We infer $L$ from the program length. Inserting a request immediately
before the suffix leaves $w$, the suffix and all earlier requests
unchanged.

Put $v=w+\lceil\log(|\pi|+2)\rceil$. Finding $|\pi|$ takes $O(v)$
steps. Probe powers of two and then fix its bits from high to low,
changing only a constant number of nearby digits per probe.
Read the suffix backwards, rejecting a malformed suffix or an
inconsistent length. Check the minimal width, compute $L$ and
probe positions $q'$ and $q'+1$ of $i$.

On every data query, copy the list in one pass and reject any
malformed request, even after a match. Each header must have the form
$1\,1^{\ell'}0\,j'$ with $|j'|=\ell'$ and $2\ell'+2\le q'$.
Check that $s\le D$ and that the coordinates are valid for the
specified kind of observation at step $s$.
For a header of length $h$, validating the request and comparing
the header with $i$ take $O(h+w)$ steps by consecutive reads.
This is linear in the request length, so setup and scanning take
$O(L+v)$ steps.

To simulate $A$ on $p$, return $\star$ beyond $|p|$ and restore
the first bit of a nonempty $p$ to zero. Address validity, equality
to one and comparison with $|p|$ on a parallel track are finite-state
tests. By \cref{lem:ktaddress}, each simulated step takes constant
time. Including the final observation, every data query takes
$O(D+L+v)$ steps.

\paragraph{The endmarker.}
All previous requests may refer to early steps, while a new one
may require all $D$ steps. We make $U$ spend at least $C(D+L)$
steps on the endmarker alone. This forces every witness to satisfy
$C(D+L)\le t$. We also bound the time on every query by
$C(D+L)+O(v)$. The same constant $C$ in both bounds lets us charge
only for the additional request and the $O(v)$ overhead.

Skip the list and count down from $H=D+L$ in binary until underflow.
We implement a decrement across $k$ trailing zeros in exactly
$a+\beta k$ steps, including the return to the low bit. It turns
those $k$ zeros into ones and clears one bit. Thus if $H$ initially
has $e$ ones, the $H$ decrements cross $H-e$ zeros in total.
Spending $\beta$ extra steps per initial one gives exactly
\[
 aH+\beta(H-e)+\beta e=CH,\qquad C=a+\beta.
\]
Setup and the final underflow take $O(v)$ further steps. Choose
$a$ large enough that every data query also takes at most
$CH+O(v)$ steps.

\paragraph{Adding a request.}
Let $(\pi,t)$ witness $G$ with $|\pi|+t\le r^2$. For an ordinary
program take $p=\pi$, $D=\lfloor(t-P)/C\rfloor$ and $L=0$.
Then $U^\pi(i,1)$ accepts within $t$ steps exactly when
$A^p(i,1)$ accepts within $D$ steps. Thus on every data index
$i$, the acceptance bit at step $D$ gives the original bit at $i$,
even if $A$ halted earlier.

For a program with requests, keep $p,D$ and the entire list.
By the prefix-free layout in \cref{sec:ktmodel}, each block has
the same last matching request throughout, or uses the default
throughout. In either case each block is an observation of the
same base program $p$ through step $D$.

For both program formats we have $C(D+L)\le t$. This follows from
our choice of $D$ for ordinary programs and from the time to accept
the endmarker for programs with requests.

To obtain $\pi'$, add a final request for any observation $h$ through
step $D$ on block $j$, using $q'=q$. This changes exactly that
block to $h$. Since $q=O(r)$ and
$D,|p|,|\pi|\le r^2$, we have $w,v=O(\log r)$. The header uses
$2+2\log r$ bits, so the request has length $\delta=O(\log r)$.
Even on the first edit, adding the suffix costs only $O(\log r)$
bits. We obtain $|\pi'|\le|\pi|+O(\log r)$, and every query takes at most
\[
 C(D+L+\delta)+O(\log r)\le t+O(\log r)
\]
steps. Since $U$ accepts only the reported trit, this gives the
required witness for $G[j\gets h]$.
\end{proof}

\subsection{Efficient universality}\label{sec:ktseed}

It remains to construct $A$. We allow $A$ a logarithmic overhead
when simulating an arbitrary machine $M$. Since $A$ itself is fixed,
$U$ can simulate each step of $A$ in constant time.

Placing a machine description before its advice shifts every
address. On a persistent address tape, even adding one may change
arbitrarily many digits. We avoid this problem by moving only the
advice bits at powers of two. Among addresses of at most $w$ bits,
there are only $w$ such positions.

\begin{lemma}\label{lem:ktseed}
There is an efficient universal interpreter $A$ in the model of
\cref{sec:ktmodel} whose compiled programs begin with zero.
\end{lemma}

\begin{proof}
Fix a machine $M$ with advice $z$. Apply the Hennie--Stearns
simulation~\cite[Section~3]{HS66} to its work tapes, keeping a
separate persistent address tape for each source. At each simulated
transition we read the sources and update the addresses, leaving the
address tapes fixed during the reorganization of the work tapes.
This simulates $t$ steps in $O_M((t+1)\log(t+2))$ steps.
Fold each two-sided tape onto two tracks of a one-sided tape.
Using fixed-width symbol encodings, $A$ can simulate each transition
of the resulting machine in $O_M(1)$ steps given its transition table
and access to $z$.

\paragraph{Encoding the advice.}
Encode the transition table of this simulation by a self-delimiting
string $\sigma$ beginning with zero. Write $h=|\sigma|$. Append $2^h$ zeros to
$z$ to obtain $y$ of length $n$, and put $k=\lfloor\log n\rfloor$.
To form $\pi$, fill the positions
\[
 1,2,4,\ldots,2^k,\quad n+1,\ldots,n+h
\]
in order with the bits of $\sigma$ followed by
$y_1,y_2,y_4,\ldots,y_{2^k}$. Leave all other bits in place.
Thus $\pi_{2^{j+h}}=y_{2^j}$ whenever $0\le j\le k-h$, and
the last $h$ displaced bits occupy the final $h$ positions of $\pi$.

The padding ensures that $\sigma$ fits at powers of two even for
empty advice. The interpreter $A$ recovers $\sigma$ in $O_M(1)$ steps by
probing successive powers of two. Since $h$ depends only on $M$,
the compiler runs in polynomial time and
$|\pi|=|z|+2^h+h=|z|+O_M(1)$.

\paragraph{Reading the advice.}
Keep a window of $w$ cells on the advice address tape, starting
with $w=1$ and doubling whenever the head leaves the window.
At cell $j+1$ of a parallel track store the answer to a read at
$2^j$ for $0\le j<w$, using $\star$ beyond $|z|$.

Even for $t=1$, the advice can be arbitrarily long. To fill the
track without first determining $|z|$, probe successive powers of
two through $2^{w+h+1}$ by moving a single one along the address
tape. If the last probe succeeds, then $|z|\ge 2^{w+h}$.
Every valid address in the window is then in range, and
$z_{2^j}=\pi_{2^{j+h}}$ for $0\le j<w$.

Otherwise $|\pi|$ has $O_M(w)$ bits. Determine them from high to
low as in \cref{sec:ktobs} and recover $n$ and $|z|$. Take the bits
probed through $2^k$ and append the last $h$ bits of $\pi$.
Removing $\sigma$ from this sequence gives the displaced bits in
order. The number of binary digits of $|z|$ tells us how many powers
of two lie in range (none if $z$ is empty), so a single sweep fills
the track and marks all remaining positions with $\star$.

Return $\star$ on invalid or out-of-range addresses. If the address
has a single one, the answer lies at that cell of the parallel
track. Otherwise read $\pi$ directly. Validity, comparison with
$|z|$ when needed and selection of the stored answer are finite-state
tests. By \cref{lem:ktaddress} these take constant time per step.

Filling the track takes $O_M(w)$ steps, including saving and
restoring the address and head and initializing the tests.
The head visits at most $t+1$ cells in $t$ simulated steps.
Summing over the doubling widths gives $O_M(t+1)$ additional
steps, independently of $|z|$, as required.
\end{proof}

\end{document}